\documentclass[11pt]{article}
\usepackage[a4paper,margin=1in]{geometry}
\usepackage[T1]{fontenc}
\usepackage{lmodern}
\usepackage{microtype}
\usepackage{amsmath,amssymb,amsthm,mathtools,bm}
\usepackage{booktabs}
\usepackage{mathrsfs}
\usepackage{enumitem}
\usepackage{xcolor}
\usepackage{tikz}
\usetikzlibrary{arrows.meta,positioning,calc}
\usetikzlibrary{arrows.meta,shapes.geometric}
\usepackage[colorlinks=true,allcolors=blue!55!black]{hyperref}
\usepackage{stmaryrd}
\usepackage{graphicx}
\usepackage{longtable}
\usepackage{array}

\numberwithin{equation}{section}

\tikzset{
  glueparton/.style={
    circle,draw=blue!65!black,fill=blue!8,
    line width=0.75pt,minimum size=8mm,inner sep=1pt,
    font=\scriptsize},
  gluevertex/.style={
    circle,draw=red!65!black,fill=red!9,
    line width=0.8pt,minimum size=8mm,inner sep=1pt,
    font=\scriptsize},
  glueopen/.style={
    circle,draw=black!65,fill=white,
    line width=0.8pt,minimum size=2.6mm,inner sep=0pt},
  glueedge/.style={
    -{Latex[length=1.8mm,width=1.2mm]},
    draw=black!70,line width=0.8pt},
  gluepanel/.style={
    draw=black!35,fill=black!2,rounded corners=2mm,
    line width=0.55pt},
  glueadjoint/.style={
    diamond,draw=purple!65!black,fill=purple!10,
    line width=0.8pt,aspect=1.3,minimum width=13mm,
    minimum height=10mm,inner sep=0pt,
    font=\scriptsize\bfseries},
  glueproposed/.style={
    dashed,draw=purple!65!black,line width=0.9pt}
}

\newtheorem{remark}{Remark}
\newcommand{\dd}{\mathrm d}

\newcommand{\Ad}{\operatorname{Ad}}

\tikzset{
  concept/.style={draw, ellipse, line width=0.8pt,
    minimum width=22mm, minimum height=13mm, align=center},
  flow/.style={-{Latex[length=2.2mm,width=1.4mm]}, line width=0.75pt}
}
\colorlet{networkblue}{blue!65!black}
\tikzset{
  towerdot/.style={fill=networkblue,circle,inner sep=1.65pt},
  towerrail/.style={draw=black!40,thin},
  towerlock/.style={draw=networkblue,line width=.85pt},
  towermove/.style={towerlock,-{Latex[length=1.8mm]}}
}

\title{Bound to Move as One: \\
 The Network Within the Hadron}

\author{Cagdas Ulus Agca\\
Department of Physics, Middle East Technical University, 06800 Ankara, Turkey\\
\texttt{ulus.agca@metu.edu.tr}}
\date{}

\begin{document}
\maketitle

\begin{abstract}
Hadrons contain several interacting constituents, yet many hadron families follow strikingly simple excitation patterns labeled by a single radial number. We ask how several components can support such a description and what information about the interior survives in it. We explore the question in a toy model: networks on the boundaries of two-dimensional topological $BF$ strips with gauge group $\widetilde{SL}(2,\mathbb R)\times SU(N_c)$. Each component of a network is a discrete conformal tower. Color Gauss laws select singlets, and balance laws for the conformal weights lock the towers to one another. A network has one complete collective tower exactly when these laws leave a single joint move, which for ordinary graph incidence selects the chain and the closed loop. No component can then be excited alone, and we call this constraint-enforced collectivity \emph{network confinement}. The evolution of the collective tower admits a single conformal algebra, through which it is unitarily the radial problem of light-front holographic QCD: a collective size operator becomes the squared transverse separation, and the soft-wall dilaton profile comes with it. Of the interior, only the lowest weight of the tower survives, so interiors that share it are radially indistinguishable, a \emph{radial universality}. The meson chain is worked out in full as a first example. There the orbital quantum number is an imbalance between the two ends of the edge, and two operators of the edge separate radial from orbital excitation: with three light-meson masses as input, three further ones come out within $1.4\%$ of their quoted values. Gluing composes networks into candidate baryon-like and tetraquark-like interiors and can be generalized to multi-quark junctions.
\end{abstract}

\section{Introduction}
\label{sec:introduction}

\begin{figure}[t]
\centering
\begin{minipage}[t]{0.48\linewidth}
\vspace{0pt}\centering
\parbox[c][5.4cm][c]{\linewidth}{\centering\includegraphics[width=0.94\linewidth]{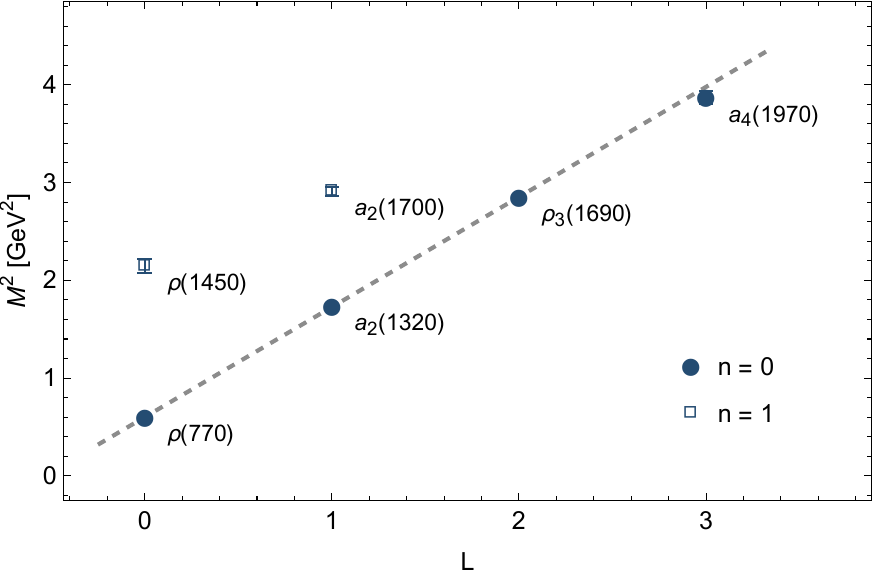}}
\caption{Squared masses of six light mesons of the family \(J=L+1\) against the orbital number \(L\), from the PDG values \cite{PDG2026} of Table~\ref{tab:meson-spectroscopic-tests}. Filled circles are the lowest radial level, \(n=0\), and open squares the first radial excitation, \(n=1\). The dashed line is drawn through \(\rho(770)\) and \(\rho_3(1690)\) only.}
\label{fig:m2-vs-L}
\end{minipage}\hfill
\begin{minipage}[t]{0.48\linewidth}
\vspace{0pt}\centering
\parbox[c][5.4cm][c]{\linewidth}{\centering\scalebox{0.72}{%
\begin{tikzpicture}[
  font=\sffamily\small,
  concept/.style={
    draw,ellipse,line width=0.8pt,
    minimum width=22mm,minimum height=13mm,
    align=center},
  flow/.style={
    -{Latex[length=2.2mm,width=1.4mm]},
    line width=0.75pt}
]
  \node[align=center] at (-2.5,3.05)
    {4-dim Light-Front\\Dynamics};
  \node[align=center] at (2.5,3.05)
    {5-dim Classical\\Gravity};

  \node[concept] (lfd) at (-2.5,1.8) {LFD};
  \node[concept] (ads) at (2.5,1.8) {$\mathrm{AdS}_5$};
  \node[concept] (so) at (0,0) {$\mathrm{SO}(2,1)$};
  \node[concept] (daff) at (0,-2.2) {dAFF};

  \draw[flow] (lfd.south east) --
    node[pos=0.57,left=2pt] {LFQM}
    (so.north west);

  \draw[flow] (ads.south west) --
    node[pos=0.57,right=2pt] {$\mathrm{AdS}_2$}
    (so.north east);

  \draw[flow] (daff.north) --
    node[midway,right=3pt] {$\mathrm{Conf}(\mathbb R^1)$}
    (so.south);

  \node[align=center] at (0,-3.35)
    {1-dim\\Quantum Mechanics};
\end{tikzpicture}%
}}
\caption{Connections between light-front dynamics, AdS descriptions,
and conformal quantum mechanics discussed in
Ref.~\cite{BrodskyEtAl2015Review}.}
\label{fig:brodsky-teramond-reconstruction}
\end{minipage}
\end{figure}

A hadron is a crowded object. It is a confined bound state of interacting quarks and gluons, and yet its excitation patterns are remarkably simple and tractable. For selected meson and baryon families, squared masses follow approximately linear trajectories in orbital and radial excitation numbers \cite{Regge1959,ChewFrautschi1962}, as if a single object were excited step by step. Figure~\ref{fig:m2-vs-L} shows it for six light mesons: against the orbital number \(L\), the squared masses of the lowest radial level lie close to one straight line. Understanding how this simplicity can coexist with the strongly coupled, long-distance dynamics of QCD motivates effective descriptions \cite{Wilson:1974sk,BrodskyEtAl2015Review, FucitoMartelliniZeni1997}. Our central question is: how can several components interior to a hadron support a description organized by a single radial excitation number, and what information about the interior survives in that description?

Knowing the microscopic degrees of freedom does not answer this question. Light-front holographic QCD (LFHQCD) answers a part of it by relating the dynamics of five-dimensional anti-de Sitter space to a semiclassical bound state written in light-front (LF) coordinates. It describes the radial regularities through an effective transverse separation variable and a confining radial equation \cite{KarchKatzSonStephanov2006,BrodskyTeramond2009}. The de Alfaro--Fubini--Furlan (dAFF) conformal mechanics supplies a complementary perspective: a suitable choice of time evolution introduces a scale and discrete bound states while retaining the conformal invariance of the action \cite{BrodskyTeramondDosch2014,dAFF1976}. The scale of confinement is then a choice of time, and we will meet this choice again as a boundary clock. Among the many pictures of confinement in the literature, the dAFF mechanism as realized in LFHQCD is, to our eyes, one of the simplest and most beautiful ways to think about confined states.  In both descriptions, a single radial variable is there from the start. We look for a setting in which several components come first and the single variable has to emerge. The connections in Fig.~\ref{fig:brodsky-teramond-reconstruction} motivate us to rethink the internal composition of confined objects in QCD as boundary graph-networks. We work where three successful ideas meet: low-dimensional topological gauge theory, conformal quantum mechanics, and holographic hadron phenomenology.

If several components are to come first, we have to decide what a model of a confined object must keep. Table~\ref{tab:kept} states our choice. We keep four features: only color singlets are physical, color sources are joined by flux lines and junctions, no constituent is excited in isolation, and the trajectories are linear and set by one scale. We do not keep the area law, and with it a string tension that acts as dynamics \cite{Wilson:1974sk}. The model sits in a topological limit of two-dimensional Yang--Mills theory, and there the coupling adds only a constant offset to a network with fixed labels. Spin and flavor, fermions, longitudinal dynamics and currents are absent in this first model. The collectivity that we will find is therefore a statement about the organization of the spectrum. It is not a derivation of confinement in QCD.

\begin{table}[t]
\centering
\small
\renewcommand{\arraystretch}{1.15}
\begin{tabular}{@{}l>{\raggedright}p{0.41\linewidth}>{\raggedright\arraybackslash}p{0.42\linewidth}@{}}
\toprule
 & A confined object & In the network model\\
\midrule
Kept & Only color singlets are physical & Color Gauss law at every vertex\\
 & Color sources joined by flux lines and junctions & Oriented edges meeting at vertices\\
 & No constituent is excited in isolation & Balance laws leave only joint moves\\
 & Linear trajectories set by one scale & Conformal towers and a clock of scale \(\Omega\)\\
\addlinespace[3pt]
Not kept & Area law, string tension as dynamics & Topological limit; the coupling adds only a constant offset\\
 & Spin and flavor, fermions, longitudinal dynamics, currents & Absent in this first model\\
\bottomrule
\end{tabular}
\caption{What we ask of a confined object, and how the network model realizes it.}
\label{tab:kept}
\end{table}

The kept features are sources, lines between them, and a balance where the lines meet. This is a physical network. A network theory is physical when it organizes and carries quantities such as charge, momentum, or fluid volume. The organization is accomplished by oriented edges through local balance laws at vertices, see \cite{WinnKatifori2026} for a particularly compelling introduction. We therefore re-imagine the interior of a hadron as a physical network. A quark or an antiquark is a sector localized at a node, a color flux line is an oriented edge that carries a charge, and color neutrality is a balance law at every vertex. A radial excitation is then a joint move of the network that every balance law allows. The edges will carry two things at once, color and a conformal weight, and the second is what gets excited.

For our purposes, \(BF_2\) theory gives the exact ingredients we need for a quantum gauge-theoretic realization of this oriented-edge and vertex-balance structure. A \(BF_2\) strip has no local degrees of freedom, so it reduces to an edge. Strips glued at a vertex share one boundary value of the gauge field, so the balance at the vertex is an equation of motion. The Hamiltonian of a strip vanishes, so the choice of time is left to the boundary, where the dAFF mechanism needs it. Our toy model re-imagines and simplifies a hadron's interior as made up of the glued boundaries of oriented two-dimensional topological \(BF_2\) strips with a product gauge group \(G=\widetilde{SL}(2,\mathbb R)\times SU(N_c)\). The compact factor \(SU(N_c)\), the formal topological decoupling limit of two-dimensional Yang--Mills theory \(YM_2\) \cite{Witten1992}, carries color. The non-compact factor \(\widetilde{SL}(2,\mathbb R)\), with a choice of boundary orbits, carries the confining dAFF mechanics and its radial LFHQCD realization. A fixed positive orbit of this factor is the phase space of one dAFF particle. The network perspective extends the low-dimensional bulk-to-boundary perspective of the simplest holography \cite{Janik:2018dll} to multi-sector quantum mechanical networks, with the boundary reductions of topological strips \cite{BlauThompson1991,BlommaertMertensVerschelde2018, CattaneoFelder2001}, Hamiltonian graph composition \cite{MaizaMayrandLaxKirchhoff}, and the graph-operator approach of \cite{BorjaDiazPoloGarayLivine2010}.

Let us say how the model works in its own images. Every strip reduces to an edge that carries a charge between its two ends. A fixed conformal orbit, with its two ends matched, turns each edge into a tower of states, and a quark or an antiquark sector localized at a vertex is a tower as well. Gluing the ends at vertices imposes balance laws, and each law is a lock that lets some towers change height only together. A fixed boundary source is the clock. Our central question becomes a counting problem: how many joint moves do the locks leave to the towers?

Sections~\ref{sec:boundary-framework} and~\ref{sec:clock-and-tower} answer it. The balance laws turn the network into a lattice of admissible occupations, while the color Gauss laws at the vertices select singlets. Under stated positivity and compatibility conditions, a complete single tower of excitations occurs per color channel exactly when the locks leave one joint move, that is, when the kernel of the constraint matrix is one-dimensional. Every tower then climbs at every step, and no sector of the network can be excited alone. We call this color-neutral, constraint-enforced collectivity \emph{network confinement}. Under the ordinary conservation laws of a graph alone, only two classes of networks qualify: the chain, which will be the meson, and the closed loop. Every other network carries more directions than these laws can lock, and reaches one tower only when further matching laws are added, at an interface between glued components or between the legs of a junction. Only one pair of ladders closes the conformal algebra with the clock, and the normalization that turns the raw collective step into them is forced.

Section~\ref{subsec:collective-conformal-algebra} establishes the radial correspondence. Through the collective ladders the tower is unitarily the radial problem of LFHQCD with the scale identified. A collective size observable becomes the squared transverse separation, and the soft-wall dilaton profile comes with it. The states, the operators and the spectrum of the network are thereby mapped to those of the light-front problem.

Section~\ref{sec:meson} works out the meson chain of a quark, an edge and an antiquark. Three towers are locked into one, the collective ladder is the ladder of the edge, and the radial coordinate of the meson is the coordinate of its edge. At the orbit label \(\tfrac12\) an edge that keeps both of its labels is the two-dimensional transverse oscillator: raising both ends is a radial excitation, and the excess of one end over the other is \(L\). The soft wall gives these two moves the same cost in squared mass, which makes \(a_2(1320)\) and \(\rho(1450)\) degenerate while their quoted masses differ by \(146.8\,\mathrm{MeV}\). Two operators of the edge, its imbalance and its count of joint steps in the matched sector, lift this degeneracy. With \(\rho^0(770)\), \(\rho_3(1690)\) and \(\rho(1450)\) as inputs, the masses of \(a_2(1320)\), \(a_4(1970)\) and \(a_2(1700)\) come out within \(1.4\%\) of their quoted values. The edge algebra supplies the two operators. Their coefficients and the linear dependence on the step count are phenomenological choices, and the assignment of \(a_2(1700)\) informed the choice of the second operator.

Section~\ref{subsec:network-composition} composes networks. An interface is one more lock, and a Diophantine rule gives the collective step and the clock of the glued network. A Y-junction and a four-legged network, our candidates for baryon-like and tetraquark-like interiors, carry more directions than their balance laws can lock and reach one tower only after additional locking. This is precisely what allows us to see which correlations a quark--diquark or a diquark--antidiquark organization assumes. Section~\ref{subsec:radial-universality} asks what survives. Of the interior, the radial description retains one number, the lowest weight \(\alpha_\Gamma\) of the collective tower, which we understand as a \emph{radial universality} of interior organization. The radial picture hears the ticking of the clock, but not how many towers are locked behind each tick. Boundary sources and a product of constituent sizes that is not normalized recover a part of what it forgets. Section~\ref{sec:discussion} discusses the results and future directions, and six appendices carry the derivations.

\section{Building the network}
\label{sec:boundary-framework}

In this section we build the network. Every \(BF_2\) strip reduces to an edge that carries a charge between its two ends, and gluing the ends at vertices imposes balance laws. A fixed conformal orbit, with its two ends matched, turns each edge into one discrete tower of states. The color factor goes through the same steps and selects singlets. Counting the moves that the balance laws leave to these towers, in Section~\ref{sec:clock-and-tower}, will then tell us when the network is bound to move as one.

\subsection{One strip is one oriented edge}
\label{sec:bf}

\begin{figure}[t]
\centering
\begin{tikzpicture}[
  x=1cm,y=1cm,font=\small,
  >={Latex[length=2mm]},
  worldline/.style={draw=blue!65!black,line width=1.1pt},
  transport/.style={->,draw=black!70,line width=0.8pt}]
 \fill[blue!3] (0,0) rectangle (7,2.2);
 \draw[black!45,dashed] (0,0)--(7,0);
 \draw[black!45,dashed] (0,2.2)--(7,2.2);
 \draw[worldline,->] (0,0)--(0,2.2);
 \draw[worldline,->] (7,0)--(7,2.2);
 \node[above,align=center] at (0,2.2) {quark boundary\\\(q,\ s=0\)};
 \node[above,align=center] at (7,2.2) {antiquark boundary\\\(\bar q,\ s=1\)};
 \node at (3.5,1.75) {\(BF_2:\ F[A_e]=0,\quad D_{A_e}B_e=0\)};
 \draw[transport] (0,0.9)--node[above] {\(g_e=(g_e^{\rm conf},g_e^{\rm col})\)}(7,0.9);
 \node[below right] at (0,0.9) {\(J_{e,s}\)};
 \node[below left] at (7,0.9) {\(J_{e,t}\)};
 \draw[transport] (-1.1,0.2)--node[left] {\(t\)}(-1.1,1.6);
 \draw[transport] (1,-0.45)--node[below] {\(s\)}(6,-0.45);
\end{tikzpicture}
\caption{The figure illustrates an oriented \(BF_2\) strip with quark and antiquark boundary
sectors connected by the boundary edge. Vertical lines will correspond to the prescribed boundary time while the horizontal arrow orients the charge transport for both the color and conformal sides. Bulk reduction gives the phase-space variables \(g_e,p_e\) and
endpoint charges \(J_{e,s}=\operatorname{Ad}_{g_e}^{*}p_e\),
\(J_{e,t}=p_e\). The strip coordinate \(s\) is auxiliary.}
\label{fig:meson-bf-strip}
\end{figure}
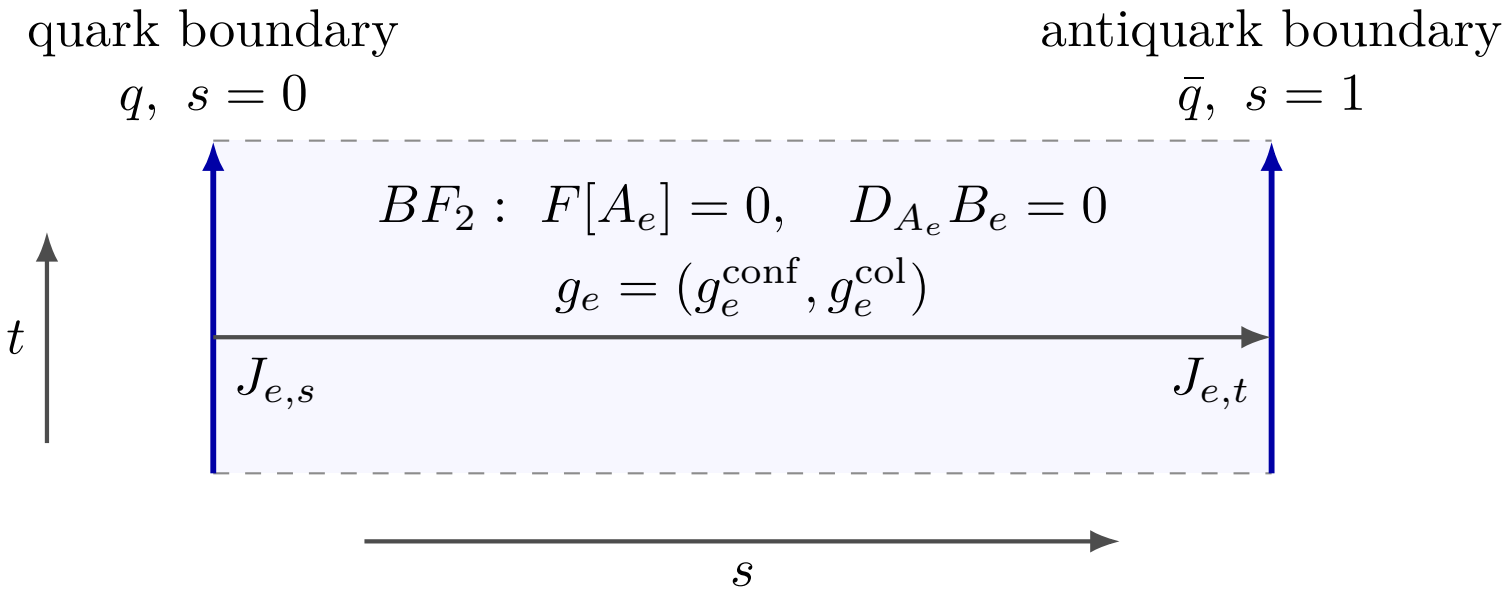

A \(BF_2\) theory has no local degrees of freedom, so we expect a strip to leave only what sits at its two ends. Let us see that this is one group element and one charge. Let \(e:s(e)\longrightarrow t(e)\) be an oriented edge and
\(M_e=\mathbb R_t\times[0,1]_s\) its associated strip, drawn in Fig.~\ref{fig:meson-bf-strip}. For a gauge
group \(G\) with Lie algebra \(\mathfrak g\), write
\begin{equation}
 S_e^{BF}
 =
 S_{e,\mathrm{bulk}}^{BF}+S_{\partial,e},
 \qquad
 S_{e,\mathrm{bulk}}^{BF}
 =
 \int_{M_e}\!\langle B_e,F[A_e]\rangle,
 \label{eq:bf-strip-action}
\end{equation}
where \(A_e\) is a connection, \(B_e\) is a coadjoint-valued scalar,
and \(S_{\partial,e}\) specifies the boundary choice
\cite{BlauThompson1991}. Bulk variation gives
\begin{equation}
 F[A_e]=0,
 \qquad
 D_{A_e}B_e=0.
 \label{eq:bf-strip-eom}
\end{equation}
The connection is flat, and the charge is covariantly transported. To see which boundary variables survive, we expand the gauge field as \(A=A_t\,\dd t+A_s\,\dd s\),
with orientation \(\dd t\wedge\dd s\). The bare bulk action reads
\begin{equation}
 S_{e,\mathrm{bulk}}^{BF}
 =
 \int\!\dd t\int_0^1\!\dd s\,
 \left[
 \langle B,\dot A_s\rangle
 +\langle A_t,D_sB\rangle
 \right]
 -\int\!\dd t\,
 \left.\langle B,A_t\rangle\right|_0^1.
 \label{eq:bf-canonical-form}
\end{equation}
Here \(D_sB=\partial_sB+\operatorname{ad}^*_{A_s}B\). The temporal connection is a multiplier that imposes \(D_sB=0\), and the last term sits at the two ends of the strip. On the interval every \(A_s\) can be written as \(A_s=h^{-1}\partial_s h\) with a group-valued \(h(s)\). On \(D_sB=0\) the symplectic potential is then a total derivative in \(s\), and only the two ends contribute to it. Appendix~\ref{app:strip-details} carries out the steps. They leave a holonomy
\(g_e\in G\) and its conjugate charge \(p_e\in\mathfrak g^*\):
\begin{equation}
 \mathcal P_e=T^*G,
 \qquad
 \Theta_e=\langle p_e,g_e^{-1}\delta g_e\rangle.
 \label{eq:bf-cotangent-reduction}
\end{equation}
Thus the bulk reduction gives a boundary phase space which we will use as our playground of transport and charge matching. A quadratic boundary Hamiltonian in this sense provides particle-on-group mechanics \cite{Janik:2018dll,BlommaertMertensVerschelde2018}. For our prescription, we will instead reduce to a conformal orbit, such that the collective network Hamiltonian is of the dAFF type.

An edge is a channel that carries one charge from its source to its target. Independent changes of the source and target frames act as
\(g_e\mapsto u_sg_eu_t^{-1}\) and
\(p_e\mapsto\operatorname{Ad}_{u_t}^*p_e\).
The endpoint charges are \(J_{e,s}=\operatorname{Ad}_{g_e}^*p_e\) and \(J_{e,t}=p_e\), and the Hamiltonian action of endpoint-frame transformations has the moment map \(\mu_e=(J_{e,s},-J_{e,t})\). The relative sign is the difference between the left source action and the right target action. The transport along the edge relates the charges by
\begin{equation}
 J_{e,s}
 =
 \operatorname{Ad}_{g_e}^*J_{e,t}.
 \label{eq:charge-transport}
\end{equation}
The two ends of an edge thus see one charge, transported by the holonomy, with opposite signs. These are the incidence signs of an oriented edge. The bulk has disappeared: an edge keeps a holonomy, a charge, and a sign at each end.

We choose \(G=\widetilde{SL}(2,\mathbb R)\times SU(N_c)\). Hence, the classical, unreduced edge phase space becomes a product, \(\mathcal P_e^{BF}=T^*\widetilde{SL}(2,\mathbb R)\times T^*SU(N_c)\), and its total symplectic potential is additive.
The product symplectic structure gives vanishing Poisson brackets
between functions of different factors. The conformal factor will carry the radial excitations and the color factor the neutrality, and the two do not mix.

\subsection{Gluing at a vertex: gauging becomes constraints}
\label{subsec:vertex-gluing}

We now join the edges at vertices, and we expect the rule of every physical network: what flows into a vertex must flow out. Let us see how the boundary action produces it.

Our networks are finite graphs without self-loops; parallel edges are allowed. For bookkeeping, let us define the signed incidence coefficient:
\begin{equation}
 \sigma_{ve}=
 \begin{cases}
 +1,&v=s(e),\\
 -1,&v=t(e),\\
 0,&v\notin\partial e.
 \end{cases}
 \label{eq:incidence-sign}
\end{equation}
It records whether an edge points away from or toward the vertex \(v\). The vertex itself may also carry localized boundary sectors with coadjoint orbit charges \cite{Kirillov2004}, \(J_{v\alpha}=\operatorname{Ad}_{u_{v\alpha}}^*\lambda^0_{v\alpha}.\) Write \(\lambda^0_{v\alpha}=\epsilon_{v\alpha}\lambda_{k_{v\alpha}}\), where the orbit sign \(\epsilon_{v\alpha}=\pm1\) is fixed orbit data and \(\lambda_{k_{v\alpha}}\) is a positive-sheet representative. In the meson chain of Section~\ref{sec:meson} these sectors are the quark and the antiquark. For a simultaneous transformation of the common vertex frame the moment map is
\begin{equation}
 \mu_v
 =
 \sum_e\sigma_{ve}J_{e,v}
 +\sum_\alpha J_{v\alpha}.
 \label{eq:vertex-moment-map}
\end{equation}

The boundary action imposes the vanishing of this moment map, because everything that meets at a vertex shares one boundary value of the temporal connection. For an incoming and an outgoing edge with the boundary gauge field \(A_{t,\mathrm{in}}(1)=A_{t,\mathrm{out}}(0)=-a_v\), the endpoint term in Eq.~\eqref{eq:bf-canonical-form} is
\(-\langle a_v,J_{\mathrm{out},s}-J_{\mathrm{in},t}\rangle\). The localized orbit contributes \(-\langle a_v,J_{v\alpha}\rangle\). Together they give \(-\langle a_v,\mu_v\rangle\), and varying the non-dynamical boundary connection \(a_v\) imposes \(\mu_v=0\). Hence, the charge-balance law is produced from the action on the boundary phase space once the gauged subgroup has been specified.

How much of the vertex group we gauge differs for the two factors. For color, we gauge the full \(SU(N_c)\) group at each vertex to impose
all components of the color Gauss law
\begin{equation}
 \mathcal J_v
 =
 \sum_e\sigma_{ve}I_{e,v}
 +\sum_\alpha I_{v\alpha}
 =0.
 \label{eq:color-moment-map}
\end{equation}
Here \(I_{e,v}\) and \(I_{v\alpha}\) are the color components of the endpoint and localized charges. For the conformal factor, we gauge only the lifted elliptic subgroup at the vertex, \(G_{\mathrm{ell}}=\exp(\mathbb RK_0)\). This restricts the gauged connection to a combination of elliptic weights, as desired, while leaving the other generators available for constructing collective transitions.
Only the \(K_0\) component of the conformal \(A_t\) is promoted to the varied vertex field \(a_v^0\) at a glued endpoint; its remaining components are held fixed at zero there.
Let us define the localized weights by
\begin{equation}
 W_{e,v}=\langle J_{e,v},K_0\rangle,
 \qquad
 W_{v\alpha}=\langle J_{v\alpha},K_0\rangle.
\end{equation}
Variation of \(a_v^0\) gives the Abelian vertex law
\begin{equation}
 C_v
 =
 \sum_e\sigma_{ve}W_{e,v}
 +\sum_\alpha W_{v\alpha}
 =0.
 \label{eq:elliptic-vertex-law}
\end{equation}
Thus, the vertex law balances weights at each junction. The varied part of the boundary \(A_t\) has become the constraints: a Gauss law for color, and one weight balance per vertex for the conformal factor. The weights are signed moment-map components. Once the vertex laws and edge matchings are written, \(W_a\) will denote the positive magnitude, and the orbit signs will be absorbed into the coefficients of the constraints. Appendix~\ref{app:strip-details} fixes these conventions and checks the residual elliptic gauge symmetry.

\subsection{Fixing the orbit: each end of the edge becomes a tower}
\label{sec:orbit-quantization}

The weights are still continuous. An edge still has the whole conformal group in its phase space, and we expect a discrete tower only after two choices. We fix a positive conformal orbit, which picks the representation, and we impose equality between its endpoint weights, which reduces its two endpoint occupation labels to one. Coadjoint orbit reductions were studied in~\cite{JorjadzeORaifeartaighTsutsui1994}.

The first choice is the orbit. The transport~\eqref{eq:charge-transport} brings \(J_s\) and \(J_t\) onto the same coadjoint
orbit. To select a positive time-like orbit, one should impose
\begin{equation}
 S_{\mathrm{orb},e}
 =-\int\!\dd t\,\nu_e(t)
   [\mathscr C(p_e)-k_e^2],\qquad
 \mathscr C(p)=p_0^2-p_1^2-p_D^2,\qquad p_{0,e}>0.
 \label{eq:orbit-selection-action}
\end{equation}
Here the source \(\nu_e\) is varied and the orbit label \(k_e\) is fixed.
We use the quantization convention in which \(k_e\) denotes
the lowest weight.
The components \(p_0=\langle p,K_0\rangle\), \(p_1=\langle p,K_1\rangle\) and \(p_D=\langle p,D\rangle\) are taken along the elliptic generator \(K_0\) and the two hyperbolic generators \(K_1\) and \(D\) of Appendix~\ref{sec:daff}, so that \(p_0\) is the elliptic weight. On the sheet \(p_0>0\) of \(\mathscr C=k_e^2\) the weight is bounded below, \(p_0\geq k_e\). This bound is the classical seed of a lowest-weight tower.

Since \(\mathscr C\) is coadjoint-invariant, the constraint commutes with the endpoint charges. Its flow moves the group element \(g\) along the stabilizer orbit and preserves both endpoint charges. A regular positive elliptic orbit of the universal cover has a lifted stabilizer that is isomorphic to \(\mathbb R\)
\cite{AshokTroost2022}. Quotienting this flow leaves the pair of endpoint orbits
\begin{equation}
 \mathcal P_{e,k}^{\mathrm{orb}}
 \simeq\mathcal O_k^+\times\overline{\mathcal O_k^+}.
 \label{eq:orbit-pair-reduction}
\end{equation}
The bar implies an opposite symplectic form. In the chart of Eq.~\eqref{eq:orbit-halfplane-chart} a positive orbit is the half-plane \((q>0,p)\) of dAFF mechanics: each end of an edge is classically one dAFF particle.

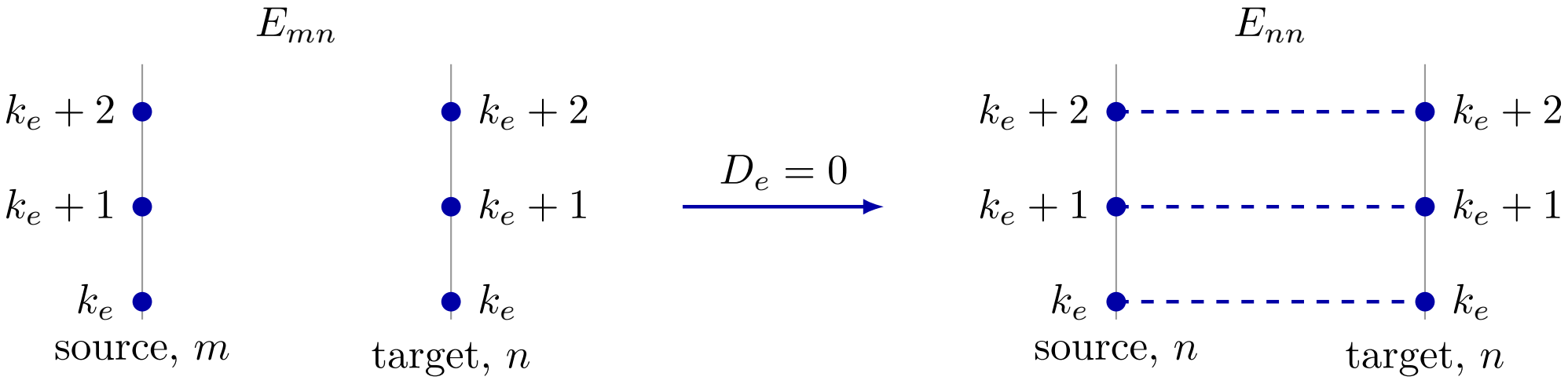
\begin{figure}[t]
\centering
\begin{tikzpicture}[font=\small]
  \begin{scope}
    \draw[towerrail] (0,-.15)--(0,2.0);
    \draw[towerrail] (2.6,-.15)--(2.6,2.0);
    \foreach \hh/\lev in {0/{k_e},.8/{k_e+1},1.6/{k_e+2}} {
      \node[towerdot,label=left:{\(\lev\)}] at (0,\hh) {};
      \node[towerdot,label=right:{\(\lev\)}] at (2.6,\hh) {};
    }
    \node[below] at (0,-.2) {source, \(m\)};
    \node[below] at (2.6,-.2) {target, \(n\)};
    \node[above] at (1.3,2.05) {\(E_{mn}\)};
  \end{scope}
  \draw[towermove] (4.55,.8)--node[above] {\(D_e=0\)}(6.25,.8);
  \begin{scope}[xshift=8.2cm]
    \draw[towerrail] (0,-.15)--(0,2.0);
    \draw[towerrail] (2.6,-.15)--(2.6,2.0);
    \foreach \hh/\lev in {0/{k_e},.8/{k_e+1},1.6/{k_e+2}} {
      \draw[towerlock,dashed] (0,\hh)--(2.6,\hh);
      \node[towerdot,label=left:{\(\lev\)}] at (0,\hh) {};
      \node[towerdot,label=right:{\(\lev\)}] at (2.6,\hh) {};
    }
    \node[below] at (0,-.2) {source, \(n\)};
    \node[below] at (2.6,-.2) {target, \(n\)};
    \node[above] at (1.3,2.05) {\(E_{nn}\)};
  \end{scope}
\end{tikzpicture}
\caption{The two ends of an edge on a fixed orbit. Left: each end is a tower, with floors at \(k_e+m\) and \(k_e+n\) as in Eq.~\eqref{eq:orbit-two-endpoint-spectra}. Right: the edge matching \(D_e=0\) keeps equal floors, and the edge becomes one tower with a single label \(n\).}
\label{fig:edge-towers}
\end{figure}

Let us quantize one positive orbit. It gives the positive lowest-weight module \(\mathcal D_k^+\), which exists for every \(k>0\) \cite{Kitaev2017}. We write \(|n,k\rangle\) for its normalized basis, on which the generators act with the laddering coefficients of Eq.~\eqref{eq:k0-spectrum}; the holomorphic realization on the disk is in Appendix~\ref{app:orbit-geometry}. The quantum Casimir is \(k(k-1)\), and the difference from the classical invariant \(k^2\) reflects the choice of quantization. Quantization of the opposite symplectic form gives the dual module \((\mathcal D_k^+)^*\) \cite{Kitaev2017}. Thus, our orbit Hilbert space \(\mathcal H_{e,k}^{\mathrm{orb}}
=\mathcal D_k^+\widehat\otimes(\mathcal D_k^+)^*
\simeq\operatorname{HS}(\mathcal D_k^+)\) is isomorphic to the space of Hilbert--Schmidt operators, with the orthonormal matrix basis \(E_{mn}=|m,k\rangle\langle n,k|\). In this basis, the endpoint frames act with \(E\mapsto U_k(u_s)EU_k(u_t)^{-1}\), and the left and right multiplication by the elliptic operator \(\widehat K_0\) gives the positive endpoint weights:
\begin{equation}
 \widehat W_sE_{mn}=(m+k)E_{mn},\qquad
 \widehat W_tE_{mn}=(n+k)E_{mn}.
 \label{eq:orbit-two-endpoint-spectra}
\end{equation}
The quantization on a fixed orbit still leaves two independent occupation labels, \(m\) and \(n\), one for each end of the edge, as in the left panel of Fig.~\ref{fig:edge-towers}. Two labels are one too many for an elementary tower.

\subsection{Matching the two ends leaves one tower per edge}
\label{subsec:edge-matching}

The second choice gives the edge a single excitation label. We assign each internal strip a common elliptic weight, so that the weights at its two endpoints are matched. This is implemented by the diagonal matching condition on the weights
\begin{equation}
 D_e=W_{e,t}-W_{e,s}=0.
 \label{eq:diagonal-edge-constraint}
\end{equation}
This edge matching is imposed and is not a consequence of the strip reduction: the transport~\eqref{eq:charge-transport} fixes the orbit and leaves \(W_{e,s}\) and \(W_{e,t}\) independent. What the reduction does provide is that \(D_e\) commutes with the vertex laws and with any clock built from the weights, so that its eigenvalue is a conserved label of the edge. For an edge with orbit label \(k_e=\tfrac12\), Section~\ref{subsec:orbital-edge-label} shows that \(-D_e\) is the orbital angular momentum of a transverse oscillator and that \(D_e=0\) is the projection on its \(s\)-wave; for \(k_e\neq\tfrac12\) the matching remains a postulate.

Quantization gives
\begin{equation}
 \widehat D_e=\widehat W_t-\widehat W_s,\qquad
 \widehat D_eE_{mn}=(n-m)E_{mn},\qquad
 \ker\widehat D_e
 =\overline{\operatorname{span}}\{E_{nn}:n\geq0\}.
 \label{eq:orbit-diagonal-kernel}
\end{equation}
The zero spectral projector of \(\widehat D_e\) leaves the orthonormal basis \(E_{nn}\), with one occupation label per edge. To have neighboring transitions within the matched space of the edge, define
\(\mathsf B_+(E)=\widehat K_+E\widehat K_-\), which raises \(E_{nn}\) with the coefficient \(a_n^2\), where
\(a_n=\sqrt{(n+1)(n+2k)}\).
A positive normalization converts this to the elementary
discrete-series coefficient \(a_n\); it is written out in Eq.~\eqref{eq:orbit-edge-normalized-ladders} of Appendix~\ref{app:orbit-geometry}. The normalized ladders act as
\begin{equation}
 \widehat K_{e,+}E_{nn}
 =\sqrt{(n+1)(n+2k)}E_{n+1,n+1},\qquad
 \widehat K_{e,-}E_{nn}
 =\sqrt{n(n+2k-1)}E_{n-1,n-1}.
 \label{eq:orbit-edge-discrete-series-action}
\end{equation}
We identify \(|n,k\rangle_e\equiv E_{nn}\). A matched edge is one elementary tower: one label \(n\), one step up and one step down. The same pattern, a joint step that needs a normalization before it closes the algebra, will return for the whole network in Section~\ref{subsec:collective-ladders}. When \(k\geq\tfrac12\) and \(\Omega>0\), one can find a unitary map \(E_{nn}\mapsto\psi_{n,k}^{(\Omega)}(q)\) which implements the matched edge in the Friedrichs-domain dAFF modes of~\eqref{eq:daff-coordinate-wavefunction} \cite{DerezinskiRichard2017}. An orbit is a dAFF phase space, and its tower is the dAFF spectrum.

The localized sectors are towers of the same kind. With the positive \(\lambda_{k_{v\alpha}}\), the fixed sign \(\epsilon_{v\alpha}=+1\) gives \(\mathcal D_{k_{v\alpha}}^+\), while \(\epsilon_{v\alpha}=-1\) reverses the orbit symplectic form and gives its dual. In the half-plane chart each localized sector is again one dAFF particle on its own half-line.

The edge and vertex laws form an Abelian first-class system, and they give a meaning to sewing the elementary spectral channels into a physical network.
The reason is simple: all weights Poisson-commute, because \(W_{e,s}\) and \(W_{e,t}\) sit on the commuting source and target factors and each factor contributes only its \(K_0\) component, while different edges, localized sectors and color charges live on different factors. The interior of the hadron is now a set of towers tied by balance laws.

\subsection{The color sector}
\label{subsec:color-sector}

The color factor goes through the same steps, and it is the part that makes the network a hadron. On an edge the color phase space is \(T^*SU(N_c)\), and the color holonomy transports the color charge from one end to the other as in Eq.~\eqref{eq:charge-transport}. Quantized, the color phase space of an edge is the space of square-integrable functions of its holonomy, which splits into one block \(R\otimes R^*\) for every irreducible representation \(R\). A localized sector carries a fixed representation, the fundamental for a quark and its dual for an antiquark. The product of these edge and sector spaces is the kinematical color space \(\mathcal H_\Gamma^{\mathrm{color,kin}}\) of Section~\ref{sec:quantization}, and \(R_a\) below is the representation on the leg \(a\) of a vertex. At a vertex the full group is gauged, so all components of the color charge add up to zero, Eq.~\eqref{eq:color-moment-map}. Upon quantization, this becomes the selection of the invariant-tensor space
\(\mathcal H_v^{\mathrm{color}}
=\operatorname{Inv}_{SU(N_c)}
\left(\bigotimes_{a\ni v}R_a^{(\mathrm{or})}\right)\),
where the orientation determines whether a leg carries \(R_a\) or its dual \(R_a^*\): at every vertex the colors must combine into a singlet. For the meson chain this is the normalized quark--antiquark invariant \((\iota_M)^a{}_b=\delta^a{}_b/\sqrt{N_c}\). The invariants of the closed loop and of the junctions appear in Sections~\ref{subsec:incidence-chain-restriction} and~\ref{subsec:network-composition}.

The compact factor of the product group can be seen as the formal zero-coupling limit of two-dimensional Yang--Mills theory at fixed area; please see Appendix~\ref{app:ym-bf-network} for brief details. This decoupling limit provides the vertex color Gauss laws, which are gauge-invariant charge-balance conditions on the physical networks. The limit keeps the rules of transport and gluing and loses only the weights: the sewing identity that lets us cut and glue strips survives, and the area-dependent string tension vanishes \cite{NguyenTanizakiUnsal2021}. Restoring the coupling adds one function to an edge, the quadratic Casimir of its charge multiplied by the coupling and by the length of the edge. This function commutes with every charge of the network. The whole Yang--Mills content of a network with fixed labels is therefore the constant offset of Eq.~\eqref{eq:app-ym-network-offset}, and this is why a topological bulk is enough for our question.

\section{The clock and the collective tower}
\label{sec:clock-and-tower}

We have towers, locks and color singlets, and nothing moves yet: the \(BF_2\) strip has a vanishing Hamiltonian. In this section we say what is able to move, we make it move, and then we count. The answer to our central question will be the dimension of a kernel.

\subsection{What a clock is}
\label{subsubsec:surviving-clock}

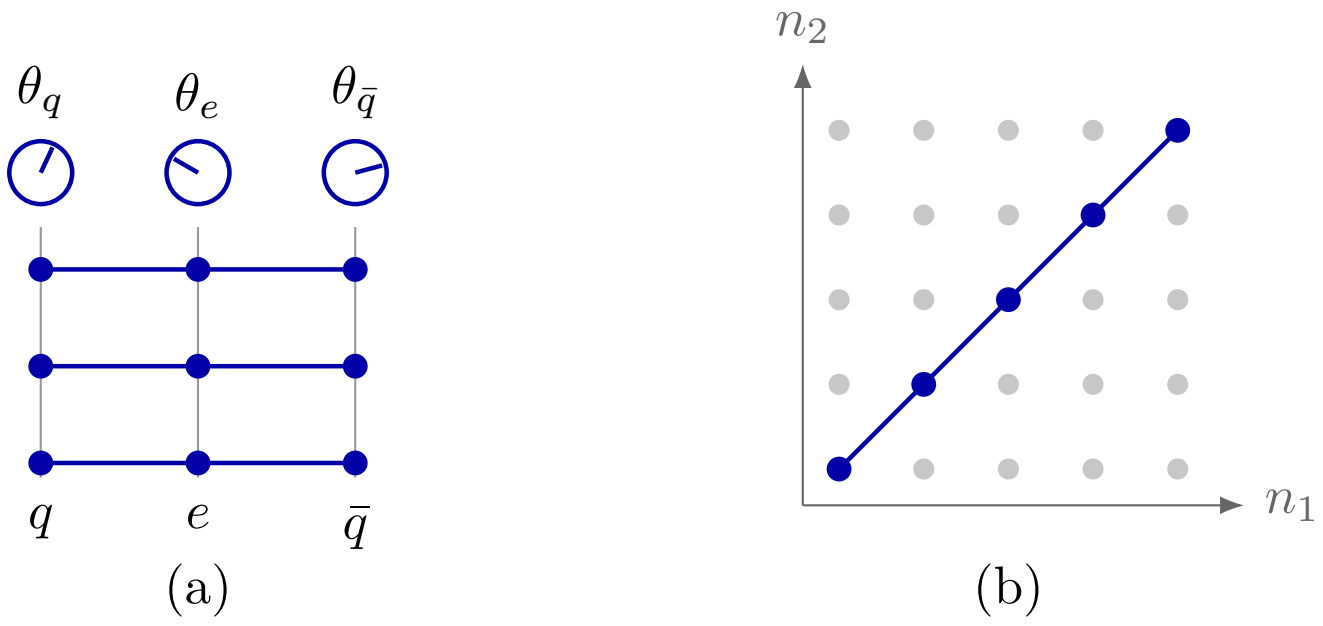
\begin{figure}[t]
\centering
\begin{tikzpicture}[font=\small,scale=.8]
  \begin{scope}
    \foreach \xx/\sector in {0/q,1.3/e,2.6/{\bar q}} {
      \draw[towerrail] (\xx,-.12)--(\xx,1.95);
      \node[below] at (\xx,-.18) {\(\sector\)};
    }
    \foreach \yy in {0,.8,1.6} {
      \draw[towerlock] (0,\yy)--(2.6,\yy);
      \foreach \xx in {0,1.3,2.6}
        \node[towerdot] at (\xx,\yy) {};
    }
    \foreach \xx/\ang/\nm in {0/65/{\theta_q},1.3/150/{\theta_e},
                              2.6/15/{\theta_{\bar q}}} {
      \draw[towerlock] (\xx,2.4) circle[radius=.26];
      \draw[towerlock] (\xx,2.4)--++(\ang:.23);
      \node[above] at (\xx,2.68) {\(\nm\)};
    }
    \node at (1.3,-1.05) {(a)};
  \end{scope}
  \begin{scope}[xshift=6.6cm,yshift=-.05cm]
    \draw[black!60,-{Latex[length=1.6mm]}] (-.3,-.3)--(3.35,-.3)
      node[right] {\(n_1\)};
    \draw[black!60,-{Latex[length=1.6mm]}] (-.3,-.3)--(-.3,3.35)
      node[above] {\(n_2\)};
    \foreach \i in {0,...,4}
      \foreach \j in {0,...,4}
        \node[circle,fill=black!22,inner sep=1.4pt] at (\i*.7,\j*.7) {};
    \draw[towerlock] (0,0)--(2.8,2.8);
    \foreach \i in {0,...,4}
      \node[towerdot] at (\i*.7,\i*.7) {};
    \node at (1.4,-1.0) {(b)};
  \end{scope}
\end{tikzpicture}
\caption{(a) The quark, edge and antiquark towers of the meson chain, with their floors locked at equal heights and an angle conjugate to each weight. The constraints shift the three angles against each other, and only their sum survives. (b) Occupations of two towers locked at equal height with equal orbit labels. Gray points are kinematical occupations, and the filled points on the diagonal solve \(C_\Gamma(n+k)=0\).}
\label{fig:clock-lattice}
\end{figure}

The constraints select compatible weights, but they do not make anything move. Let us first see which motion can survive them. On its orbit each sector is an action--angle pair: its weight \(W_A\) and the conjugate angle \(\Theta_A\), a dial on top of each tower as in Fig.~\ref{fig:clock-lattice}(a). Imposing all the edge matchings and the independent vertex laws, one can collect the surviving weights in
\(W=(W_1,\ldots,W_S)^T\), with
\(C_{\mathrm{red}}W=0\). The constraints are first class, so each of them does two things. It fixes a combination of weights, and it generates a shift of the conjugate angles. The multipliers therefore turn the dials against each other along \(\operatorname{im}C_{\mathrm{red}}^T\), and these relative angles are gauge directions. What escapes lies along the kernel. For a direction \(r\) with \(C_{\mathrm{red}}r=0\), the angle \(\vartheta=r^T\Theta\) is gauge invariant. Its partner is a weight \(Q_h=h^TW\), a linear combination of the weights that turns this angle at the rate \(h^Tr\). We call this pair a clock: a collective angle of the whole network, and the weight that turns it. For the meson chain the two constraints leave only the sum of the three angles, \(\vartheta_M=\theta_q+\theta_e+\theta_{\bar q}\) of Section~\ref{sec:meson}.

The clock is a class modulo the constraints. A shift of \(h\) by an element of \(\operatorname{im}C_{\mathrm{red}}^T\) is absorbed by the multipliers and leaves the physical spectrum unchanged, so a representative can be taken in \(\ker C_{\mathrm{red}}\); Appendix~\ref{app:clock-class} gives the classification.

\subsection{The clock becomes the Hamiltonian}
\label{subsec:clock-hamiltonian}

The clock exists, but its hand does not move. A topological bulk leaves the choice of time to the boundary, and we expect only the part of this choice that respects the constraints to be physical. We prescribe a fixed temporal source \(j(t)\) coupled to
\begin{equation}
 S_{\mathrm{source}}
 =
 -\int\!\dd t\,j(t)Q_h,
 \qquad
 Q_h=h^TW,
 \qquad
 \delta j(t)=0.
 \label{eq:temporal-source}
\end{equation}
This source is not derived from the bulk. We read it as a boundary condition: Eq.~\eqref{eq:At-polarization} permits a fixed boundary value of \(A_t\), and the source is such a value along \(K_0\). The \(j(t)\) coupling gives evolution generated by \(Q_h\). It is easier to see in action-angle variables:
\[
 L=\sum_AW_A\dot\Theta_A-j(t)h^TW-\lambda^TC_{\mathrm{red}}W
\]
gives \(\dot W=0\) and
\(\dot\Theta=j(t)h+C_{\mathrm{red}}^T\lambda\).
Every weight enters as \(W_A(\dot\Theta_A-\mathcal A_A)\) with the elliptic connection \(\mathcal A=j(t)\,h+C_{\mathrm{red}}^T\lambda\): the multipliers \(\lambda\) are its varied part and \(j(t)\,h\) is a fixed background, \(\delta j=0\). The source thus sits in the slot of the multipliers. The varied part of the connection gave the constraints of Section~\ref{subsec:vertex-gluing}, and the fixed part cannot be gauged away. It turns the surviving angle, \(\dot\vartheta=j(t)\,h^Tr\), whatever the multipliers are.

Choosing the constant source
\(j(t)=2\Omega\) gives the dAFF normalization
\cite{dAFF1976} and the boundary Hamiltonian
\begin{equation}
 H_{\mathrm{clock}}
 =
 2\Omega Q_h.
 \label{eq:network-clock}
\end{equation}
The scale \(\Omega\) is an input, as it is in the dAFF mechanism, where the choice of the evolution generator introduces the scale. Which combination \(h\) is used, and why the clock ticks once per collective step, is fixed in Section~\ref{subsec:single-ray-criterion}, once the towers exist. With that choice the collective angle advances uniformly, \(\dot\vartheta=2\Omega\), which is the classical counterpart of the level spacing \(2\Omega\).

Before the fixed-orbit selection, the full boundary graph action is
\begin{equation}
 S_\Gamma
 =
 \int\!\dd t\left[
 \Theta_\Gamma(\dot z)
 -2\Omega Q_h
 -\sum_va_v^0C_v
 -\sum_e\lambda_eD_e
 -\sum_v\operatorname{tr}
   (\mathcal A_v\mathcal J_v)
 \right].
 \label{eq:network-boundary-action}
\end{equation}
This is the action for the boundary reduction of the full classical graph: a symplectic term, one clock, and the laws that tie the edges together. Varying \(a_v^0\),
\(\lambda_e\) and \(\mathcal A_v\) imposes the vertex laws, the diagonal edge matching and the color Gauss laws. The fixed-orbit graph action adds the orbit selection of every conformal edge:
\begin{equation}
 S_\Gamma^{\mathrm{orb}}
 =S_\Gamma-\sum_{e\in E_{\mathrm{conf}}}
 \int\!\dd t\,\nu_e[\mathscr C(p_e)-k_e^2].
 \label{eq:orbit-complete-graph-action}
\end{equation}
The Hamiltonian of the network is therefore a weight. To see what it counts, we quantize the network.

\subsection{The quantum network: projectors and physical states}
\label{sec:quantization}

We now quantize the whole network and not one edge. We implement the elliptic and color constraints on the tensor product of the towers, and we expect two commuting projectors, one for each factor of the group. Let the network have \(S\) conformal sectors, the matched edges and the localized orbits, labeled by \(a\). The kinematical space is
\begin{equation}
 \mathcal H_\Gamma^{\mathrm{kin}}
 =
 \left(
 \bigotimes_{a=1}^{S}
 \mathcal D_{k_a}^{\epsilon_a}
 \right)
 \otimes
 \mathcal H_\Gamma^{\mathrm{color,kin}}.
 \label{eq:kinematical-network-space}
\end{equation}
Here the orbit sign \(\epsilon_a=\pm1\) selects the extremal-weight module or its dual.
For either sign, let us define the positive elliptic weight
\(\widehat W_a:=\epsilon_a\widehat K_{0,a}\) with the spectrum
\begin{equation}
 \widehat W_a
 \lvert n_a,k_a;\epsilon_a\rangle
 =
 (n_a+k_a)
 \lvert n_a,k_a;\epsilon_a\rangle,
 \qquad
 n_a\in\mathbb Z_{\geq0}.
 \label{eq:positive-weight-spectrum}
\end{equation}
Each sector is a tower: its ground floor is at the height \(k_a\), and its floors are one unit apart. Let us collect all the independent elliptic laws in \(\widehat C_\ell=\sum_aC_{\ell a}\widehat W_a\), with the coefficient matrix \(C_\Gamma\), which is \(C_{\mathrm{red}}\) of the classical discussion. A physical state is annihilated by every \(\widehat C_\ell\) and by every color generator \(\widehat{\mathcal J}_v^A\). The conformal constraints act linearly in terms of the conformal weights, which means their action has no ordering ambiguity: they are diagonal in the occupation basis, with the eigenvalues \(\sum_aC_{\ell a}(n_a+k_a)\). We define their common kernel by the joint zero spectral projection \(P_{\mathrm{conf}}\) \cite{ReedSimon1980}. The zero is that of the constraint eigenvalue; the allowed states can still have non-zero weights and energy measured by the clock. For the compact group, the normalized Haar average over the vertex groups is the orthogonal projector \(P_{\mathrm{color}}\) of the full color gauging. The quantization for non-compact groups without spectral projection requires further care \cite{GiuliniMarolf1999}.
The conformal and color operators act on different factors, which means they commute:
\begin{equation}
 [P_{\mathrm{conf}},P_{\mathrm{color}}]=0,
 \qquad
 P_{\mathrm{phys}}
 =
 P_{\mathrm{conf}}P_{\mathrm{color}}.
\end{equation}

Every elliptic law is now a linear equation for integers, so we expect the physical states to sit on a lattice. The elliptic weights are \(W=n+k\) with the condition \(n\in\mathbb Z_{\geq0}^{S}\); hence, the admissible set is the solution of
\begin{equation}
 \mathcal N_\Gamma(k)
 =
 \left\{
 n\in\mathbb Z_{\geq0}^{S}
 \;\middle|\;
 C_\Gamma(n+k)=0
 \right\}.
 \label{eq:allowed-occupation-set}
\end{equation}
The use of the universal cover allows us not to impose compact-rotation quantization on the individual
\(k_a\) \cite{AshokTroost2022} prematurely: the integer condition is solved through the network rather than implied by the global properties of the group. For instance, an admissible solution \(n_1+k_1=n_2+k_2\) requires
\(k_1-k_2\in\mathbb Z\): towers locked at equal height can meet only if their ground floors differ by a whole number of steps. When \(C_\Gamma\) has integral entries and \(k_a>0\), the occupation set is non-empty if and only if \(\ker C_\Gamma\) contains a strictly positive vector and \(-C_\Gamma k\) belongs to the integer image \(C_\Gamma\mathbb Z^S\) \cite{Newman1972}. Independently, the color reduction gives the intertwiner space \cite{Baez1996}:
\begin{equation}
 \mathcal I_\Gamma
 :=
 \operatorname{Inv}_{\prod_vSU(N_c)_v}
 \mathcal H_\Gamma^{\mathrm{color,kin}}.
 \label{eq:graph-color-intertwiners}
\end{equation}
The physical Hilbert space takes the form
\begin{equation}
 \mathcal H_\Gamma^{\mathrm{phys}}
 =
 \bigoplus_{n\in\mathcal N_\Gamma(k)}
 \mathbb C\lvert n,k,\epsilon\rangle
 \otimes\mathcal I_\Gamma.
 \label{eq:physical-network-space}
\end{equation}
A network exists only when its towers can be matched and its colors neutralized, and its states are then the points of an occupation lattice, each with a color intertwiner. Figure~\ref{fig:clock-lattice}(b) shows the lattice of two locked towers. How many directions does this lattice have?

\subsection{One collective tower: network confinement}
\label{subsec:single-ray-criterion}

When does the network have a single excitation number? Each sector is a tower, and each matching law is a lock that lets some towers change height only together. With \(S\) towers and \(S-1\) independent locks, one joint move is left: all the towers climb together. One lock fewer leaves two independent moves, and one more leaves none. Let us make this precise. A non-empty occupation set gives a complete sector in each fixed color channel that forms a single elementary excitation tower, a primitive affine ray, if and only if
\begin{equation}
 \dim_{\mathbb R}\ker C_\Gamma=1.
 \label{eq:single-ray-nullity}
\end{equation}
When the kernel is one-dimensional, its integer lattice is generated by a primitive vector \(r\). Since \(n_*+k>0\) lies in the kernel for any admissible \(n_*\), the generator can be chosen strictly positive, and every integer solution differs from \(n_*\) by an integer multiple of \(r\). The requirement of non-negativity then selects the first solution and allows every forward step. Conversely, a kernel of dimension \(d>1\) contains \(d\) independent positive integer steps. Each step generates its own admissible occupations from any existing state, and this excludes a complete affine ray. The dimension of the kernel counts the independent occupation directions, while a one-dimensional kernel enforces one collective step for every elementary sector.

The positive primitive step generator \(r\) orders all admissible solutions:
\begin{equation}
 n(N)=n^{(0)}+Nr,\qquad N\in\mathbb Z_{\geq0},\qquad
 C_\Gamma r=0,\qquad n^{(0)}-r\not\geq0.
 \label{eq:affine-ray}
\end{equation}
Here the greatest common divisor $\gcd(r_1,\ldots,r_S)=1$ makes $r$ the smallest collective step. Notice that the first collective state need not put any one of the elementary sectors in its individual ground state: the network starts at the first height where every tower has a floor. The step satisfies \(r_a>0\), which means that every elementary sector participates in each collective excitation.

We now put the clock on this tower, with one tick per collective step: a positive unit-increment clock with the linear source \(Q_h=h^TW\), under the conditions
\begin{equation}
 h^Tr=1,\qquad
 \alpha_\Gamma=h^T(n^{(0)}+k)>0,\qquad
 Q_h(N)=N+\alpha_\Gamma.
 \label{eq:primitive-clock-spectrum}
\end{equation}
A choice of this type always exists for every non-empty admissible ray with \(r>0\). Let us take $h=e_a/r_a$ for any $r_a>0$.
For a complete tower,
\begin{equation}
 W^{(0)}=n^{(0)}+k=\alpha_\Gamma r,
 \label{eq:canonical-full-ray-intercept}
\end{equation}
because \(n^{(0)}+k\) lies in \(\ker C_\Gamma=\mathbb R\,r\), and \(h^Tr=1\) fixes the factor to be \(\alpha_\Gamma\). Every sector reads \(r_a\) times the same clock.
The intercept \(\alpha_\Gamma\) is the only orbit datum that the radial description will retain. It is the lowest level of the tower, the first admissible height; Eq.~\eqref{eq:single-tower-intercept} of Appendix~\ref{app:orbit-geometry} gives it in closed form, and for \(r=(1,\ldots,1)\) it is the highest ground floor, \(\alpha_\Gamma=k_{\max}\).

The condition \(h^Tr=1\) is not a consequence of the constraints, but it follows from a faithfulness condition on the residual elliptic \(U(1)\), spelled out in Appendix~\ref{app:clock-class}. The collective angle goes once around per tick, and a clock whose hand went \(c\) times around per tick would not tell the levels apart faithfully. The condition fixes the generator and not its coefficient: \(2\Omega Q_h\) and \(2\Omega'Q_h\) are equally faithful. That \(\Omega\) is common to all networks is therefore an explicit assumption.

On top of this, the fixed boundary source gives the dAFF level spacing, and the LFHQCD calibration interprets the spacing in terms of the confinement scale:
\begin{equation}
 \widehat H_{\mathrm{clock}}=2\Omega\widehat Q_h,\qquad
 \Omega=\kappa^2,\qquad
 M_{\mathrm{rad},N}^2
 =2H_{\mathrm{clock},N}=4\kappa^2(N+\alpha_\Gamma).
 \label{eq:quantum-clock-calibration}
\end{equation}
In this calibration the boundary time carries the dimension of an inverse squared mass, so that \(H_{\mathrm{clock}}\) is a squared mass. The collective tower is a linear radial trajectory: the scale sets its slope and \(\alpha_\Gamma\) its intercept.

Hence, the matching laws for excitations enforce collectivity for the network. The collective displacement \(r\) stays on the matching surface, since
\(C_\Gamma r=0\), whereas a displacement \(e_a\) of a single sector leaves that surface, \(C_\Gamma e_a\neq0\).
Indeed, \(C_\Gamma e_a=0\) would place \(e_a\) in the kernel, which is spanned by the strictly positive \(r\).
No sector of the network can be excited alone. Combined with the invariant color tensors of the color Gauss laws, one produces a color-neutral sector whose excitation steps involve the entire network. We refer to this constraint-enforced organization of the spectrum as \emph{network confinement}. Please see Fig.~\ref{fig:collective-radial-correspondence}(a) for a visualization. It is the set of constraints that confines in this sense, and not an area law.

\subsection{Which graphs qualify: the chain and the closed loop}
\label{subsec:incidence-chain-restriction}

Which graphs satisfy the criterion? The elliptic weight flows along the edges like a current. At an uncharged leaf it has nowhere to go, so that branch carries none. What is left is one path from a source to a sink, or a current that circulates. Ordinary incidence matching gives exactly this classification of complete collective towers in connected networks.

Imagine a finite connected graph having no self-loops, with \(V\) fully gauged vertices, \(E\) matched internal edges, and \(m\geq1\) localized sectors which enter as the columns $\epsilon_a e_{v(a)}$, $\epsilon_a=\pm1$, and no additional matching on the rows. While the internal incidence matrix has the rank \(V-1\), a localized column raises the rank to \(V\), providing
\begin{equation}
 d=\dim\ker C_\Gamma=E+m-V=b_1+m-1,
 \qquad b_1=E-V+1.
 \label{eq:incidence-nullity}
\end{equation}
For positivity, we require localized sectors with both signs. A one-dimensional kernel selects \(m=2\) and \(b_1=0\), a tree with one source and one sink, and positivity removes every branch outside the path that joins them; Appendix~\ref{app:incidence-classification} gives the argument.
Along this oriented path all the elliptic weights coincide, and the integer condition requires \(k_a-k_b\in\mathbb Z\). Hence, with \(k_{\max}=\max_a k_a\),
\begin{equation}
 n_a(N)=k_{\max}-k_a+N,\qquad
 r=(1,\ldots,1),\qquad \alpha_\Gamma=k_{\max}.
 \label{eq:unequal-chain-intercept}
\end{equation}
This is the chain: all of its towers climb together, one floor at a time, from the highest ground floor. In Section~\ref{sec:meson} the chain will be the meson.

The second class has no localized sectors. For \(m=0\) a one-dimensional kernel selects \(b_1=1\), and what remains is a single closed cycle whose edge contributions circulate consistently, with \(r=(1,\ldots,1)\). The chain and the closed loop are therefore the two classes of complete collective towers under ordinary incidence matching. The closed loop carries the tower of the chain, Eq.~\eqref{eq:unequal-chain-intercept}, with edges in place of sectors. Its color space has one normalized invariant for each irreducible representation \(R\) that runs around the whole loop, the character \(\chi_R(U_\Gamma)\) of the color holonomy, Eq.~\eqref{eq:closed-loop-color}. In the \(BF_2\) limit all these channels are degenerate, and the Casimir weights of Eq.~\eqref{eq:app-ym-heat-kernel} separate them. A closed color-flux loop without quark sectors is a natural glueball-like candidate.

Hence we also have a rule for joining larger junction networks: a single collective radial channel can be achieved if one introduces independent matching laws, sum rules on the elliptic weights, that constrain the occupation kernel to one dimension. Section~\ref{subsec:network-composition} uses this rule.

\subsection{The ladders are forced into one collective \texorpdfstring{\(\mathfrak{sl}(2,\mathbb R)\)}{sl(2,R)}}
\label{subsec:collective-ladders}

The clock labels the levels of the tower. What takes the network from one level to the next? A ladder operator might not preserve the kernel of the constraints: a single ladder moves one tower and breaks a lock. Thus, we look for Dirac observables, operators which satisfy \([\widehat C_\ell,\widehat{\mathcal O}]=0\) and
\([\widehat{\mathcal J}_v^A,\widehat{\mathcal O}]=0\)
for every \(\ell,v,A\) \cite{HenneauxTeitelboim1992}, and we expect them to move every tower at once.

Let \(\widehat L_{a,+}\) and \(\widehat L_{a,-}\) raise and lower the positive weight of sector \(a\), respectively, so that \([\widehat W_a,\widehat L_{b,\pm}]
=\pm\delta_{ab}\widehat L_{b,\pm}\). These operators become \(K_{\pm,a}\) for the lowest-weight module, while the highest-weight dual exchanges their roles. For the affine ray of Eq.~\eqref{eq:affine-ray} and a color intertwiner \(\iota\), the basis can be written as
\begin{equation}
 \begin{aligned}
 |\Phi_{\Gamma,N}\rangle
 &=
 \bigotimes_{a=1}^{S}
 |n_a^{(0)}+Nr_a,k_a;\epsilon_a\rangle
 \otimes|\iota\rangle,
 \,\,\, N\geq0\,\,\implies\,\,
 \widehat Q_\Gamma|\Phi_{\Gamma,N}\rangle
 =(N+\alpha_\Gamma)|\Phi_{\Gamma,N}\rangle,
 \end{aligned}
 \label{eq:cco-general-physical-basis}
\end{equation}
where \(\widehat Q_\Gamma\) is the restricted clock on the ray. All of the ladder products and commutators given below are evaluated on the common invariant core \(\mathcal D_{\mathrm{fin}}:=\operatorname{span}\{|\Phi_{\Gamma,N}\rangle:N\geq0\}\). One primitive step is implemented by
\begin{equation}
 \widehat R_{\Gamma,+}
 =\prod_{a=1}^{S}\bigl(\widehat L_{a,+}\bigr)^{r_a},
 \qquad
 \widehat R_{\Gamma,-}
 =\widehat R_{\Gamma,+}^{\dagger}.
 \label{eq:cco-raw-shifts}
\end{equation}
Since distinct sectors commute,
\(
 [\widehat C_\ell,\widehat R_{\Gamma,\pm}]
 =\pm(C_\Gamma r)_\ell\widehat R_{\Gamma,\pm}=0.
\)
The shifts act trivially on the color factor and therefore preserve the color Gauss laws. They implement
\((N,\iota)\mapsto(N\pm1,\iota)\), with
\(\widehat R_{\Gamma,-}|\Phi_{\Gamma,0}\rangle=0\).
The repeated-raising coefficients give
\begin{equation}
 \begin{aligned}
 \widehat R_{\Gamma,+}|\Phi_{\Gamma,N}\rangle
 &=A_\Gamma(N)|\Phi_{\Gamma,N+1}\rangle,\qquad
 A_\Gamma(N)^2
 =
 \prod_{a=1}^{S}
 \bigl(n_a(N)+1\bigr)_{r_a}
 \bigl(n_a(N)+2k_a\bigr)_{r_a},
 \end{aligned}
 \label{eq:source-raw-graph-amplitude}
\end{equation}
where $n_a(N)=n_a^{(0)}+Nr_a$ and $A_\Gamma(N)>0$, \((x)_r=x(x+1)\cdots(x+r-1)\), and \((x)_0=1\)
\cite{BrifVourdasMann1996,Kitaev2017}. We call \(A_\Gamma(N)\) the raw amplitude of the network.

The raw collective step is several elementary steps taken at once, \(r_a\) of them in sector \(a\), and it does not step as one tower would. The tower nevertheless has a conformal algebra of its own, and only one. In a fixed color channel the clock has one state per level, so an operator on the tower with charge one under the clock sends \(|\Phi_{\Gamma,N}\rangle\) to a multiple of \(|\Phi_{\Gamma,N+1}\rangle\). If the positive raising
coefficient is $b_N$ and $\widehat{\mathcal K}_0^\Gamma=\widehat Q_\Gamma$,
then $[\widehat{\mathcal K}_-^\Gamma,\widehat{\mathcal K}_+^\Gamma]
=2\widehat Q_\Gamma$ needs
$b_N^2-b_{N-1}^2=2(N+\alpha_\Gamma)$ with $b_{-1}=0$. Hence
\begin{equation}
 b_N^2
 =2\sum_{j=0}^{N}(j+\alpha_\Gamma)
 =(N+1)(N+2\alpha_\Gamma).
 \label{eq:source-unique-ladder-coefficient}
\end{equation}
Up to the phases of the basis, this is the only pair of mutually adjoint ladders that closes with the clock: the collective conformal algebra is unique. The normalization of the raw step is then forced, as the ratio of the two coefficients, and it makes the locked towers step as a single tower of lowest weight \(\alpha_\Gamma\).
With the normalization \(\widehat F_\Gamma\,|\Phi_{\Gamma,N}\rangle
 =\frac{b_N}{A_\Gamma(N)}|\Phi_{\Gamma,N}\rangle,\) the collective generators are defined using closures of their restrictions to \(\mathcal D_{\mathrm{fin}}\)
\begin{equation}
 \begin{aligned}
 \widehat{\mathcal K}_0^\Gamma&=\widehat Q_\Gamma,
 \qquad
 \widehat{\mathcal K}_+^\Gamma
 =\overline{\left.
   (\widehat R_{\Gamma,+}\,\widehat F_\Gamma)
   \right|_{\mathcal D_{\mathrm{fin}}}},
 \qquad
 \widehat{\mathcal K}_-^\Gamma
 =\overline{\left.
   (\widehat F_\Gamma\,\widehat R_{\Gamma,-})
   \right|_{\mathcal D_{\mathrm{fin}}}}.
 \end{aligned}
 \label{eq:source-graph-normalization}
\end{equation}
The overline is the operator closure, which makes the two weighted shifts adjoint. Their action is
\begin{equation}
 \begin{aligned}
 \widehat{\mathcal K}_+^\Gamma|\Phi_{\Gamma,N}\rangle
 &=
 \sqrt{(N+1)(N+2\alpha_\Gamma)}
 |\Phi_{\Gamma,N+1}\rangle,\quad\,
 \widehat{\mathcal K}_-^\Gamma|\Phi_{\Gamma,N}\rangle
 =
 \sqrt{N(N+2\alpha_\Gamma-1)}
 |\Phi_{\Gamma,N-1}\rangle,
 \end{aligned}
 \label{eq:cco-normalized-lowering-action}
\end{equation}
such that \(\widehat{\mathcal K}_-^\Gamma|\Phi_{\Gamma,0}\rangle=0\). The commutators on the finite-span domain are \([\widehat{\mathcal K}_0^\Gamma,
  \widehat{\mathcal K}_\pm^\Gamma]
 =\pm\widehat{\mathcal K}_\pm^\Gamma,
 \,\,\,
 [\widehat{\mathcal K}_-^\Gamma,
  \widehat{\mathcal K}_+^\Gamma]
 =2\widehat{\mathcal K}_0^\Gamma.\) Hence, the collective Casimir of the normalized collective conformal algebra is $\alpha_\Gamma(\alpha_\Gamma-1)$, so the normalized ray realizes a $D_{\alpha_\Gamma}^{+}$ module.
Moreover, the elliptic generator of the same form also governs the boundary evolution, \(\widehat H_{\mathrm{clock}}
=2\Omega\widehat{\mathcal K}_0^\Gamma\).

Let us state what is input here. The algebra is not: it is the only one whose elliptic generator is the clock, and \(\widehat F_\Gamma\) follows from it. The input is its reading. We take the radial observables of the hadron, and first of all its squared radial coordinate, to be generators of this collective algebra, as the dAFF form of the boundary evolution suggests. The raw shifts \(\widehat R_{\Gamma,\pm}\) carry the raw amplitude \(A_\Gamma(N)\), and the normalization \(\widehat F_\Gamma\) removes it, so that \(\widehat{\mathcal K}_\pm^\Gamma\) retain no network data beyond \(\alpha_\Gamma\).

Let us see what the normalization removes. Every elementary step contributes one power of \(N\) at large \(N\), hence \(A_\Gamma(N)\simeq\bigl(\prod_ar_a^{r_a}\bigr)N^{|r|}\) with \(|r|=\sum_ar_a\), against \(b_N\simeq N\). The normalization therefore removes the growth \(N^{|r|-1}\) of the collective step, and with it the number \(|r|\) of elementary steps that one collective step is made of. For the meson chain with equal labels \(k_M\), three towers give the raw coefficient \([(n+1)(n+2k_M)]^{3/2}\) and the collective coefficient \(\sqrt{(n+1)(n+2k_M)}\). How many towers were locked is no longer visible in the collective ladder. This is the origin of the radial universality of Section~\ref{subsec:radial-universality}. The amplitude \(A_\Gamma(N)\) remains observable through the unnormalized product of constituent sizes, each taken to the power \(r_a\), of Section~\ref{subsec:interior-size-observable}.

\section{The radial correspondence}
\label{subsec:collective-conformal-algebra}

The tower now has its algebra, and in this section we ask what this algebra describes. A conformal algebra has three generators, and so far we used only the compact one, the clock. We will build a size operator of the network from all three, and find that the tower is unitarily the radial problem of LFHQCD. The size operator becomes the squared transverse separation, and the kinetic term, the soft wall and the dilaton profile come with it. The correspondence is one map, and it carries states, operators and spectrum together.

\subsection{A collective size operator}
\label{subsec:collective-radial-size}

A radial size observable requires an operator in the theory that preserves the physical sector. Let us first try the size of one constituent. One sector cannot step alone without breaking a lock, so we expect a probe of one constituent to see a size that does not move the level.

Let \(\widehat P_\Gamma\) be the projector of the occupation ray and the color channel. The commutation \([\widehat C_\ell,\widehat L_{a,\pm}]
=\pm C_{\ell a}\widehat L_{a,\pm}\) implies that a local shift with \(C_\Gamma e_a\ne0\) leaves the constraint kernel, \(\widehat P_\Gamma\widehat L_{a,\pm}\widehat P_\Gamma=0\).
The squared coordinate of sector \(a\)
in its positive half-line realization is \(\widehat x_a^{\,2}
 =\kappa^{-2}\bigl(2\widehat W_a
 -\widehat L_{a,+}-\widehat L_{a,-}\bigr)\).
When \(C_\Gamma e_a\ne0\), the projection only preserves the diagonal part:
\begin{equation}
 \widehat P_\Gamma\widehat x_a^{\,2}\widehat P_\Gamma
 =\frac2{\kappa^2}
 \widehat P_\Gamma\widehat W_a\widehat P_\Gamma.
 \label{eq:cco-local-radius-projection}
\end{equation}
Only the collective step moves the hadron radially. On a complete ray the projected constituent sizes commute with the clock and stand in the fixed ratios \(r_a\), with the means \(2r_a(N+\alpha_\Gamma)/\kappa^2\).

Collective conformal algebra gathered as a parabolic generator gives a gauge-invariant radial probe. Guided by \(2K_0-K_+-K_-=\Omega q^2\), we define the collective parabolic charge and calibrate its scale by \(\Omega=\kappa^2\). This is where the input of Section~\ref{subsec:collective-ladders} enters: the squared radial coordinate of the hadron is read as the parabolic generator of the collective algebra. The resulting operator combines the diagonal occupation contribution with coherent transitions between neighboring collective levels.
\begin{equation}
 \begin{aligned}
 \widehat{\mathcal P}_\Gamma
 &=
 2\widehat Q_\Gamma
 -\widehat{\mathcal K}_+^\Gamma
 -\widehat{\mathcal K}_-^\Gamma,\,\,\implies\,\,
 \widehat{\zeta_\Gamma^{\,2}}
 =\kappa^{-2}\widehat{\mathcal P}_\Gamma.
 \end{aligned}
 \label{eq:cco-collective-radius}
\end{equation}
The operator is nonnegative, because its quadratic form is the sum of squares of Eq.~\eqref{eq:source-parabolic-positivity}, and it is essentially self-adjoint on the finite-sequence core; Appendix~\ref{sec:daff} gives both statements. The parabolic charge preserves the network space and commutes with the elliptic and color constraints on the finite-span domain. Its size matrix elements are
\begin{equation}
 \begin{aligned}
 \langle\Phi_{\Gamma,N'}|
 \widehat{\zeta_\Gamma^{\,2}}
 |\Phi_{\Gamma,N}\rangle
 =\frac1{\kappa^2}\Big[
 &2(N+\alpha_\Gamma)\delta_{N'N}
 -\sqrt{(N+1)(N+2\alpha_\Gamma)}
   \,\delta_{N',N+1}\\
& -\sqrt{N(N+2\alpha_\Gamma-1)}
   \,\delta_{N',N-1}
 \Big].
 \end{aligned}
 \label{eq:cco-radius-matrix-elements}
\end{equation}
The size is ``stay, step up, step down''. Let us focus on the diagonal entry
\(\langle\widehat{\zeta_\Gamma^{\,2}}\rangle_N
=2(N+\alpha_\Gamma)/\kappa^2\). On the other hand, the off-diagonal entries link the neighboring collective levels and implement the size-fluctuations.
Let us quantify them. Since \(\widehat{\mathcal P}_\Gamma\) is tridiagonal, \(\langle\widehat{\mathcal P}_\Gamma^{\,2}\rangle_N-\langle\widehat{\mathcal P}_\Gamma\rangle_N^2=b_N^2+b_{N-1}^2\), that is \(\operatorname{Var}_N\bigl(\widehat{\zeta_\Gamma^{\,2}}\bigr)
 =\frac{2}{\kappa^4}\bigl[(N+\alpha_\Gamma)^2+\alpha_\Gamma(1-\alpha_\Gamma)\bigr]\),
so that the standard deviation of the squared size relative to its mean is \((2\alpha_\Gamma)^{-1/2}\) on the lowest level and tends to \(1/\sqrt2\) at large \(N\): the collective size of a clock eigenstate never becomes sharp. This operator lives on a discrete tower. To see that it is a radial coordinate, we need the map to wavefunctions.

\subsection{The unitary map: network states become light-front wavefunctions}
\label{subsec:spectral-radial-identification}

We now compare the collective tower with the radial problem of LFHQCD. Once the lowest weight is calibrated, both carry the same module, so we expect a unitary map between them that turns the collective size into the squared transverse separation.

The soft-wall transverse equation reads \cite{BrodskyTeramond2009,BrodskyTeramondDosch2014}
\begin{equation}
 \left[
 -\frac{\dd^2}{\dd\zeta^2}
 +\frac{L^2-\tfrac14}{\zeta^2}
 +\kappa^4\zeta^2
 +2\kappa^2(J-1)
 \right]\phi(\zeta)
 =M^2\phi(\zeta).
 \label{eq:cco-lf-meson}
\end{equation}
Its first three terms equal \(2G_{\kappa^2}\) under
\begin{equation}
 q=\zeta,\qquad
 \Omega=\kappa^2,\qquad
 g=L^2-\frac14,\qquad
 k_M=\frac{L+1}{2}.
 \label{eq:cco-lf-identifications}
\end{equation}
Here \(q=\zeta\) is the identification of the coordinates of two single-sector radial equations. The factor \(2\) converts the dAFF generator of Eq.~\eqref{eq:elliptic-generator} into the light-front operator of Eq.~\eqref{eq:cco-lf-meson} without its spin term. If we substitute into Eq.~\eqref{eq:daff-coordinate-wavefunction}, we acquire the normalized LFHQCD radial modes
\begin{equation}
 \phi_{NL}(\zeta)
 =\psi_{N,k_M}^{(\kappa^2)}(\zeta)
 =
 \kappa^{L+1}
 \sqrt{\frac{2N!}{\Gamma(N+L+1)}}\,
 \zeta^{L+\frac12}
 e^{-\kappa^2\zeta^2/2}
 L_N^L(\kappa^2\zeta^2),
 \qquad \zeta>0,
 \label{eq:sri-normalized-lf-modes}
\end{equation}
with
\(\int_0^\infty\dd\zeta\,
\phi_{N'L}^*(\zeta)\phi_{NL}(\zeta)=\delta_{N'N}\)
\cite{BrodskyEtAl2015Review}.
The LFHQCD orbital channel is selected by
\begin{equation}
 \alpha_\Gamma=k_M=\frac{L+1}{2},
 \qquad L\in\mathbb Z_{\geq0}.
 \label{eq:lf-orbital-calibration}
\end{equation}
For a general network this identification is a calibration assumption: the label \(L=2\alpha_\Gamma-1\) relabels the orbit data, so networks with different \(L\) are different networks. For the meson chain with all labels at \(\tfrac12\) it is derived in Section~\ref{subsec:orbital-edge-label}, where \(L\) is the orbital angular momentum of the two-label edge and the orbital trajectory is the spectrum of one network. The Friedrichs radial realization collectively selects \(\alpha_\Gamma\geq\tfrac12\).

In terms of this representation data, the normalized network tower and the fixed-\(L\) Laguerre modes have identical conformal ladder coefficients. One can therefore define a complete orthonormal pairing, which gives a unitary map that intertwines the collective clock and ladders. This provides a basis for the operator correspondence with the transverse separation variable:
\begin{equation}
 \begin{aligned}
 \mathsf U_{\Gamma,L}
 &=
 \sum_{N=0}^{\infty}
 |\phi_{NL}\rangle\langle\Phi_{\Gamma,N}|,\qquad
 \mathsf U_{\Gamma,L}^{\dagger}\mathsf U_{\Gamma,L}
 =\widehat P_\Gamma,
 \qquad
 \mathsf U_{\Gamma,L}\mathsf U_{\Gamma,L}^{\dagger}
 =\mathbf1_{L,\mathrm{rad}}.
 \end{aligned}
 \label{eq:sri-general-map}
\end{equation}
Hence, the correspondence concerns a unitary mapping \(\mathsf U_{\Gamma,L}\) from \(\mathcal H_{\Gamma,\mathrm{ray}}
=\overline{\operatorname{span}}\{
|\Phi_{\Gamma,N}\rangle:N\geq0\}\)
onto the fixed-\(L\) radial space, with
\[
 \mathsf U_{\Gamma,L}
 \widehat{\mathcal K}_a^\Gamma
 \mathsf U_{\Gamma,L}^{\dagger}
 =\widehat K_{a,L}^{\mathrm{LF}},
 \qquad a=0,+,-.
\]
Here \(\widehat K_{a,L}^{\mathrm{LF}}\) are the generators of Appendix~\ref{sec:daff} under the identifications of Eq.~\eqref{eq:cco-lf-identifications}. They act on the modes of Eq.~\eqref{eq:sri-normalized-lf-modes} with positive coefficients, so no relative phases enter \(\mathsf U_{\Gamma,L}\). A state of the whole network, with its several sectors and its color tensor, thus has a radial wavefunction.

For \(2G_{\kappa^2}=4\kappa^2K_0\), adding the LFHQCD spin term gives \(M_M^2=4\kappa^2[N+(L+J)/2]\). The spin term \(2\kappa^2(J-1)\) is not produced by the network clock, here and in Eqs.~\eqref{eq:collective-dilaton-clock} and~\eqref{eq:meson-calibrated-spectrum}. It is phenomenological input, taken from LFHQCD~\cite{deTeramondDoschBrodsky2013}.

\subsection{Radial locality emerges}
\label{subsec:radial-locality}

On the network there is no \(\zeta\), only occupations of towers. The size of the network is a tridiagonal matrix, and a radial coordinate is a multiplication operator. We expect the two to agree because the radial modes obey a three-term recurrence. For the size observable, set $y=\kappa^2\zeta^2$. The Laguerre recurrence is \cite{NISTDLMF}
\begin{equation}
 yL_N^L(y)
 =
 (2N+L+1)L_N^L(y)
 -(N+1)L_{N+1}^L(y)
 -(N+L)L_{N-1}^L(y).
 \label{eq:sri-laguerre-recurrence}
\end{equation}
Together with the mode normalization in Eq.~\eqref{eq:sri-normalized-lf-modes}, this gives exactly the coefficients of
Eq.~\eqref{eq:cco-radius-matrix-elements}.
The positive self-adjoint realizations therefore obey
\begin{equation}
 \mathsf U_{\Gamma,L}
 \widehat{\zeta_\Gamma^{\,2}}
 \mathsf U_{\Gamma,L}^{\dagger}
 =\widehat{\zeta^2}_{\mathrm{LF}},
 \qquad
 (\widehat{\zeta^2}_{\mathrm{LF}}f)(\zeta)
 =\zeta^2f(\zeta).
 \label{eq:cco-emergent-radial-locality}
\end{equation}
Since \(\widehat{\zeta_\Gamma^{\,2}}\) is built in Eq.~\eqref{eq:cco-collective-radius} from the normalized generators, Eq.~\eqref{eq:cco-emergent-radial-locality} holds by construction for every network with the same \(\alpha_\Gamma\). It reads the collective size as the parabolic generator of the collective algebra, and does not derive it from the sector coordinates \(x_a\). The radial coordinate thus emerges: the continuous variable \(\zeta\) is the spectral representation of one collective operator.

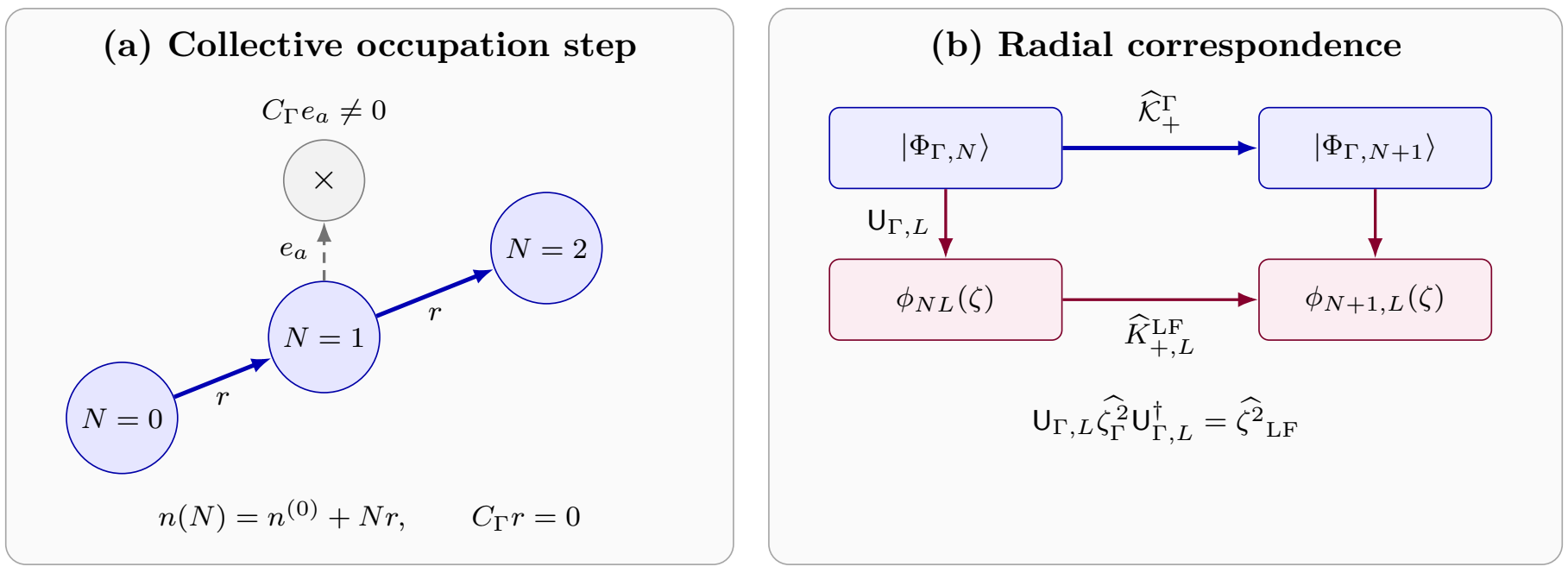
\begin{figure}[t]
\centering
\resizebox{0.75\linewidth}{!}{%
\begin{tikzpicture}[
  x=1cm,y=1cm,
  >={Latex[length=2mm]},
  panel/.style={
    draw=black!35,fill=black!2,rounded corners=2mm},
  level/.style={
    circle,draw=blue!65!black,fill=blue!10,
    minimum size=11mm,inner sep=1pt,
    font=\scriptsize\bfseries},
  offray/.style={
    circle,draw=black!50,fill=black!5,
    minimum size=8mm,inner sep=0pt,font=\small},
  graphstate/.style={
    draw=blue!65!black,fill=blue!7,
    rounded corners=1mm,minimum width=23mm,
    minimum height=8mm,font=\scriptsize},
  lfstate/.style={
    draw=purple!65!black,fill=purple!7,
    rounded corners=1mm,minimum width=23mm,
    minimum height=8mm,font=\scriptsize},
  collective/.style={
    ->,very thick,draw=blue!70!black},
  localstep/.style={
    ->,thick,densely dashed,draw=black!55},
  unitary/.style={
    ->,thick,draw=purple!70!black}
]

\draw[panel] (0,0) rectangle (7.2,5.5);
\node[font=\small\bfseries] at (3.6,5.12)
  {(a) Collective occupation step};

\node[level] (p0) at (1.15,1.45) {$N=0$};
\node[level] (p1) at (3.15,2.25) {$N=1$};
\node[level] (p2) at (5.35,3.13) {$N=2$};

\draw[collective] (p0) -- (p1)
  node[midway,below,font=\scriptsize] {$r$};
\draw[collective] (p1) -- (p2)
  node[midway,below,font=\scriptsize] {$r$};

\node[offray] (outside) at (3.15,3.80) {$\times$};
\draw[localstep] (p1) -- (outside)
  node[midway,left,font=\scriptsize] {$e_a$};
\node[font=\scriptsize] at (3.15,4.48)
  {$C_\Gamma e_a\ne0$};

\node[font=\scriptsize] at (3.6,0.48)
  {$n(N)=n^{(0)}+Nr,\qquad C_\Gamma r=0$};

\draw[panel] (7.55,0) rectangle (15.4,5.5);
\node[font=\small\bfseries] at (11.48,5.12)
  {(b) Radial correspondence};

\node[graphstate] (gN) at (9.30,4.12)
  {$|\Phi_{\Gamma,N}\rangle$};
\node[graphstate] (gNp) at (13.55,4.12)
  {$|\Phi_{\Gamma,N+1}\rangle$};
\node[lfstate] (fN) at (9.30,2.62)
  {$\phi_{NL}(\zeta)$};
\node[lfstate] (fNp) at (13.55,2.62)
  {$\phi_{N+1,L}(\zeta)$};

\draw[collective] (gN) -- (gNp)
  node[midway,above,font=\scriptsize]
  {$\widehat{\mathcal K}_+^\Gamma$};

\draw[->,thick,draw=purple!70!black] (fN) -- (fNp)
  node[midway,below,font=\scriptsize]
  {$\widehat K_{+,L}^{\mathrm{LF}}$};

\draw[unitary] (gN) -- (fN)
  node[midway,left,font=\scriptsize]
  {$\mathsf U_{\Gamma,L}$};
\draw[unitary] (gNp) -- (fNp);

\node[font=\scriptsize] at (11.48,1.43)
  {$\mathsf U_{\Gamma,L}
    \widehat{\zeta_\Gamma^{\,2}}
    \mathsf U_{\Gamma,L}^{\dagger}
    =\widehat{\zeta^2}_{\mathrm{LF}}$};

\end{tikzpicture}%
}
\caption{(a) Primitive collective steps connect successive allowed levels, while a local step with \(C_\Gamma e_a\ne0\) leaves the constraint kernel. (b) Under the stated calibration, the unitary map intertwines the collective network and LFHQCD ladders. The size operator is tridiagonal in the excitation basis and acts by multiplication by \(\zeta^2\) in the radial representation.}
\label{fig:collective-radial-correspondence}
\end{figure}

Because the map is unitary, a state on the ray and its radial wavefunction have the same coefficients \(c_N\). The discrete label \(N\) counts collective excitations. The radial wavefunction instead describes the continuous distribution of transverse separations. The size does not commute with the clock. A clock eigenstate of the network has a size distribution rather than a fixed radius. The lowest level carries a Gamma distribution of shape \(2\alpha_\Gamma\) in the variable \(y\), each excitation adds one node, and the whole distribution is fixed by \(\alpha_\Gamma\) and \(\kappa\). Under the clock the mean squared size of any state breathes harmonically at the single frequency \(2\Omega\), the level spacing of the clock. Figure~\ref{fig:collective-radial-correspondence}
summarizes the mapping for one fixed intertwiner.

\begin{table}[t]
\centering
\small
\renewcommand{\arraystretch}{1.25}
\begin{tabular}{@{}lll@{}}
\toprule
 & Network & LFHQCD\\
\midrule
States & \(|\Phi_{\Gamma,N}\rangle\) & \(\phi_{NL}(\zeta)\)\\
Superpositions & \(\sum_Nc_N|\Phi_{\Gamma,N}\rangle\) & \(\sum_Nc_N\phi_{NL}(\zeta)\)\\
Lowest weight & \(\alpha_\Gamma\) & \((L+1)/2\)\\
Clock and ladders & \(\widehat{\mathcal K}_a^\Gamma\) & \(\widehat K_{a,L}^{\mathrm{LF}}\)\\
Squared size & \(\widehat{\zeta_\Gamma^{\,2}}=\kappa^{-2}\widehat{\mathcal P}_\Gamma\) & multiplication by \(\zeta^2\)\\
Kinetic and centrifugal term & \(\widehat T_{\Gamma,L}\) & \(-\dd^2/\dd\zeta^2+(L^2-\tfrac14)/\zeta^2\)\\
Soft wall & \(\widehat V_{\mathrm{conf},\Gamma}=\kappa^4\widehat{\zeta_\Gamma^{\,2}}\) & \(\kappa^4\zeta^2\)\\
Dilaton profile & \(\widehat\varphi_\Gamma=\widehat{\mathcal P}_\Gamma\) & \(\varphi=\kappa^2\zeta^2\)\\
Mass operator & \(\widehat M_{\Gamma,J}^{\,2}=4\kappa^2\widehat Q_\Gamma+2\kappa^2(J-1)\mathbf1\) & \(M^2=4\kappa^2[N+(L+J)/2]\)\\
\bottomrule
\end{tabular}
\caption{The radial correspondence. Each row is related by the unitary map \(\mathsf U_{\Gamma,L}\) of Eq.~\eqref{eq:sri-general-map}, under the calibration \(\Omega=\kappa^2\) and \(\alpha_\Gamma=(L+1)/2\). The spin term in the last row is input from LFHQCD.}
\label{tab:dictionary}
\end{table}

\subsection{Kinetic term, soft wall and dilaton as network operators}
\label{subsec:collective-dilaton}

The same network dictionary also implements the soft-wall profile in terms of network variables. The collective size is \(\zeta^2\) in the radial representation, so we expect a quadratic profile and its potential to be functions of one collective operator. For integer-spin mesons with \(e^{+\varphi(z)}\) in the AdS action, the relation to the radial potential is \cite{BrodskyEtAl2015Review}
\begin{equation}
 U_J(\zeta)
 =
 \frac12\varphi''(\zeta)
 +\frac14\bigl[\varphi'(\zeta)\bigr]^2
 +\frac{2J-3}{2\zeta}\varphi'(\zeta).
 \label{eq:collective-dilaton-potential}
\end{equation}
Substituting
\(\varphi(z)=\kappa^2z^2\), with \(z=\zeta\), gives
\(U_J(\zeta)=\kappa^4\zeta^2+2\kappa^2(J-1)\).
Equations~\eqref{eq:cco-collective-radius} and
\eqref{eq:cco-emergent-radial-locality} identify their network representatives:
\begin{equation}
 \widehat\varphi_\Gamma=\widehat{\mathcal P}_\Gamma,
 \qquad
 \widehat U_{J,\Gamma}
 =
 \kappa^2\widehat{\mathcal P}_\Gamma
 +2\kappa^2(J-1)\mathbf1.
 \label{eq:collective-quadratic-dilaton}
\end{equation}
Hence, we have the network operator versions of the profile and the potential: the dilaton is a collective observable of the network.
Writing $\widehat V_{\rm conf,\Gamma}=\kappa^2\widehat{\mathcal P}_\Gamma$,
the corresponding radial kinetic-plus-centrifugal operator is
\begin{equation}
 \begin{aligned}
 \widehat T_{\Gamma,L}
 &=
 \kappa^2\left(
 2\widehat Q_\Gamma
 +\widehat{\mathcal K}_+^\Gamma
 +\widehat{\mathcal K}_-^\Gamma
 \right),\,\,\implies\,\,
 \mathsf U_{\Gamma,L}\widehat T_{\Gamma,L}
 \mathsf U_{\Gamma,L}^{\dagger}
 =
 -\frac{\dd^2}{\dd\zeta^2}
 +\frac{L^2-\frac14}{\zeta^2}.
 \end{aligned}
 \label{eq:collective-dilaton-kinetic}
\end{equation}
With the potential, it gives
\begin{equation}
 \begin{aligned}
 \widehat T_{\Gamma,L}
 +\widehat V_{\mathrm{conf},\Gamma}
 &=4\kappa^2\widehat Q_\Gamma,\,\,\implies\,\,
 \widehat M_{\Gamma,J}^{\,2}
 =
 4\kappa^2\widehat Q_\Gamma
 +2\kappa^2(J-1)\mathbf1.
 \end{aligned}
 \label{eq:collective-dilaton-clock}
\end{equation}
One can see that the kinetic and confining operators have collective ladder contributions in opposite sign; their addition cancels these contributions and gives the diagonal radial clock. Their unitary images reproduce the LFHQCD
kinetic, centrifugal, and quadratic confining terms, so the network and radial representations describe the same reduced bound-state problem. Up to the spin term, the soft-wall Hamiltonian is the clock of the network. In network terms one can also see why the quadratic dilaton produces linear trajectories \cite{BrodskyTeramondDosch2014}. The profile is the collective parabolic generator, the same operator that measures the transverse separation, and the confining potential that it induces is linear in this generator. The kinetic and confining terms therefore add up to the compact generator of the collective algebra, whose spectrum is evenly spaced. A generic other profile induces a potential that is not linear in the parabolic generator, and it bends the trajectory. The kinetic operator is nonnegative, so the squared mass of a state, above its spin offset, bounds its mean squared size, and in a clock eigenstate the kinetic and confining parts share the radial mass squared equally (Appendix~\ref{app:collective-size-domain}). Other dilaton profiles are functions of the same operator. For a profile \(\varphi=F(\kappa^2\zeta^2)\), Eq.~\eqref{eq:collective-dilaton-potential} gives
\begin{equation}
 \widehat\varphi_\Gamma=F(\widehat{\mathcal P}_\Gamma),
 \qquad
 \widehat U_{J,\Gamma}
 =\kappa^2\Bigl[
 2(J-1)\,F'(\widehat{\mathcal P}_\Gamma)
 +2\,\widehat{\mathcal P}_\Gamma\,F''(\widehat{\mathcal P}_\Gamma)
 +\widehat{\mathcal P}_\Gamma\,F'(\widehat{\mathcal P}_\Gamma)^2
 \Bigr],
 \label{eq:collective-general-dilaton}
\end{equation}
and \(F(y)=y\) returns Eq.~\eqref{eq:collective-quadratic-dilaton}. Every term is a function of one operator, so there is no ordering to choose. The hard wall is the other standard case \cite{BrodskyEtAl2015Review}. It has no dilaton, so its mass operator is the kinetic operator \(\widehat T_{\Gamma,L}\) alone, and its wall is a spectral projector of the collective size, \(\mathbf 1_{[0,\kappa^2\zeta_0^2]}(\widehat{\mathcal P}_\Gamma)\): the network is not allowed to be larger than \(\zeta_0\). On the range of this projector the quadratic form of \(\widehat T_{\Gamma,L}\) is that of the radial problem on \(0<\zeta<\zeta_0\) with a Dirichlet condition at the wall, and its levels are fixed by the zeros of the Bessel function, \(J_L(M\zeta_0)=0\). These levels are not evenly spaced in \(M^2\): the mass operator is no longer the clock, and its eigenstates are superpositions of the levels of the tower. We leave the spectra of other profiles for later work.

Table~\ref{tab:dictionary} collects the correspondence. All of its rows are related by the single unitary map \(\mathsf U_{\Gamma,L}\). It is therefore not a matching of two spectra: the map carries the states, the operators and the evolution together. What the network adds to the right-hand column is the interior. It tells which sectors have to move together to realize each entry.

\section{The meson chain}
\label{sec:meson}

We now work out the simplest hadron-like network in full: one strip with a quark and an antiquark at its two ends. Everything is explicit here, and the orbital label \(L\) gets a network meaning. Radial and orbital excitations then turn out to be two different moves of one edge, and the edge has operators that tell them apart.

\subsection{Three towers locked into one}
\label{subsec:meson-collective-transitions}

The strip is that of Section~\ref{sec:bf}, \(M_e=\mathbb R_t\times[0,1]_s\), with the quark node at \(s=0\) and the antiquark node at \(s=1\), as visualized in Fig.~\ref{fig:meson-bf-strip}. We now glue the quark and the antiquark to the two ends of the edge. Each vertex law equates the weight of a localized sector with the weight of its end of the edge, and the edge matching equates the two ends. We therefore expect one common weight for the whole chain.

For positive orbit labels \(k_e,k_q,k_{\bar q}\), we fix the invariant Casimir \(\mathscr C(p_e^{\rm conf})=k_e^2\). We gauge the elliptic subgroup and the full color group at the boundaries. This gives the moment maps and the edge matching condition:
\begin{equation}
 \mu_q^{\rm ell}=W_{e,s}-W_q,\qquad
 \mu_{\bar q}^{\rm ell}=W_{\bar q}-W_{e,t},\qquad
 D_e=W_{e,t}-W_{e,s}.
 \label{eq:meson-unreduced-constraints}
\end{equation}
For the positive-sheet edge, the localized conformal orbit signs are \(\epsilon_q=-1\) and \(\epsilon_{\bar q}=+1\).
These signs are forced. By Eq.~\eqref{eq:elliptic-vertex-law} the law at the source of the edge reads \(W_{e,s}+\langle J_q,K_0\rangle=0\) and the law at its target reads \(-W_{e,t}+\langle J_{\bar q},K_0\rangle=0\), so the localized charge is negative at the source of a positive-sheet edge and positive at its target. The quark and the antiquark sit on opposite sheets because the edge current leaves one and enters the other. The exact same procedure applies to the \(SU(N_c)\) part, with the color moment maps \(\mathcal J_q=I_{e,s}+T_q\) and \(\mathcal J_{\bar q}=-I_{e,t}+T_{\bar q}\) of the endpoint and localized color charges. When the edge-matching multiplier is varied to give \(D_e=0\), we force
\(W_{e,s}=W_{e,t}=W_e\); the remaining conformal constraints can be gathered into
\begin{equation}
 C_M W_M=0,\qquad
C_M=\begin{pmatrix}1&-1&0\\0&1&-1\end{pmatrix},\qquad
 W_M=\begin{pmatrix}W_q\\W_e\\W_{\bar q}\end{pmatrix}.
 \label{eq:meson-matrix}
\end{equation}
The constraints identify a common positive conformal weight, \(W_q=W_e=W_{\bar q}\), which remains the collective dynamical variable. There are three towers and two locks, and the kernel is spanned by \((1,1,1)\). Classically the two constraints generate the shifts \((\gamma_1,\gamma_2-\gamma_1,-\gamma_2)\) of \((\theta_q,\theta_e,\theta_{\bar q})\); the sum \(\vartheta_M\) is the only angle that they leave invariant, and its conjugate weight is the clock of the chain, \(Q_M=\frac{W_q+W_e+W_{\bar q}}{3}\). The three dials of Fig.~\ref{fig:clock-lattice}(a) have become one hand.

For \(S=3\), \(r=(1,1,1)\) and \(\alpha_\Gamma=k_M\) the general results of Section~\ref{sec:clock-and-tower} read as follows. Three sectors share one weight, so we expect three towers that climb only together. The full projector is
\begin{equation}
 \begin{aligned}
 P_M=\mathbf1_{\{0\}}(\widehat D_e)\,
       \mathbf1_{\{0\}}(\widehat\mu_q^{\rm ell})\,
       \mathbf1_{\{0\}}(\widehat\mu_{\bar q}^{\rm ell})\,
       P_{\rm col},
 \end{aligned}
 \label{eq:meson-physical-projection}
\end{equation}
where \(P_{\rm col}=\int_{SU(N_c)^2}du\,dv\,U_{\rm col}(u,v)\) selects the invariant \(\iota_M\) of Section~\ref{subsec:color-sector}. In the physical basis below, \(|\iota_M\rangle\) denotes the full normalized invariant under the two vertex color groups, including the edge color factors. For \(k_q=k_e=k_{\bar q}=k_M\), Eq.~\eqref{eq:meson-matrix} gives the equal occupations \(n_q=n_e=n_{\bar q}=n\) and the clock \(Q_M=n+k_M\), and the physical space has the orthonormal basis
\begin{equation}
 |\Phi_{M,n}\rangle
 =|n,k_M\rangle_q\otimes E_{nn}\otimes
 |n,k_M\rangle_{\bar q}\otimes|\iota_M\rangle .
 \label{eq:cco-meson-basis}
\end{equation}
Here \(E_{nn}\) is the matched edge basis of Eq.~\eqref{eq:orbit-diagonal-kernel}, and the orbit signs are suppressed in the occupation kets. The primitive vector \(r_M=(1,1,1)\) identifies the collective excitation pattern that preserves the constraint surface, implemented by the product of the three positive-weight raising operators.
\begin{equation}
 \widehat R_{M,+}
 =\widehat L_{q,+}\widehat L_{e,+}\widehat L_{\bar q,+},
 \qquad
 \widehat R_{M,+}|\Phi_{M,n}\rangle
 =[(n+1)(n+2k_M)]^{3/2}|\Phi_{M,n+1}\rangle .
 \label{eq:cco-meson-raw-ladders}
\end{equation}
The forced normalization \(\widehat F_M\) of Section~\ref{subsec:collective-ladders} divides by \((n+1)(n+2k_M)\), and the raw ladder products become the collective ladders by
\(\widehat{\mathcal K}_{M,+}=\widehat R_{M,+}\widehat F_M\),
\(\widehat{\mathcal K}_{M,-}=\widehat{\mathcal K}_{M,+}^{\dagger}\),
and \(\widehat{\mathcal K}_{M,0}=\widehat Q_M\). The raising coefficient is \(\sqrt{(n+1)(n+2k_M)}\). Quark, edge and antiquark are three towers locked into one.

For the chain this algebra has a constituent meaning. The edge carries \(k_e=\alpha_M=k_M\), so its own ladder already has the collective coefficient, and \(\widehat F_M\) removes exactly the two endpoint amplitudes. On the physical space
\begin{equation}
 \widehat{\mathcal K}_{M,+}
 =\widehat U_q\,\widehat L_{e,+}\,\widehat U_{\bar q},
 \label{eq:meson-edge-carried-ladder}
\end{equation}
where \(\widehat U_q\) and \(\widehat U_{\bar q}\) move the endpoint towers one floor up with unit amplitude. The collective ladder of the meson is the ladder of its edge, and the quark and the antiquark only follow. With equal labels either endpoint could take this role; the edge is singled out in Section~\ref{subsec:orbital-edge-label}, where it alone carries \(L\).

\subsection{The radial coordinate is the coordinate of the edge}
\label{subsec:meson-radial-map}

To compare with the semiclassical light-quark mesons, let us adopt the LFHQCD calibration of Eq.~\eqref{eq:lf-orbital-calibration}, \(\Omega=\kappa^2\), \(k_M=(L+1)/2\), and
\(J=L+S_M\), with \(L\in\mathbb Z_{\geq0}\) and \(S_M=0,1\) \cite{BrodskyEtAl2015Review,BrodskyTeramondDosch2014}. The radial map \(\mathsf U_{M,L}\) is \(\mathsf U_{\Gamma,L}\) of Eq.~\eqref{eq:sri-general-map} for the chain, with \(\mathsf U_{M,L}|\Phi_{M,n}\rangle=|\phi_{nL}\rangle\). It intertwines the collective clock, ladders, and size observable. Combining the boundary clock with the spin-dependent constant therefore gives the light-meson masses
\begin{equation}
 M_{M,n}^2=4\kappa^2\left(n+L+\frac{S_M}{2}\right).
 \label{eq:meson-calibrated-spectrum}
\end{equation}
The collective size of Eq.~\eqref{eq:cco-collective-radius} for the chain, \(\widehat{\zeta_M^{\,2}}\), acts as multiplication by the squared light-front transverse separation in the radial representation, Eq.~\eqref{eq:cco-emergent-radial-locality}. By Eq.~\eqref{eq:meson-edge-carried-ladder} it is the squared coordinate of the edge, \(\widehat x_e^{\,2}\), with each of its two steps accompanied by the endpoint shifts. The radial dAFF problem of the meson is the dAFF problem of its edge, and \(\zeta\) is the coordinate of the edge. This is what one expects of a meson: \(\zeta\) measures the separation of the quark and the antiquark, and the edge is what stretches between them. The non-zero matrix elements of the operator are
\begin{equation}
 \begin{aligned}
 \langle\Phi_{M,n}|\widehat{\zeta_M^{\,2}}|\Phi_{M,n}\rangle
 &=\frac{2n+L+1}{\kappa^2},\qquad
 \langle\Phi_{M,n+1}|\widehat{\zeta_M^{\,2}}|\Phi_{M,n}\rangle
 =-\frac{\sqrt{(n+1)(n+L+1)}}{\kappa^2}.
 \end{aligned}
 \label{eq:app-meson-size-elements}
\end{equation}
The matrix elements between more distant levels vanish. The graph's allowed collective transition supplies the off-diagonal part of an LFHQCD radial observable. These elements give the moments and the transition strengths of the squared transverse separation, and they saturate a sum rule that does not depend on the potential, which checks the normalization of the radial dictionary (Appendix~\ref{app:meson-details}). An electromagnetic charge radius
or transition form factor requires the matrix element of the
appropriate current. The selection rule for the size alone gives no
selection rule for that current.

\subsection{Orbital angular momentum is an imbalance across the edge}
\label{subsec:orbital-edge-label}

So far each \(L\) is a different network. The calibration \(k_q=k_e=k_{\bar q}=(L+1)/2\) changes all three orbits with \(L\). One network carries every \(L\) when the edge keeps both of its labels. An edge has two ends, and each end has its own tower. Equal heights are the \(s\)-wave. The two towers are the two circular polarizations of the transverse oscillator: raising both is a radial excitation, and the excess of one over the other is \(L\). Let us see this.

The label becomes a quantum number of a single network when the edge is taken at \(k_e=\tfrac12\) and the postulate \(D_e=0\) is relaxed to a fixed eigenvalue of \(\widehat D_e\). On the orbit space of Eq.~\eqref{eq:orbit-two-endpoint-spectra}, \(\mathsf B_+\) raises \(E_{mn}\) to \(E_{m+1,n+1}\) with the coefficient \(a_ma_n=(m+1)(n+1)\) and preserves \(m-n\). With the symmetric normalization \(\mathsf F_eE_{mn}=(a_ma_n)^{-1/2}E_{mn}\), \(\widehat K_{e,+}=\mathsf B_+\mathsf F_e\), \(\widehat K_{e,-}=\mathsf F_e\mathsf B_-\), and the symmetric clock \(\widehat K_{e,0}=\tfrac12(\widehat W_s+\widehat W_t)\),
\begin{equation}
 \begin{aligned}
 \widehat K_{e,+}E_{mn}&=\sqrt{(m+1)(n+1)}\,E_{m+1,n+1},\qquad
 \widehat K_{e,0}E_{mn}=\frac{m+n+1}{2}\,E_{mn},\\
 [\widehat K_{e,-},\widehat K_{e,+}]&=2\widehat K_{e,0},\qquad
 \widehat K_{e,0}(\widehat K_{e,0}-1)-\widehat K_{e,+}\widehat K_{e,-}
 =\frac{(m-n)^2-1}{4}.
 \end{aligned}
 \label{eq:two-label-edge}
\end{equation}
This is the two-mode realization of the conformal algebra. The sector \(\widehat D_e=-L\), spanned by \(E_{n+L,n}\), is a module \(\mathcal D^+_{(L+1)/2}\) with \(\widehat K_{e,0}=n+(L+1)/2\) and raising coefficient \(\sqrt{(n+1)(n+L+1)}\). Endpoint sectors with \(k_q=k_{\bar q}=\tfrac12\) match it through \(n_q=n+L\), \(n_{\bar q}=n\) for every \(L\geq0\). In this realization \(L\) is the eigenvalue of \(-\widehat D_e\), a charge that commutes with the ladders and the clock, and the orbital trajectory is the spectrum of one network. The closure is special to \(k_e=\tfrac12\): for any other label the commutator of the symmetric ladders differs from \(2\widehat K_{e,0}\) already on \(E_{m0}\) with \(m\geq1\).

\begin{figure}[t]
\centering
\begin{tikzpicture}[font=\small,
  parton/.style={circle,draw=networkblue,fill=blue!8,line width=.75pt,
    minimum size=7mm,inner sep=1pt}]
  \begin{scope}
    \node[parton] (q) at (-2.3,0) {\(q\)};
    \node[parton] (b) at (2.3,0) {\(\bar q\)};
    \node[towerdot,label=above:{\(0\)}] (s) at (-1.35,0) {};
    \node[towerdot,label=above:{\(0\)}] (t) at (1.35,0) {};
    \draw[towerlock] (q)--(s);
    \draw[towermove] (s)--node[below] {\(e\)}(t);
    \draw[towerlock] (t)--(b);
    \node at (0,.8) {\(L=0\)};
    \node at (0,-.9) {\((0,0)\longrightarrow(1,1)\longrightarrow(2,2)\)};
  \end{scope}
  \begin{scope}[xshift=7.6cm]
    \node[parton] (q) at (-2.3,0) {\(q\)};
    \node[parton] (b) at (2.3,0) {\(\bar q\)};
    \node[towerdot,label=above:{\(1\)}] (s) at (-1.35,0) {};
    \node[towerdot,label=above:{\(0\)}] (t) at (1.35,0) {};
    \draw[towerlock] (q)--(s);
    \draw[towermove] (s)--node[below] {\(e\)}(t);
    \draw[towerlock] (t)--(b);
    \node at (0,.8) {\(L=1\)};
    \node at (0,-.9) {\((1,0)\longrightarrow(2,1)\longrightarrow(3,2)\)};
  \end{scope}
\end{tikzpicture}
\caption{The meson edge at \(k_e=\tfrac12\), with the occupations \((m,n)\) of its source and target ends. A radial step raises both ends. At \(L=0\) the ends are level. At \(L=1\) the source end stands one floor higher: the orbital quantum number is the imbalance \(-D_e\) across the edge.}
\label{fig:edge-imbalance}
\end{figure}
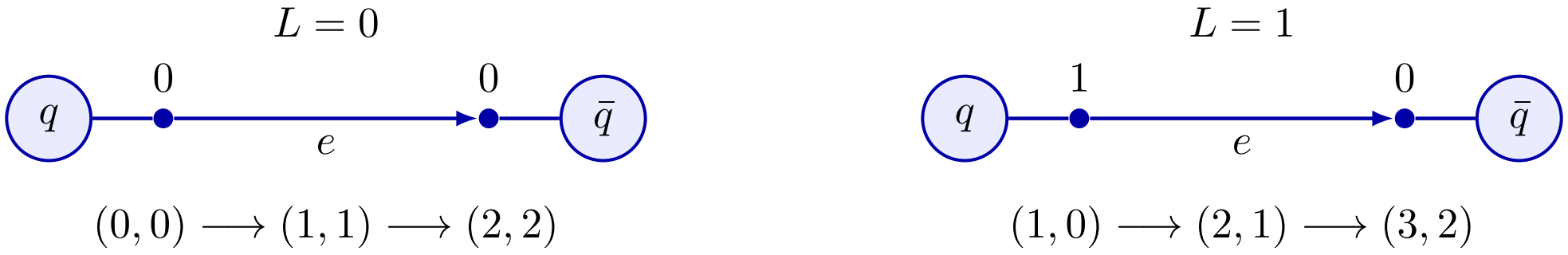

Fixing \(D_e\) at \(-L\) instead of zero makes the laws of Section~\ref{sec:boundary-framework} inhomogeneous: with the edge resolved into its two labels the chain has the weights \((W_q,W_s,W_t,W_{\bar q})\), the vertex laws \(W_q=W_s\) and \(W_t=W_{\bar q}\), and the edge row \(W_t-W_s=-L\). There is still one tower per \(L\): the edge row lowers the nullity from two to one for every \(L\), the admissible occupations are \((n+L,n+L,n,n)\) with the primitive direction \((1,1,1,1)\), and the criterion of Eq.~\eqref{eq:single-ray-nullity} applies in each sector. The clock is now a class modulo the vertex laws only, so covectors with \(h^Tr=1\) give different intercepts, and \(\alpha_M=(L+1)/2\) belongs to \(\widehat K_{e,0}=\tfrac12(\widehat W_s+\widehat W_t)\), the only representative that closes with the ladders of Eq.~\eqref{eq:two-label-edge} and the only one invariant under \(s\leftrightarrow t\). Since \(W^{(0)}\) is no longer proportional to \(r\), Eq.~\eqref{eq:canonical-full-ray-intercept} holds only at \(L=0\). The later formulas are unaffected: Eqs.~\eqref{eq:cco-meson-raw-ladders}--\eqref{eq:app-meson-size-elements} hold with \(k_M=(L+1)/2\), and so do the entries of Table~\ref{tab:meson-spectroscopic-tests}. Radial and orbital excitations are thus two different moves of the same network, as in Fig.~\ref{fig:edge-imbalance}. A radial step raises both ends, and a unit of \(L\) lifts one end above the other.

\subsection{At \texorpdfstring{\(k_e=\tfrac12\)}{k=1/2} the edge is the transverse oscillator}
\label{subsec:transverse-oscillator}

Why is this imbalance an angular momentum? The two-mode realization is the two-dimensional transverse oscillator, and this identifies \(L\). Let \(\bm\zeta=\zeta(\cos\varphi,\sin\varphi)\) be a point of the transverse plane. The oscillator has the conformal generators \(\widehat K_a^\perp\) of Eq.~\eqref{eq:transverse-oscillator-generators}, which are the generators of Appendix~\ref{sec:daff} for two transverse coordinates, with \(\Omega=\kappa^2\), and the angular momentum \(\widehat L_z=-i\partial_\varphi\). Their Casimir, Eq.~\eqref{eq:transverse-oscillator-casimir}, is the Casimir of Eq.~\eqref{eq:two-label-edge} with \(m-n\) replaced by \(\widehat L_z\). The identification is explicit. With the modes of Eq.~\eqref{eq:daff-coordinate-wavefunction}, the map
\begin{equation}
 \mathsf T:\;E_{mn}\longmapsto
 \Psi_{mn}(\zeta,\varphi)
 =\frac{e^{i(m-n)\varphi}}{\sqrt{2\pi\zeta}}\,
 \psi^{(\kappa^2)}_{\min(m,n),\,(|m-n|+1)/2}(\zeta)
 \label{eq:transverse-oscillator-map}
\end{equation}
sends the orthonormal basis of the orbit space \(\operatorname{HS}(\mathcal D_{1/2}^+)\) to the orthonormal eigenbasis of the oscillator, and
\begin{equation}
 \begin{aligned}
 \mathsf T\widehat K_{e,a}\mathsf T^{-1}&=\widehat K_a^\perp,
 \qquad
 \mathsf T\,(\widehat W_s-\widehat W_t)\,\mathsf T^{-1}
 =-\mathsf T\widehat D_e\mathsf T^{-1}=\widehat L_z,\\
 \mathsf T\,
 \frac{2\widehat K_{e,0}-\widehat K_{e,+}-\widehat K_{e,-}}{\kappa^2}\,
 \mathsf T^{-1}&=\zeta^2 ,
 \end{aligned}
 \label{eq:transverse-oscillator-intertwining}
\end{equation}
for \(a=0,+,-\), with the ladders of Eq.~\eqref{eq:two-label-edge}. In terms of the circular quanta of the oscillator, \(\widehat W_s-\tfrac12\) and \(\widehat W_t-\tfrac12\) are the numbers \(a_+^\dagger a_+\) and \(a_-^\dagger a_-\) of the two circular polarizations, and \(\widehat K_{e,+}=-a_+^\dagger a_-^\dagger\); Appendix~\ref{app:meson-details} displays these quanta. Hence \(L=W_s-W_t\) is the orbital angular momentum in the transverse plane. This is the role of \(L\) in Eq.~\eqref{eq:cco-lf-meson}: its first two terms are \(-\nabla_{\bm\zeta}^2\) acting on \(e^{iL\varphi}\phi(\zeta)/\sqrt{2\pi\zeta}\), and \(\Psi_{n+L,n}=e^{iL\varphi}\phi_{nL}(\zeta)/\sqrt{2\pi\zeta}\) is the mode of Eq.~\eqref{eq:sri-normalized-lf-modes} with its angular dependence restored.

Three statements follow for the hadron. The orbital number \(L\) is a conserved charge of one network, and the sectors \(\widehat L_z=\pm L\) are exchanged by \(s\leftrightarrow t\) and carry the same module \(\mathcal D^+_{(L+1)/2}\). The condition \(D_e=0\) of Eq.~\eqref{eq:diagonal-edge-constraint} is the projection on the \(s\)-wave. And on the edge Eq.~\eqref{eq:cco-emergent-radial-locality} is an identity between the edge ladders and multiplication by \(\zeta^2\), so the reading of the radial coordinate, an input for a general network, is here an identity. With Eq.~\eqref{eq:meson-edge-carried-ladder}, which holds in every orbital sector, the collective size of the chain is this \(\zeta^2\) of its edge, accompanied by the endpoint shifts.

\subsection{Two edge operators lift the radial--orbital degeneracy}
\label{sec:phenomenology}

With radial and orbital moves separated on one graph, we can look at data. The quadratic soft wall organizes light-meson states in towers with
the same slope in the radial number \(n\) and the orbital label \(L\). On the network the two are different moves, so we expect operators of the edge that give them different costs while
preserving the vertex constraints.

For the family \(J=L+S_M\), the reference soft-wall masses \(M_{nLS_M}^{(0)}\) are those of Eq.~\eqref{eq:meson-calibrated-spectrum} \cite{BrodskyEtAl2015Review}, with a scale \(\kappa_M=0.530450\,\mathrm{GeV}\) set by taking \(\rho^0(770)\) and \(\rho_3(1690)\) to be the \((0,0,1)\) and \((0,2,1)\) levels. They are the column \(M^{(0)}\) of Table~\ref{tab:meson-spectroscopic-tests}, with errors propagated from the two inputs.

\begin{table}[htbp]
\centering
\small
\renewcommand{\arraystretch}{1.15}
\begin{tabular}{@{}lccccc@{}}
\toprule
State & \((n,L,S_M)\) & PDG & \(M^{(0)}\) & \(M^{(\delta)}\)
 & \(M^{(\delta,g)}\)\\
\midrule
\(\rho^0(770)\)   & \((0,0,1)\) & \(0.77526\pm0.00023\)
 & \(0.7502\pm0.0012\) & \(0.7753\) & \(0.7753\)\\
\(\rho_3(1690)\)  & \((0,2,1)\) & \(1.6888\pm0.0021\)
 & \(1.6774\pm0.0026\) & \(1.6888\) & \(1.6888\)\\
\(a_2(1320)\)     & \((0,1,1)\) & \(1.3182\pm0.0006\)
 & \(1.2993\pm0.0020\) & \(1.3140\) & \(1.3140\)\\
\(a_4(1970)\)     & \((0,3,1)\) & \(1.967\pm0.016\)
 & \(1.9848\pm0.0031\) & \(1.9944\) & \(1.9944\)\\
\(\rho(1450)\)    & \((1,0,1)\) & \(1.465\pm0.025\)
 & \(1.2993\pm0.0020\) & \(1.3428\) & \(1.4650\)\\
\(a_2(1700)\)     & \((1,1,1)\) & \(1.706\pm0.014\)
 & \(1.6774\pm0.0026\) & \(1.7113\) & \(1.7113\)\\
\bottomrule
\end{tabular}
\caption{Light-meson masses in \(\mathrm{GeV}\). The PDG values are
taken from Ref.~\cite{PDG2026}. The entries for \(\rho^0(770)\),
\(a_2(1320)\), and \(a_2(1700)\) use Breit--Wigner masses, and the
entry for \(\rho(1450)\) uses the PDG estimate. The errors in
\(M^{(0)}\) are propagated from the two input masses.
The deformed columns give central values. The excited-state
assignments specify the valence towers used in the comparison. The masses of \(\rho^0(770)\), \(\rho_3(1690)\) and \(\rho(1450)\) fix \(\kappa\), \(\delta\) and \(g\); the other three entries of the last column are not fitted.}
\label{tab:meson-spectroscopic-tests}
\end{table}

The reference masses of \(a_2(1320)\) and \(a_4(1970)\) are within
\(1.5\%\) of their quoted central values. The assigned
\(\rho(1450)\) level lies \(11.3\%\) below its central value.
In particular, \(a_2(1320)\) and \(\rho(1450)\) have the same
\(n+L=1\) and \(S_M=1\), so the reference formula makes them
degenerate. Their quoted central masses differ by \(146.8\,\mathrm{MeV}\).
With these assignments, the pair probes the equality of radial and
orbital costs in squared mass.

The two-label edge of Section~\ref{subsec:orbital-edge-label} realizes
both states with the same orbit labels. At \(k_e=\tfrac12\), define
\(\widehat N_{s,t}=\widehat W_{s,t}-\tfrac12\). Then \(\rho(1450)\) is modeled by an advance from \((0,0)\) to
\((1,1)\), whereas \(a_2(1320)\) starts its own tower at \((1,0)\)
or \((0,1)\).

First add \(\delta|\widehat D_e|\) to the mass-squared operator.
Since the collective ladders preserve \(D_e\), this term shifts each
orbital tower by a constant \(\delta L\). The spectrum is
\begin{equation}
 \bigl(M_{nLS_M}^{(\delta)}\bigr)^2
 =4\kappa^2 n+(4\kappa^2+\delta)L+2\kappa^2S_M .
 \label{eq:meson-de-term-spectrum}
\end{equation}
Fitting \(\rho^0(770)\) and \(\rho_3(1690)\) separately gives
\(\kappa=0.548192\,\mathrm{GeV}\) and
\(\delta=-0.07655\,\mathrm{GeV}^2\). The splitting becomes
\(28.8\,\mathrm{MeV}\). In the \(L=0\) tower the imbalance term
vanishes, so the increase in the \(\rho(1450)\) mass comes entirely
from refitting \(\kappa\). The squared-mass ratio of its first two
levels remains \(3\), compared with \(3.57\) from the quoted central
values.

A change in radial spacing requires dependence on the number of
joint steps. A term \(\widehat N_s\widehat N_t\), with eigenvalue \(n(n+L)\), would raise the assigned first radial tensor mass to \(1.901\,\mathrm{GeV}\) once it fits \(\rho(1450)\). The provisional assignment of
\(a_2(1700)\) to that tensor level motivates testing a correction
restricted to equal endpoint weights. Define the spectral projector
\(\widehat P_0=\mathbf{1}_{\{0\}}(\widehat D_e)\) and take
\begin{equation}
 \begin{aligned}
 \Delta\widehat M^{\,2}_{\mathrm{match}}
 &=\frac{g}{2}\widehat P_0
       \bigl(\widehat N_s+\widehat N_t\bigr),\\
 \Delta M^{\,2}_{nL}&=g\,n\,\delta_{L0}.
 \end{aligned}
 \label{eq:meson-matched-step}
\end{equation}
On the range of \(\widehat P_0\), half the sum of the occupations
counts the joint steps from the bottom of the tower. This interaction
is invariant under exchange of the edge ends and commutes with the
vertex weight constraints and the color projection. Because it is
diagonal in the collective basis, its eigenvalue shift is exact for
the specified mass operator. It leaves the \(n=0\) levels fixed and
changes the squared-mass spacing only in the \(L=0\) tower:
\begin{equation}
 \bigl(M_{nLS_M}^{(\delta,g)}\bigr)^2
 =\bigl(4\kappa^2+g\,\delta_{L0}\bigr)n
  +(4\kappa^2+\delta)L+2\kappa^2S_M .
 \label{eq:meson-projected-spectrum}
\end{equation}
The edge algebra supplies the projector and the joint occupation
count. The linear dependence on that count and the coefficient \(g\)
are phenomenological choices.

Keeping \(\kappa\) and \(\delta\) fixed, the \(\rho(1450)\) central
mass gives \(g=M_{\rho(1450)}^2-3M_{\rho^0}^2
   =0.34314\,\mathrm{GeV}^2\).
Three masses have now fixed the three couplings, and the last column of Table~\ref{tab:meson-spectroscopic-tests} gives the result. The masses of \(a_2(1320)\), \(a_4(1970)\) and \(a_2(1700)\) are not fitted, and they come out within \(1.4\%\) of their quoted central values. The splitting of \(\rho(1450)\) and \(a_2(1320)\) goes from zero in the soft wall to \(28.8\,\mathrm{MeV}\) with the imbalance term and to \(151.0\,\mathrm{MeV}\) with both terms, against the quoted \(146.8\,\mathrm{MeV}\).
This last number uses the fitted
\(\rho(1450)\) mass and the orbital prediction for \(a_2(1320)\).
The \(a_2(1700)\) mass was outside the numerical fit, but its
assignment informed the choice of interaction. The projected model
predicts \(1.921\,\mathrm{GeV}\) for the \((2,0,1)\) level, since \(\bigl(M_{2,0,1}^{(\delta,g)}\bigr)^2
 =2M_{\rho(1450)}^2-M_{\rho^0}^2\).
This relation tests the assumed constant squared-mass spacing of the
vector \(s\)-wave tower, conditional on identifying the experimental
states that belong to it.

\section{Junctions}
\label{subsec:network-composition}

Network language naturally extends beyond the meson chain: larger networks are assembled from open components through interfaces and gluing. An interface will turn out to be one more lock. Larger junctions carry more directions than their balance laws can lock, so they reach one tower only after additional locking, and there is more than one way to lock them. Appendix~\ref{app:gluing-details} collects the assumptions and the details that this section quotes.

\subsection{Gluing: an interface is one more lock}
\label{subsec:glued-clock}

Two open components are glued by asking that what leaves one enters the other. We therefore expect one matching for the exposed elliptic weight and one balance for color. An open component is a network with one end left unglued: its exposed end carries a color representation that no vertex has averaged and an elliptic weight that no law has balanced, and \(\mathcal H_{\Gamma}^{\mathrm{open}}\) is its space of states before these two conditions. Let two graphs \(\Gamma_1\) and \(\Gamma_2\) have oppositely oriented interfaces, and let \(\omega_i=b_i^TW_i\) be the exposed weight of component \(i\), with an integral covector \(b_i\). Varying the multipliers of the common frame \(G_\Sigma=G_{\mathrm{ell}}\times SU(N_c)\) gives
\begin{equation}
 \omega_1=\omega_2,
 \qquad J_1^A+J_2^A=0.
 \label{eq:gluing-interface-constraints}
\end{equation}
Classically, the gluing is thus a reduction at the shared frame \cite{MarsdenEtAl2007ReductionByStages,MaizaMayrandLaxKirchhoff}. On the quantum side each matching becomes a projector. For interface color actions \(U_i(h)\), the composite Hilbert space is defined by
\begin{equation}
 \begin{aligned}
 P_\Sigma
 &=\mathbf 1_{\{0\}}(D_\Sigma)
   \int_{SU(N_c)}dh\,U_1(h)\otimes U_2(h),\quad
 \mathcal H_{\Gamma_1\#_\Sigma\Gamma_2}
 =\operatorname{Ran}P_\Sigma
 \subseteq\mathcal H_{\Gamma_1}^{\mathrm{open}}
 \otimes\mathcal H_{\Gamma_2}^{\mathrm{open}},
 \end{aligned}
 \label{eq:quantum-network-gluing}
\end{equation}
where \(D_\Sigma\) is the self-adjoint difference of the two exposed weights. Its zero spectral projector selects equal interface weights on the discrete weight Hilbert spaces, while the normalized Haar averaging of the color factor selects the color invariant combinations of states. A pair of open states survives when the color labels are conjugate and the exposed weights are equal, and nothing else is asked of them.

Each component brings its own laws and the interface adds one, so we expect the glued network to lose exactly one direction. For each network, internal constraints of the network implement \(C_iW_i=0\), and the interface adds the row \((b_1^T,-b_2^T)\). The interface condition \(b_1^Tx_1=b_2^Tx_2\) is one linear functional on \(\ker C_1\oplus\ker C_2\), and it is non-zero as soon as one \(b_i\) does not vanish on \(\ker C_i\). Hence
\begin{equation}
 \dim\ker C_{\Gamma_1\#\Gamma_2}
 =\dim\ker C_1+\dim\ker C_2-1 .
 \label{eq:glued-nullity}
\end{equation}
One interface removes exactly one direction: an interface is one more lock. Two components which each carry a single tower therefore glue into a network with a single tower, and a component with \(d\) directions needs \(d-1\) further matchings before it can do so.

Which step does the glued tower take? Imagine each component is already described by a primitive ray, so that its exposed weight is \(\omega_i=\omega_i^{(0)}+a_iN_i\) with an integral slope \(a_i=b_i^Tr_i\in\mathbb Z_{>0}\). Two clocks whose exposed weights advance by \(a_1\) and \(a_2\) per tick agree again after \(\operatorname{lcm}(a_1,a_2)\). Writing \(g=\gcd(a_1,a_2)\), the first makes \(a_2/g\) ticks while the second makes \(a_1/g\), and that is one tick of the glued clock. The towers are compatible when \(\omega_2^{(0)}-\omega_1^{(0)}\in g\mathbb Z\), and the entire nonnegative solution set is then
\begin{equation}
 (N_1,N_2)=(N_1^{(0)},N_2^{(0)})
 +N\left(\frac{a_2}{g},\frac{a_1}{g}\right),
 \qquad N\in\mathbb Z_{\geq0}.
 \label{eq:glued-occupation-ray}
\end{equation}
The composite direction \(r_{\Gamma_1\#\Gamma_2}=((a_2/g)r_1,(a_1/g)r_2)\) preserves the internal excitation pattern for each component while advancing both exposed weights by the least common multiple \(\operatorname{lcm}(a_1,a_2)\). With \((s_1,s_2)=(a_2/g,a_1/g)\), the component clocks \(Q_i=N_i+\alpha_i\) increase by \(s_i\) per collective excitation. Dividing their sum by \(s_1+s_2\) defines our unit clock for the large network, \(Q_\#=N+\alpha_\#\). Complete rays are closed under gluing, and the larger network can be used as a component at a further interface. The common spacing \(2\Omega\) of the glued network is the assumption of a common scale stated above Eq.~\eqref{eq:quantum-clock-calibration}, applied to \(Q_\#\), and not a result of the gluing. Radially the glued network is one tower with the intercept \(\alpha_\#\), and by Section~\ref{subsec:radial-universality} this is all that the radial description keeps of the gluing.

\subsection{The Y-junction, locked in two ways}
\label{subsec:gluing-multiquark-lfhqcd}

\begin{figure}[t]
\centering
\begin{tikzpicture}[font=\footnotesize,
  parton/.style={circle,draw=networkblue,fill=blue!8,line width=.7pt,
    minimum size=5.4mm,inner sep=0pt},
  jn/.style={circle,draw=red!65!black,fill=red!9,line width=.7pt,
    minimum size=4.6mm,inner sep=0pt}]
  \begin{scope}
    \node[parton] (a) at (-1.1,.6) {\(q\)};
    \node[parton] (b) at (-1.1,-.6) {\(q\)};
    \node[parton] (c) at (1.2,0) {\(q\)};
    \node[towerdot] (v) at (0,0) {};
    \draw[towermove] (a)--(v); \draw[towermove] (b)--(v); \draw[towermove] (v)--(c);
    \draw[towerlock] (-1.48,.6)--(-1.62,.6)--(-1.62,-.6)--(-1.48,-.6);
    \node at (0,-1.25) {(a) \(r=(1,1,2)\)};
  \end{scope}
  \begin{scope}[xshift=3.7cm]
    \node[parton] (a) at (-1.0,.62) {\(q\)};
    \node[parton] (b) at (-1.0,-.62) {\(q\)};
    \node[parton] (c) at (1.15,0) {\(q\)};
    \node[jn] (v) at (0,0) {\(J\)};
    \draw[towermove] (a)--(v); \draw[towermove] (b)--(v); \draw[towermove] (c)--(v);
    \node at (0,-1.25) {(b) \(r=(1,1,1,3)\)};
  \end{scope}
  \begin{scope}[xshift=7.6cm]
    \node[parton] (a) at (-1.1,.6) {\(q\)};
    \node[parton] (b) at (-1.1,-.6) {\(q\)};
    \node[parton] (c) at (1.1,.6) {\(\bar q\)};
    \node[parton] (d) at (1.1,-.6) {\(\bar q\)};
    \node[towerdot] (v) at (0,0) {};
    \draw[towermove] (a)--(v); \draw[towermove] (b)--(v); \draw[towermove] (v)--(c); \draw[towermove] (v)--(d);
    \draw[towerlock] (-1.48,.6)--(-1.62,.6)--(-1.62,-.6)--(-1.48,-.6);
    \draw[towerlock] (1.48,.6)--(1.62,.6)--(1.62,-.6)--(1.48,-.6);
    \node at (0,-1.25) {(c) one tower};
  \end{scope}
  \begin{scope}[xshift=11.6cm]
    \node[parton] (a) at (-1.1,.6) {\(q\)};
    \node[parton] (b) at (-1.1,-.6) {\(q\)};
    \node[parton] (c) at (1.1,.6) {\(\bar q\)};
    \node[parton] (d) at (1.1,-.6) {\(\bar q\)};
    \node[towerdot] (v) at (0,0) {};
    \draw[towermove] (a)--(v); \draw[towermove] (b)--(v); \draw[towermove] (v)--(c); \draw[towermove] (v)--(d);
    \draw[towerlock] (-1.1,.92)--(-1.1,1.04)--(1.1,1.04)--(1.1,.92);
    \draw[towerlock] (-1.1,-.92)--(-1.1,-1.04)--(1.1,-1.04)--(1.1,-.92);
    \node at (0,-1.4) {(d) two towers};
  \end{scope}
\end{tikzpicture}
\caption{Junctions and their lockings. (a) The Y-junction with the pair locked, \(W_1=W_2\). (b) The symmetric Y-junction with a localized orbit \(J\) and \(W_1=W_2=W_3\). (c) The four-legged network with the diquark and the antidiquark locked, which leaves one tower. (d) The same network with the meson--meson matching, which leaves two.}
\label{fig:junctions}
\end{figure}
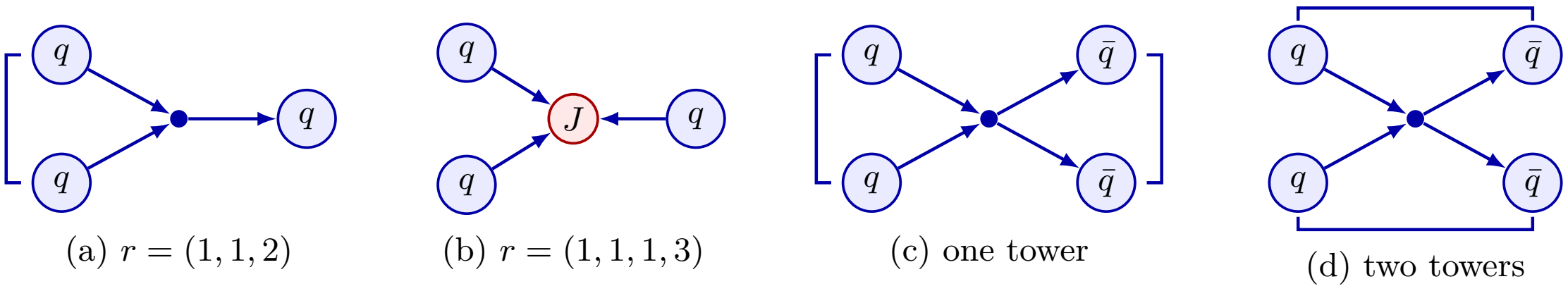

Let us specialize for color \(N_c=3\). Both networks below are candidates only: they carry no spin--flavor structure, no fermions, no longitudinal dynamics and no currents. Let three quark node sectors be joined by edges with a common vertex, as in Fig.~\ref{fig:junctions}(a). Each leg carries the fundamental color representation \(\mathbf3\), and the invariant
\(\epsilon_{ijk}\) contracts their transported color indices into a
singlet. Let us assign weights \(W_a=n_a+k_a\) with \(C_B=(1,1,-1),\,\,\,
 k=\left(\tfrac12,\tfrac12,1\right).\)
These fixed orbits satisfy $k_1+k_2=k_3$, so conformal matching gives
\begin{equation}
 W_1+W_2=W_3
 \quad\Longrightarrow\quad
 n_3=n_1+n_2,\qquad
 n=(p,q,p+q),\quad p,q\in\mathbb Z_{\geq0},
 \label{eq:baryon-two-directions}
\end{equation}
The sign pattern of \(C_B\) is an assumption of the model and not a consequence of the color structure: three legs of equal orbit sign give \(W_1+W_2+W_3=0\), which has no positive solution, so the three legs cannot all sit on the same sheet. We take the opposite-sheet leg to be the active quark of the quark--diquark organization.

The junction has two directions. Before locking, either leg of the pair can climb alone as long as the third follows. The color contraction admits a quark--diquark organization, in which the first two triplets combine into \(\bar{\mathbf3}\). For a single collective excitation one needs the additional conformal matching \(W_1=W_2\):
\begin{equation}
 n=(N,N,2N),\qquad
 W=\left(N+\tfrac12\right)(1,1,2),\qquad
 Q_\#=N+\tfrac12.
 \label{eq:y-junction-collective-ray}
\end{equation}
Once the pair is locked, the third tower climbs two floors for each floor of the pair, because it balances their sum. The matching \(W_1=W_2\) is a postulate: it expresses that the two legs forming the color \(\bar{\mathbf3}\) pair move as one cluster. The associated radial coordinate is \(\zeta_B^2=x(1-x)b_{qD}^{\,2}\), with \(x\) the active quark's longitudinal momentum fraction and \(b_{qD}\) its separation from the pair's transverse center of momentum \cite{BrodskyEtAl2016Universal}.

There is a second way. A vertex that treats the three quark legs alike is obtained when the junction itself carries a localized conformal orbit \(J\), colorless and on the sheet opposite to the legs, as in Fig.~\ref{fig:junctions}(b). With the symmetric locking \(W_1=W_2=W_3\), again a postulate, it selects the step \(r=(1,1,1,3)\) and the clock of Eq.~\eqref{eq:symmetric-junction-ray} in Appendix~\ref{app:gluing-details}. For \(k=\tfrac12\) this is the clock \(Q_\#=N+\tfrac12\) of Eq.~\eqref{eq:y-junction-collective-ray}: by Section~\ref{subsec:radial-universality} the two baryon networks have the same normalized radial observables. They differ in their raw amplitudes: one collective step hides six elementary steps for the symmetric junction and four for the quark--diquark one. We therefore keep both vertices. The symmetric one removes the sign assumption of \(C_B\) at the price of a junction orbit and a symmetric locking.

\subsection{Four legs, two pairings and two color channels}
\label{subsubsec:four-legged-tetraquark}
\label{subsubsec:casimir-splitting}

Let us generalize to a vertex joining two \(\mathbf3\) quark node sectors and two \(\bar{\mathbf3}\) anti-quark node sectors. Choose \(C_T=(1,1,-1,-1),\,\,\, k_a=k\geq\tfrac12.\) The conformal law equates the total weights of the quark and antiquark
pairs, and it leaves three directions. The color decompositions \(\mathbf3\otimes\mathbf3=\bar{\mathbf3}\oplus\mathbf6\) and \(\bar{\mathbf3}\otimes\bar{\mathbf3}
 =\mathbf3\oplus\bar{\mathbf6}\)
give two singlet couplings:
$(qq)_{\bar{\mathbf3}}(\bar q\bar q)_{\mathbf3}$ and
$(qq)_{\mathbf6}(\bar q\bar q)_{\bar{\mathbf6}}$.
For the prescribed diquark--antidiquark construction of four-legged tetra-quark geometry of networks, we further impose \(W_1=W_2\) and \(W_3=W_4\) to reduce the dimension to accommodate single collective excitation.
\begin{equation}
 \left.
 \begin{aligned}
 W_1+W_2&=W_3+W_4,\\
 W_1&=W_2,\qquad W_3=W_4
 \end{aligned}
 \right\}
 \quad\Longrightarrow\quad
 \begin{aligned}
 n&=(N,N,N,N),\\
 Q_\#&=N+k.
 \end{aligned}
 \label{eq:four-leg-additional-matching}
\end{equation}
These are the two further matchings that \(\dim\ker C_T=3\) needs by Eq.~\eqref{eq:glued-nullity}. They are postulates, which express that each color pair moves as one cluster, as in Fig.~\ref{fig:junctions}(c). In the \(\bar{\mathbf3}\otimes\mathbf3\) channel, the resulting diquark--antidiquark organization admits the collective coordinate \(\zeta_T^2=x_D(1-x_D)b_{D\bar D}^{\,2}\), where \(x_D\) is the diquark momentum fraction and \(b_{D\bar D}\) is the separation between transverse cluster centers \cite{BrodskyEtAl2016Universal}. The other pairing fails. The alternative meson--meson matching \(W_1=W_3\), \(W_2=W_4\) does not select a single tower. Its two rows sum to \(C_T\), so the constraint matrix has rank two and nullity two, with the two independent primitive directions of two decoupled chains, as in Fig.~\ref{fig:junctions}(d). The locks need not be rigid: with a penalty \(\lambda\) for the relative occupations of each pair, the locked tower is the zero-energy sector of the penalty, and for \(\lambda>\Omega/2\) the spectrum starts, level by level, with the locked tower and its spacing \(2\Omega\) (Appendix~\ref{app:gluing-details}).

In the \(BF_2\) limit the two singlet couplings are degenerate. They separate when the Yang--Mills coupling is restored. By the offset of Eq.~\eqref{eq:app-ym-network-offset}, the two channels then differ only by the Casimir energy of the interface edge. Resolve the diquark--antidiquark interface into an edge of length \(\ell_\Sigma\) that carries the representation \(R\in\{\bar{\mathbf3},\mathbf6\}\) of the diquark. Its energy is \(E_R=\sigma_R\,\ell_\Sigma\), with the tension \(\sigma_R=\tfrac12g_{\mathrm{col}}^2C_2(R)\) of Eq.~\eqref{eq:app-ym-wilson-area-law} for the color coupling \(g_{\mathrm{col}}\). In the normalization \(C_2(\mathbf3)=C_2(\bar{\mathbf3})=\tfrac43\) one has \(C_2(\mathbf6)=C_2(\bar{\mathbf6})=\tfrac{10}{3}\), hence \(E_{\mathbf6}-E_{\bar{\mathbf3}}=g_{\mathrm{col}}^2\ell_\Sigma\). The \((qq)_{\mathbf6}(\bar q\bar q)_{\bar{\mathbf6}}\) channel is therefore lifted above the \((qq)_{\bar{\mathbf3}}(\bar q\bar q)_{\mathbf3}\) channel, while each channel keeps its conformal tower, with the same slope \(4\kappa^2\) and the same intercept \(\alpha=k\). In the sense of Section~\ref{subsec:radial-universality} the color channel is therefore seen by the radial sector only through the offset.

\section{What survives}
\label{subsec:radial-universality}

The collective algebra is fixed by the clock and its lowest weight, so distinct interiors can share the same radial physics. The radial description hears the ticking of the clock and its lowest note \(\alpha_\Gamma\). How many towers are locked behind each tick is not audible. In this section we make this precise, and then we ask which probes still see the interior.

\subsection{Radial universality}
\label{subsec:radial-universality-statement}

The normalized action of the operators is given by Eqs.~\eqref{eq:cco-general-physical-basis} and \eqref{eq:cco-normalized-lowering-action}.
These coefficients solely depend on \(\alpha\). If one has two towers with the same \(\alpha>0\), the towers are related by the unitary basis map
\begin{equation}
 \mathsf V_{21}
 =\sum_{N\geq0}|\Phi_{\Gamma_2,N}\rangle \langle\Phi_{\Gamma_1,N}|,\qquad
 \mathsf V_{21}\widehat{\mathcal K}^{\Gamma_1}_a
 =\widehat{\mathcal K}^{\Gamma_2}_a\mathsf V_{21},
 \label{eq:inter-network-unitary}
\end{equation}
where \(a=0,+,-.\) With the same scale \(\kappa\) and the same additive mass-squared offset, their mass and size probabilities and correlations agree. The equality of the lowest weights is also necessary: an intertwiner carries the spectrum \(N+\alpha_1\) of the first clock onto the spectrum \(N+\alpha_2\) of the second, and since each tower is an irreducible module, \(\mathsf V_{21}\) is then fixed up to one overall phase. Hence \(\alpha\) is the complete invariant of the normalized radial description: the radial observables determine it, and nothing else of the network. We call this the radial universality of interior organization. The quark--diquark and the symmetric baryon vertex at \(k=\tfrac12\) are radially the same, and so are a glued network and a single chain with the same \(\alpha_\Gamma\). Within the model, this is how one radial equation can serve different interiors. It is also a caution: agreement with a radial spectrum does not test a picture of the interior.

\subsection{Boundary sources count the excitation directions}
\label{subsec:boundary-source-response}

Push on one sector: a locked network can give way only along its allowed joint moves, so the responses span as many directions as there are unlocked moves, and exactly one, along \(r\), for a single tower. Let us couple dimensionless parameters \(\eta_a>0\) to the positive elementary weights and evaluate the generating function in a fixed normalized color channel:
\begin{equation}
 Z_\Gamma(\eta)
 =\operatorname{Tr}_{\mathcal H_{\Gamma,\iota}^{\mathrm{adm}}}e^{-\sum_a\eta_a\widehat W_a}
 =\sum_{n\in\mathcal N_\Gamma(k)}e^{-\eta^T(n+k)}
 \leq e^{-\eta^Tk}\prod_a(1-e^{-\eta_a})^{-1}<\infty.
 \label{eq:boundary-source-generating-function}
\end{equation}
Its second derivatives are the covariances of the weights, \(\chi_{ab}=\partial_{\eta_a}\partial_{\eta_b}\log Z_\Gamma
 =\operatorname{Cov}_\eta(W_a,W_b)\). For a real \(u\),\,\, \(u^T\chi u=\operatorname{Var}_\eta(u^TW)\). Since every allowed state has a positive statistical weight, the variance vanishes exactly when \(u\) annihilates all admissible differences. The admissible differences span \(\ker C_\Gamma\), so that \(\ker\chi=\operatorname{im}C_\Gamma^T\) and \(\operatorname{rank}\chi=\dim\ker C_\Gamma\): the rank of the response counts the joint moves. For a single tower the sources read the intercept \(\alpha_\Gamma\) and, through \(\eta^Tr\) and the ratios \(\chi_{ab}/\chi_{aa}=r_b/r_a\), the direction \(r\) of the collective step, which the normalized radial data do not contain. The individual labels \(k_a\) do not appear. For the four-legged network the response tells the two pairings of Fig.~\ref{fig:junctions} apart: its rank is one for the diquark matching and two for the meson--meson matching.

\subsection{The unnormalized size product reads the raw amplitude}
\label{subsec:interior-size-observable}

The raw amplitude \(A_\Gamma(N)\), which the normalization removed, is nevertheless a matrix element of a gauge-invariant size observable. The idea is to ask every tower to step at once and not to rescale. The transition strength is then the single-tower strength raised to the number of towers, so it counts them. Consider the projected product of the constituent squared coordinates of Section~\ref{subsec:collective-radial-size},
\begin{equation}
 \widehat\Pi_\Gamma
 :=\widehat P_\Gamma
 \left(\prod_{a=1}^{S}\widehat x_a^{\,2}\right)
 \widehat P_\Gamma .
 \label{eq:interior-size-observable}
\end{equation}
Each factor changes its own occupation by at most one unit. On a ray with \(r=(1,\ldots,1)\), a matrix element between neighboring levels therefore needs the shifting part \(-\kappa^{-2}\widehat L_{a,\pm}\) of every factor, the diagonal element needs the diagonal part \(2\kappa^{-2}\widehat W_a\) of every factor, and all mixed terms leave the ray. The observable is therefore tridiagonal like \(\widehat{\zeta_\Gamma^{\,2}}\). Its diagonal entries are the products \(\prod_a2W_a(N)/\kappa^{2S}\), and its off-diagonal entries are the raw amplitudes, \((-1)^SA_\Gamma(N)/\kappa^{2S}\). For \(S\) equal-weighted matched towers the ratio of its off-diagonal to its diagonal entry is that of the collective size raised to the power \(S\), and both ratios are independent of \(\kappa\): comparing them counts the sectors \(S\) without boundary sources. For the meson chain at \(L=0\) and \(N=1\) the ratios are \(-\tfrac{8}{27}\) and \(-\tfrac23\), so \(S=3\). Two interiors with the same \(\alpha_\Gamma\), and hence the same normalized radial observables, are therefore distinguished by \(\widehat\Pi_\Gamma\). For a primitive step with some \(r_a\geq2\), such as the locked Y-junction, the observable that carries the amplitude is the product of the powers \(r_a\) of the constituent sizes. It separates the two baryon vertices, whose collective steps hide four and six elementary steps.

These probes also state in what sense \(\widehat{\zeta_\Gamma^{\,2}}\) is an input. The collective size is not the projection of a constituent coordinate, which is diagonal, and it is not the operator that constituent probes induce under softened constraints, which carries \(A_\Gamma(N)\) (Appendix~\ref{app:soft-constraint-computation}). Which operator represents a physical current is not decided inside the model.

\section{Discussion and outlook}
\label{sec:discussion}

We asked how several components interior to a hadron can support a description organized by a single radial excitation number. In the boundary network the answer is a count. Each sector is a tower, each balance law is a lock, and a network whose locks leave one joint move is bound to move as one. No energetic preference among the allowed states enters this answer: restoring the Yang--Mills coupling lifts a network with fixed labels by a constant and changes none of its steps (Appendix~\ref{app:ym-bf-network}). What confines in our sense is the set of constraints. The area law of \(YM_2\) is kinematical, and we do not read it as a derivation of confinement.

What does a common radial description reveal? One number and one scale. The collective tower, with the one conformal algebra that its clock admits, is the module \(\mathcal D^+_{\alpha_\Gamma}\). Its clock gives a linear radial trajectory, with the slope set by \(\kappa\) and the intercept by \(\alpha_\Gamma\). For the meson chain the orbital label is more than a calibration. With all orbit labels at \(\tfrac12\), the orbital quantum number \(L\) is the transverse angular momentum of the two-label edge, and the orbital trajectory is the spectrum of one network. The collective ladder is there the ladder of the edge, and \(\zeta\) is the coordinate of the edge. Radial and orbital excitations are then different moves of that edge, and two of its operators lift their soft-wall degeneracy: with three masses as input, three further masses of the family come out within \(1.4\%\).

What does it hide? Everything else. Several components can participate in a single collective excitation, and the normalized radial algebra does not tell how many they are, on which graph they sit, or which orbit labels they carry. Boundary sources recover the number of independent excitation directions, as the rank of their susceptibility, and the direction of the collective step. The product of constituent sizes that is not normalized recovers the raw amplitude of the collective step. A probe of one constituent, in contrast, sees a size that does not move the level, and the color channel is seen by the radial sector only through its offset.

Three inputs remain inputs: the scale \(\Omega\) and its equality across networks, the spin term, and the reading of the radial coordinate. The collective algebra is not among them. It is the only conformal algebra that the clock admits on the tower, and the normalization of its ladders is forced. What is assumed is that the squared radial coordinate of the hadron is its parabolic generator. The edge matching away from \(k_e=\tfrac12\), the cluster lockings and the sign pattern of the baryon junction are postulates. In the spectroscopy, the edge algebra supplies the two operators, while their coefficients and the linear dependence on the count of joint steps are phenomenological choices, and the assignment of \(a_2(1700)\) informed the choice of the second operator. Its next test is the vector \(s\)-wave level that it places at \(1.921\,\mathrm{GeV}\).

These results suggest a program, and each of its steps starts from something that is already in hand. The first step is to make the locks dynamical: hops inside a pair make the relative occupations of the four-legged network move, and their effect on the locked tower will tell how an approximately isolated radial tower emerges. The second step is to decide which operator represents a current. A current that couples through the collective size has, by Eq.~\eqref{eq:cco-emergent-radial-locality}, the matrix elements of the radial problem, the same for all interiors with the same \(\alpha_\Gamma\). A current that couples to the constituents sees the raw amplitude once the constraints are softened, and it resolves the interior. Computing both for the meson chain, with longitudinal wavefunctions and conserved currents coupled to the boundary sectors, would give form factors, charge radii, and transition amplitudes to compare with LFHQCD and lattice results \cite{BrodskyTeramond2008FF,KoponenEtAl2016Pion,Lin2023PionGPD}. The third step extends the sectors. In LFHQCD superconformal quantum mechanics relates the meson and baryon equations \cite{DoschTeramondBrodsky2015,BrodskyEtAl2016Universal}, so fermionic boundary degrees of freedom and a graded conformal factor are the place to ask whether a network can produce the spin term, and to give the Y-junction the spinor dynamics that it lacks. Within the present networks, other dilaton profiles are functions of the same collective operator. A profile correction is thus a second way to change the radial spacing, to be compared with the joint-step operator of Section~\ref{sec:phenomenology}, whose linear form is so far a choice. One could also heat the network: the generating function of Section~\ref{subsec:boundary-source-response} is already a partition function for the weights, and a locked network opens its other directions when the temperature passes the locking scale, which could hint at a \emph{network deconfinement}.

In all of these steps the question remains the one we started with: which locks hold, and what the clock still hears when they loosen. In the present model they hold exactly. Several towers, one clock, and no way to climb alone: the network within the hadron is bound to move as one.

\section*{Acknowledgements}
The author would like to thank Marija Tomašević, Panos Betzios, Mihailo Čubrović, Soner Albayrak, Altuğ Özpineci, Seçkin Kürkcüoğlu, and Bayram Tekin for stimulating discussions and valuable suggestions. This work took many evenings that belonged to Kayra Canpolat; the author thanks her, with love, for giving them so generously. The author acknowledges the use of AI-based tools, GPT-6 Astra (OpenAI) and Claude Fable 5.2 (Anthropic), for condensing and rewording the text under the author's direction, exploring ideas, and performing consistency checks on intermediate calculations. All scientific results have been independently verified by the author, who takes full responsibility for the manuscript. The tools did not determine the research question.

\appendix

\section{Details of the network construction}
\label{app:strip-details}

Sections~\ref{sec:boundary-framework} and~\ref{sec:clock-and-tower} quote four steps of the construction: the reduction of a strip to an edge, the laws that gluing imposes at a vertex, the clock as a class modulo the constraints, and the classification of the graphs with one collective tower. This appendix carries them out and fixes the sign conventions.

\subsection{Reduction of a single strip}
\label{app:strip-reduction}

We start from the bulk action of Eq.~\eqref{eq:bf-strip-action}. In Eq.~\eqref{eq:bf-strip-eom}, \(D_AB=\dd B+\operatorname{ad}^*_AB\), with \(\langle\operatorname{ad}^*_XB,Y\rangle=-\langle B,[X,Y]\rangle\). Let us record the variation behind these equations, since its last term will come back when we choose the boundary polarization:
\[
 \delta S_{e,\mathrm{bulk}}^{BF}
 =\int_{M_e}\!\langle\delta B_e,F[A_e]\rangle
 -\int_{M_e}\!\langle D_{A_e}B_e\wedge\delta A_e\rangle
 +\int_{M_e}\!\dd\langle B_e,\delta A_e\rangle .
\]
In the second term on the right-hand side, \(\langle\alpha\wedge\beta\rangle\) denotes the pairing of the Lie-algebra parts of two forms together with the wedge product of their form parts, \(\langle\alpha\wedge\beta\rangle=\alpha_a\wedge\beta^a\). In the canonical form of Eq.~\eqref{eq:bf-canonical-form} the temporal connection imposes \(D_sB=0\), while the bulk
symplectic potential is
\begin{equation}
 \Theta_e^{\mathrm{bulk}}
 =
 \int_0^1\!\dd s\,\langle B,\delta A_s\rangle.
\end{equation}
On the interval every \(A_s\) can be written as \(A_s=h^{-1}\partial_s h\) with a group-valued \(h(s)\), and with
\(\xi=h^{-1}\delta h\) one finds \(\delta A_s=\partial_s\xi+[A_s,\xi]=D_s\xi\).
Integration by parts, with \(D_sB=0\), gives
\begin{equation}
 \left.\Theta_e^{\mathrm{bulk}}\right|_{D_sB=0}
 =\left.\langle B,\xi\rangle\right|_0^1.
 \label{eq:appendix-endpoint-potential}
\end{equation}
The redundancy \(h(s)\mapsto c(t)h(s)\), which leaves \(A_s\) unchanged, is fixed by the endpoint choice \(h(1)=\mathbf1\). Define
\(g_e=h(0)^{-1}\) and \(p_e=B(1)\). Then
\(B(0)=\operatorname{Ad}_{g_e}^*p_e\) and
\(\xi(0)=-\delta g_e\,g_e^{-1}\).
Substitution leaves the holonomy
\(g_e\in G\) and its conjugate charge \(p_e\in\mathfrak g^*\) of Eq.~\eqref{eq:bf-cotangent-reduction}. The pair \((g_e,p_e)\) is all that survives, because gauge transformations that are trivial at both ends of the strip change neither; the steps are those of the reductions cited in Section~\ref{sec:bf}.

The signs of the endpoint charges follow from the frame changes. Since \(\omega_e=\delta\Theta_e\) and thus
\(\iota_{X_F}\omega_e=-\delta F\), the infinitesimal generator of a frame change,
\(\delta g_e=\xi_sg_e-g_e\xi_t\), yields
\begin{equation}
 \displaystyle
 \iota_{X_{(\xi_s,\xi_t)}}\omega_e
 =-\delta\!\left(
 \langle J_{e,s},\xi_s\rangle-\langle J_{e,t},\xi_t\rangle
 \right).
 \label{eq:correct-moment-map-sign}
\end{equation}
We normalize Poisson brackets as \(\{F,G\}=X_G(F)\), for which \(\Theta=p\,\delta q\) gives \(\{q,p\}=1\).

The orientation reversal should preserve the moment maps. It is implemented by the cotangent lift of the group inversion, \(g_{\bar e}=g_e^{-1}\) and \(p_{\bar e}=-\operatorname{Ad}_{g_e}^{*}p_e\). The reversal preserves the symplectic potential and gives \(J_{\bar e,s}=-J_{e,t}\) and \(J_{\bar e,t}=-J_{e,s}\). It exchanges the orbit sheets from positive to negative or vice versa, which after quantization will correspond to the exchange of the extremal-weight modules of the conformal sector with their duals. The simultaneous reversal of incidence and orbit signs leaves the oriented contribution of the edge to each vertex unchanged.

For the product group we take
\(S_{\partial,e}=S_{\partial,e}^{\mathrm{conf}}
+S_{\partial,e}^{\mathrm{col}}\),
with each term depending only on its own factor, and impose the
conformal and color constraints on their respective factors. The product group factorizes at every step, and the details are in Appendix~\ref{app:product-bf-factorization}.

\subsection{Boundary polarization and the vertex laws}
\label{app:vertex-laws}

The choice of boundary polarization decides which endpoint variations are allowed. For a bare strip, the on-shell boundary variation gives
\begin{equation}
 \left.\delta S_{BF,e}\right|_{\partial e}
 =\sum_{v\in\partial e}\sigma_{ve}
 \int\!\dd t\,
 \left\langle J_{e,v},\left.\delta A_{t,e}\right|_v\right\rangle.
 \label{eq:At-polarization}
\end{equation}
This is the total derivative recorded in Appendix~\ref{app:strip-reduction}: with the orientation \(\dd t\wedge\dd s\) it contributes \(-\int\!\dd t\,\langle B,\delta A_t\rangle\big|_0^1\) at the two ends of the strip, where \(B(0)=J_{e,s}\) and \(B(1)=J_{e,t}\), and the potential \(\Theta_e^{\mathrm{bulk}}\) at the initial and final times.
For an isolated endpoint of the strip, this permits a fixed \(A_t\). At a glued endpoint the boundary value of \(A_t\) is shared by the edges that meet there, and this shared value, \(-a_v\), is the vertex field that we gauge. Formally, the reduction is \(\mathcal P_\Gamma^{\mathrm{red}}
=\mu^{-1}(0)/\prod_vG_v^{\mathrm{gauged}}\). In the language of Eq.~\eqref{eq:At-polarization}, only the \(K_0\) component of the conformal \(A_t\) is promoted to the varied vertex field \(a_v^0\) at a glued endpoint; its remaining components are held fixed at zero there, which that equation permits.

The weights of Section~\ref{subsec:vertex-gluing} are signed moment-map components. For a conformal sector with orbit sign \(\epsilon_a\), the positive magnitude is denoted by \(w_a=\epsilon_a W_a>0\). For instance, \(W_{v\alpha}=\epsilon_{v\alpha}w_{v\alpha}\). An edge on sheet \(\epsilon_e\) contributes \(\sigma_{ve}\epsilon_e w_{e,v}\). If one reverses the orientation of the edge, both \(\sigma_{ve}\) and \(\epsilon_e\) change sign, which means the contribution is unchanged. Once the vertex laws and edge matchings are written, \(W_a\) denotes the positive magnitude \(w_a\), and the orbit signs are absorbed into the coefficients of the constraints.

The gauge invariance of the vertex law~\eqref{eq:elliptic-vertex-law} should be checked separately. Under \(h_v=e^{\alpha_vK_0}\), the kinetic term changes by
\(\delta L_{\mathrm{kin}}=\sum_v\dot\alpha_vC_v\).
The explicit transformation of the common boundary vertex gauge field, \(a_v^0\mapsto a_v^0+\dot\alpha_v\), cancels this
variation and establishes the residual elliptic gauge symmetry.

The localized weights balance on the matching surface. If one sums the vertex laws, every edge enters once with each sign, and the internal edge contributions align into the identity \(\sum_vC_v+\sum_eD_e=\sum_{v,\alpha}\epsilon_{v\alpha}w_{v\alpha}\), so that \(\sum_{v,\alpha}\epsilon_{v\alpha}w_{v\alpha}=0\). Without localized sectors the identity is a linear relation among the constraints: one of them is redundant, which is the rank \(V-1\) that we meet in Section~\ref{subsec:incidence-chain-restriction}. The corresponding flow, a common elliptic rotation of all vertex frames composed with the flows of all \(D_e\), does nothing. The edge matching \(D_e\)
commutes with all other elliptic vertex and color constraints.

Two remarks complete the picture. A self-loop would induce an additional independent cycle with its own independent direction and increase the nullity by one for ordinary incidence matching on the vertices, and only additional matching laws could restrict it; this is why our graphs have none. And localized endpoint or junction sectors may also carry orbit actions of the same form as an edge \cite{Kirillov2004}:
\begin{equation}
 S_{v\alpha}^{\mathrm{loc}}
 =\epsilon_{v\alpha}\int\!\dd t\,
 \left\langle\lambda_{k_{v\alpha}},
 u_{v\alpha}^{-1}(\dot u_{v\alpha}-a_vu_{v\alpha})
 \right\rangle,\qquad
 J_{v\alpha}=\epsilon_{v\alpha}\Ad_{u_{v\alpha}}^*\lambda_{k_{v\alpha}}.
 \label{eq:orbit-localized-action}
\end{equation}
The localized contributions enter the symplectic term and the vertex coupling of the graph action \(S_\Gamma\) of Eq.~\eqref{eq:network-boundary-action}.

\subsection{The clock modulo the constraints and its unit increment}
\label{app:clock-class}

The clock of Section~\ref{subsubsec:surviving-clock} is a class modulo the constraints. A shift of \(h\) by an element of \(\operatorname{im}C_{\mathrm{red}}^T\) is absorbed by the multipliers and leaves the physical spectrum unchanged. On the linear constraint space \(\ker C_{\mathrm{red}}\), whose positive part has a non-empty interior when it is non-empty, two clock functionals agree if and only if their covectors satisfy \(h'=h+C_{\mathrm{red}}^T\gamma\) \cite{HenneauxTeitelboim1992}. In particular,
\begin{equation}
 Q_{h'}-Q_h
 =
 \gamma^TC_{\mathrm{red}}W
 \approx0.
\end{equation}
Hence the clock functionals are classified by \([h]\in\mathbb R^S/\operatorname{im}(C_{\mathrm{red}}^T)\), and a representative can be taken in \(\ker C_{\mathrm{red}}\).

The unit increment \(h^Tr=1\) of Eq.~\eqref{eq:primitive-clock-spectrum} is a faithfulness condition on the residual elliptic \(U(1)\). With \(c=h^Tr\), the operator \(e^{i\theta\widehat Q_h}\) acts on the level \(N\) of a complete tower as \(e^{i\theta cN}\) up to a common phase, which is \(2\pi\)-periodic and faithful only for \(c=1\).
The unit-increment clock is fixed by the one-dimensional occupation sector uniquely modulo the constraints.
All covectors satisfying \(h^Tr=1\) retain the same intercept \(\alpha_\Gamma\) of the whole graph, since two such covectors differ by an element of \(\operatorname{im}C_\Gamma^T\). This rests on the homogeneous laws \(C_\Gamma W=0\); when an edge label \(D_e\) is fixed at a non-zero value the laws become inhomogeneous, and the intercept then depends on the representative, as we describe in Section~\ref{subsec:orbital-edge-label}.

\subsection{Complete towers under ordinary incidence}
\label{app:incidence-classification}

Section~\ref{subsec:incidence-chain-restriction} states that the chain and the closed loop are the two classes of complete collective towers under ordinary incidence matching. Here is the argument, which is a count of ranks followed by positivity.

The count of Eq.~\eqref{eq:incidence-nullity} is quickly checked. A left null vector \(y\) of the edge columns obeys \(y_{s(e)}=y_{t(e)}\) on every edge, so it is constant on a connected graph, and a single localized column \(\epsilon_ae_{v(a)}\) then forces \(y=0\).

For \(m\geq1\) a one-dimensional kernel selects \(m=2\) and \(b_1=0\), a tree with one source and one sink. The positivity then removes every branch outside the path joining the two localized sectors: such a branch ends in an uncharged leaf, and the vertex law at that leaf forces its edge weight to vanish.
Along the remaining path every internal vertex law has to read \(W_{\mathrm{in}}=W_{\mathrm{out}}\), so the edge contributions must follow one direction; two contributions of equal sign at a vertex would give \(W_e+W_{e'}=0\), which has no positive solution. This gives the chain of Eq.~\eqref{eq:unequal-chain-intercept}.

Equation~\eqref{eq:incidence-nullity} assumes \(m\geq1\). For \(m=0\) the incidence matrix has rank \(V-1\), so \(\dim\ker C_\Gamma=E-V+1=b_1\). A one-dimensional kernel then selects \(b_1=1\), and positivity again removes every tree branch, because an uncharged leaf forces its edge weight to vanish. What remains is a single closed cycle whose edge contributions circulate consistently: every vertex law reads \(W_{\mathrm{in}}=W_{\mathrm{out}}\) and \(r=(1,\ldots,1)\). For \(m=1\) the sum of the vertex laws gives \(\epsilon w=0\), which has no positive solution. For the loop with \(E=V\geq2\) matched edges and orbit labels \(k_e\), the vertex laws equate all edge weights, which requires \(k_e-k_{e'}\in\mathbb Z\).

The color space of the loop follows from the Gauss law at the bivalent vertices. If the edge entering a vertex carries the irreducible representation \(R\) and the edge leaving it carries \(R'\), Schur's lemma gives
\begin{equation}
 \operatorname{Inv}_{SU(N_c)}\left(R^*\otimes R'\right)
 =\delta_{RR'}\,\mathbb C,
 \qquad
 \mathcal I_\Gamma=\bigoplus_{R}\mathbb C\,\iota_R,
 \qquad
 \iota_R=\chi_R(U_\Gamma),
 \label{eq:closed-loop-color}
\end{equation}
where \(U_\Gamma\) is the color holonomy around the loop and \(\chi_R\) is the character of \(R\). One representation runs around the whole loop, and each \(R\) contributes a single normalized invariant.

\section{The Yang--Mills limit and its extension to boundary networks}
\label{app:ym-bf-network}

Let us say at the start what this appendix shows. On a strip, two-dimensional Yang--Mills theory and \(BF_2\) theory have the same boundary phase space, the same endpoint charges and the same constraints. They differ by one function, the quadratic Casimir of the edge charge, multiplied by the coupling and by the length of the edge. This function commutes with every charge of the network. Hence the occupation lattice, the kernel of \(C_\Gamma\), the towers and the intercept \(\alpha_\Gamma\) do not depend on the coupling, and the whole Yang--Mills content of a network with fixed labels is a constant offset. This is why a topological bulk is enough for our question, and it is also why the areas are fixed and the tension is a number and not a field. We first treat the compact color factor, where everything is a theorem about heat kernels, then the product theory with the conformal factor, where one caveat has to be stated, and then the network.

\subsection{The compact factor: heat kernel, sewing and the area law}
\label{app:ym-compact-factor}

We start with color alone. Here everything is known in closed form, and we expect the zero-coupling limit to keep the rules of transport and gluing and to lose only the weights.

For the compact Yang-Mills limit, let $G_c=SU(N_c)$ and $\Sigma$ be an oriented Euclidean surface
with area form $\nu_\Sigma$ and total area $\mathcal A$. For a
connection $A$, curvature $F_A=dA+A\wedge A$, and real adjoint
scalar $B$, one can assume a positive-definite invariant pairing. The bulk action and its Gaussian reduction in the first-order bulk form are
\begin{align}
 S_{\mathrm{1st}}[A,B]
 &=-i\int_\Sigma\langle B,F_A\rangle
   +\frac{g_{\mathrm{YM}}^2}{2}
    \int_\Sigma\langle B,B\rangle\,\nu_\Sigma,
 \label{eq:app-ym-first-order}\\
 \int\mathcal DB\,e^{-S_{\mathrm{1st}}[A,B]}
 &=\mathcal N(g_{\mathrm{YM}})
   \exp\left[
   -\frac{1}{2g_{\mathrm{YM}}^2}
    \int_\Sigma\langle F_A,*F_A\rangle
   \right],
 \label{eq:app-ym-gaussian-reduction}
\end{align}
where the imaginary Euclidean coupling implements the \(B\) integral in terms of a Fourier transform with Gaussian damping.
Positivity of the pairing is used here, and we will meet it again for the conformal factor. Here \(g_{\mathrm{YM}}\) is the coupling of the color factor, which we write \(g_{\mathrm{col}}\) outside this subsection.

For a regulated integral, the normalization of the path integral is independent of the connection. Eliminating the adjoint scalar \(B\) recovers the Yang--Mills theory exactly \cite{Witten1992}. The gauge-invariant feature of the limit is supplied by the heat kernel formulation. For a normalized Haar measure, the disk amplitude with fixed boundary holonomy \(U\) is
\begin{equation}
 K_t(U)=
 \sum_{R\in\widehat G_c}
 d_R\chi_R(U)e^{-tC_2(R)/2},
 \qquad t=g_{\mathrm{YM}}^2\mathcal A,
 \label{eq:app-ym-heat-kernel}
\end{equation}
where $d_R$, $\chi_R$, and $C_2(R)$ are the representation
dimension, character, and quadratic Casimir, respectively. Then, the normalization of the Casimir directly follows from the invariant pairing.
Explicitly, \(C_2(R)=\sum_aR(T^a)^\dagger R(T^a)\) for a basis with \(\langle T^a,T^b\rangle=\delta^{ab}\). The values \(C_2(\mathbf3)=\tfrac43\) and \(C_2(\mathbf6)=\tfrac{10}{3}\) of Section~\ref{subsubsec:casimir-splitting} belong to \(\langle X,Y\rangle=-2\operatorname{tr}_{\mathbf3}(XY)\), for which \(C_2(\mathrm{fund})=(N_c^2-1)/2N_c\).
As \(t\downarrow0\) the heat kernel acts distributionally, \(K_t\to\delta_{G_c}\).

For a fixed geometry, \(g_{\mathrm{YM}}\to0\) formally removes the quadratic term in \(B\) and leaves the \(BF_2\) equations localized on flat connections with vanishing curvature. Moreover, the boundary charges are related by parallel transport. The sewing identity comes from the orthogonality of the character
\begin{equation}
 \int_{G_c}dU\,
 K_{t_1}(VU)K_{t_2}(U^{-1}W)
 =
 K_{t_1+t_2}(VW).
 \label{eq:app-ym-heat-kernel-sewing}
\end{equation}
Cutting and rejoining a region thus preserves the disk amplitude when the total area of the manifold and boundary gauge data are preserved. For the \(BF_2\) limit, the Casimir weights consistently approach unity while the formulated composition law survives. This is the mathematical validity of studying the transport through connected and glued pieces \cite{Oeckl2008,IrasoMnev2019}. For general surfaces and gluings, the zero-area limit is understood distributionally.

For a simple contractible loop \(C\) on the plane, one can study how the area law vanishes in the topological limit and what it isolates. Let us define \(W_R(C)=\chi_R(U_C^{-1})/d_R\); with \eqref{eq:app-ym-heat-kernel}, one has
\begin{equation}
 \begin{aligned}
 \langle W_R(C)\rangle_{\mathrm{YM}}
 &=\frac{1}{d_R}\int_{G_c}dU\,
 K_{g_{\mathrm{YM}}^2\mathcal A_C}(U)\chi_R(U^{-1})=e^{-\sigma_R\mathcal A_C},
 \end{aligned}
 \label{eq:app-ym-wilson-area-law}
\end{equation}
where \(\sigma_R=\frac{g_{\mathrm{YM}}^2}{2}C_2(R).\)

\subsection{The product theory: two couplings and one caveat}
\label{app:ym-product-caveat}

Let us now take the product group of the main text,
\(G=G_{\mathrm{conf}}\times G_{\mathrm{col}}\), with
\(G_{\mathrm{conf}}=\widetilde{SL}(2,\mathbb R)\) and
\(G_{\mathrm{col}}=SU(N_c)\). The two Lie algebras are simple and not isomorphic, so an invariant bilinear form on their sum has no mixed term. The most general quadratic term is therefore a sum with two independent couplings,
\[
 \frac{g_{\mathrm{conf}}^2}{2}\langle B^{\mathrm{conf}},B^{\mathrm{conf}}\rangle_{\mathrm{conf}}
 +\frac{g_{\mathrm{col}}^2}{2}\langle B^{\mathrm{col}},B^{\mathrm{col}}\rangle_{\mathrm{col}},
\]
and the product Yang--Mills theory factorizes for the same reason as the product \(BF_2\) theory.
The two factors are not on the same footing, and this is the caveat. The invariant pairing of \(\mathfrak{sl}(2,\mathbb R)\) is indefinite: in the basis of Appendix~\ref{sec:daff} the Casimir is \(K_0^2-K_1^2-D^2\), with one compact and two non-compact directions. The Gaussian integral of Eq.~\eqref{eq:app-ym-gaussian-reduction} is not damped along the directions of negative norm. And the Casimir is not bounded below on the unitary dual: it equals \(k(k-1)\geq-\tfrac14\) on the discrete series, but \(-\tfrac14-s^2\) with \(s\in\mathbb R\) on the principal series, so the sum of Eq.~\eqref{eq:app-ym-heat-kernel} diverges for every \(t>0\).
What survives is the Hamiltonian form of the theory on the sectors we use. On a positive discrete-series sector of label \(k\) the Casimir is the number \(k(k-1)\) of Eq.~\eqref{eq:k-g-relation}, the weight \(e^{-tk(k-1)/2}\) is finite, and the sewing of Eq.~\eqref{eq:app-ym-heat-kernel-sewing} holds sector by sector. We therefore do not claim a Euclidean Yang--Mills theory of the full group \(\widetilde{SL}(2,\mathbb R)\). We claim the statement of the next subsection: on a strip the product theory has a Hamiltonian form, and on the orbit-decorated sectors of the main text its conformal part is a constant. For the conformal factor, Yang--Mills and \(BF_2\) thus differ by nothing that a network can see.

\subsection{Conformal and color factorization of the product \(BF_2\) theory}
\label{app:product-bf-factorization}
We now put the coupling on a strip and ask what it changes. We expect what the opening announced: the phase space and the charges stay, and one function of the edge charge is added. On \(M_e=\mathbb R_t\times[0,1]_s\) with gauge group
\(G=G_{\mathrm{conf}}\times G_{\mathrm{col}}\) the product \(BF_2\) action is a sum over the two factors \(\chi\in\{\mathrm{conf},\mathrm{col}\}\), the gauge transformations act separately, and each factor has its own flat connection \(A_e^\chi\) and covariantly constant charge \(B_e^\chi\).

The same continuation of the full Eq.~\eqref{eq:app-ym-first-order}, with \(\nu_{\mathrm E}=i\nu\), gives the real-time product Yang--Mills action on the strip. If the edge has length \(\ell_e\), its area form is \(\nu=\ell_e\,\dd t\wedge\dd s\) on \(s\in[0,1]\), and
\begin{equation}
 S_e^{\mathrm{YM}}
 =S_e^{BF}
 -\sum_{\chi}\frac{g_\chi^2\ell_e}{2}
 \int\!\dd t\int_0^1\!\dd s\,
 \langle B_e^\chi,B_e^\chi\rangle_\chi .
 \label{eq:app-ym-strip-action}
\end{equation}
The flatness condition becomes \(F[A_e^\chi]=g_\chi^2B_e^{\chi\,\sharp}\,\nu\), so that \(B\) is the electric field in units of the coupling, and the second equation is unchanged. With \(F=(\partial_tA_s-D_sA_t)\,\dd t\wedge\dd s\), and after one integration by parts in \(s\),
\[
 S_e^{\mathrm{YM}}=\sum_\chi\int\!\dd t\int_0^1\!\dd s\,
 \Bigl[\langle B^\chi,\partial_tA_s^\chi\rangle_\chi
 +\langle D_sB^\chi,A_t^\chi\rangle_\chi
 -\frac{g_\chi^2\ell_e}{2}\langle B^\chi,B^\chi\rangle_\chi\Bigr]
 +S_{\partial,e}+\text{endpoint terms}.
\]
We read off three things. The canonical pair is \((A_s,B)\) and it does not contain the coupling. The component \(A_t\) is a multiplier for the Gauss law \(D_sB=0\), which is the same as in \(BF_2\). And the coupling appears only in a Hamiltonian density. The symplectic reduction of the strip is therefore the one of \(BF_2\), for every value of \(g_\chi\).
It is the reduction of Section~\ref{sec:bf}, carried out for each factor: the edge keeps the pair \((g_e^\chi,p_e^\chi)\), with the endpoint charges \(J_{e,s}^\chi=\operatorname{Ad}_{g_e^\chi}^{*}p_e^\chi\) and \(J_{e,t}^\chi=p_e^\chi\) related by the transport of Eq.~\eqref{eq:charge-transport}. The coupling enters only through the edge Hamiltonian.

Now the Hamiltonian. By the Gauss law and the invariance of the pairing, \(\langle B,B\rangle\) does not depend on \(s\), so the last term of Eq.~\eqref{eq:app-ym-strip-action} is
\begin{equation}
 H_e^{\mathrm{YM}}
 =\sum_{\chi}\frac{g_\chi^2\ell_e}{2}
 \langle p_e^\chi,p_e^\chi\rangle_\chi
 =\sum_{\chi}\frac{g_\chi^2\ell_e}{2}
 \langle J_{e,s}^\chi,J_{e,s}^\chi\rangle_\chi
 =\sum_{\chi}\frac{g_\chi^2\ell_e}{2}
 \langle J_{e,t}^\chi,J_{e,t}^\chi\rangle_\chi .
 \label{eq:app-ym-edge-hamiltonian}
\end{equation}
Yang--Mills theory on the strip is thus \(BF_2\) theory together with the quadratic Casimir of the edge charge, and \(BF_2\) is the case \(H_e^{\mathrm{YM}}=0\). Two properties follow.

First, the Casimir function Poisson-commutes with the generators of both translations of \(T^*G\),
\[
 \{H_e^{\mathrm{YM}},J_{e,s}^\chi\}=\{H_e^{\mathrm{YM}},J_{e,t}^\chi\}=0 .
\]
Its flow leaves \(p_e\) fixed and lets the holonomy drift along the one-parameter subgroup of \(p_e^\sharp\) at the rate \(g_\chi^2\ell_e\). The charges are conserved and only the frame turns.

Second, on quantization \(H_e^{\mathrm{YM}}\) is a number on every sector of fixed labels: \(\tfrac12g_{\mathrm{col}}^2\ell_eC_2(R_e)=\sigma_{R_e}\ell_e\) for the color representation \(R_e\), with the tension of Eq.~\eqref{eq:app-ym-wilson-area-law}, and \(\tfrac12g_{\mathrm{conf}}^2\ell_e\,k_e(k_e-1)\) for the conformal label \(k_e\), by Eq.~\eqref{eq:k-g-relation}. The second number is bounded below by \(-\tfrac18g_{\mathrm{conf}}^2\ell_e\), reached at \(k_e=\tfrac12\).

\subsection{From the strips to the network: fixed areas and a tension without dynamics}
\label{app:ym-network-offset}
We can now state what Yang--Mills theory adds to a network. The localized orbits sit at points and sweep no area, so they carry no quadratic term. Every other quantity of the network is built from the endpoint charges of its edges: the vertex maps of Eq.~\eqref{eq:vertex-moment-map}, the constraints \(C_v\), \(\mathcal J_v\) and \(D_e\), the weights \(W_a\) and the clock. By the first property of Eq.~\eqref{eq:app-ym-edge-hamiltonian},
\[
 \{H_e^{\mathrm{YM}},C_v\}=\{H_e^{\mathrm{YM}},\mathcal J_v^A\}
 =\{H_e^{\mathrm{YM}},D_{e'}\}=\{H_e^{\mathrm{YM}},W_a\}=0
\]
for all edges and vertices. The constraint surface, the gauge orbits, the affine occupation lattice, the kernel of \(C_\Gamma\), the joint ladders and the intercept \(\alpha_\Gamma\) are therefore the same for every value of the two couplings. On a network with fixed labels the Hamiltonian of the main text changes by a constant,
\begin{equation}
 H_\Gamma^{\mathrm{YM}}=H_\Gamma+E_\Gamma^{(0)},
 \qquad
 E_\Gamma^{(0)}=\sum_e\ell_e
 \Bigl[\sigma_{R_e}+\frac{g_{\mathrm{conf}}^2}{2}\,k_e(k_e-1)\Bigr].
 \label{eq:app-ym-network-offset}
\end{equation}
The Casimir of an edge labels the tower; it is not a floor in it. Turning on the coupling lifts the whole tower and changes none of its steps.
The coupling moves no state from one tower to another and changes no spacing. It shifts all levels of a label sector together, and it separates sectors with different labels, as in Section~\ref{subsubsec:casimir-splitting}, without mixing them. In the language of Section~\ref{subsec:radial-universality}, the Yang--Mills content of a network is in the offset and nowhere else. Since the clock generates \(M^2/2\) in the radial dictionary, \(g_\chi^2\ell_e\) is measured in the units of the clock, that is of mass squared, when the strip time is the time of the clock.

\section{Elementary dAFF realization and domain convention}
\label{sec:daff}
This appendix is intended to fix the elementary operators, modes, and boundary conditions used in the framework. Every elementary tower of the main text is one copy of the mechanics below.

\subsection{Elliptic conformal mechanics}

On the half-line \(q>0\), with \([q,p]=i\), the dAFF generators are
\cite{dAFF1976}
\begin{equation}
 H=\frac12\left(p^2+\frac{g}{q^2}\right),\qquad
 D=-\frac14(qp+pq),\qquad
 K=\frac12q^2.
 \label{eq:daff-generators}
\end{equation}
Here \(p=-i\,\dd/\dd q\) is formal differential notation, with \([q,p]=i\) on \(C_c^\infty(0,\infty)\). For \(g\geq-\tfrac14\), \(H\) and \(G_\Omega\) below denote the Friedrichs realizations of their combined differential expressions, without requiring their kinetic and inverse-square terms separately to act in \(L^2(0,\infty;dq)\). The algebraic identities below hold initially on the common invariant domain
\[
\mathcal D_{\mathrm{fin}}^{(k,\Omega)}
:=\operatorname{span}\{\psi_{n,k}^{(\Omega)}:n\geq0\}
\]
of the modes in Eq.~\eqref{eq:daff-coordinate-wavefunction}. The self-adjoint generators and mutually adjoint closed ladder operators are understood through these realizations and closures.
They obey
\([D,H]=-iH\), \([D,K]=iK\), and \([H,K]=2iD\).

To obtain a discrete tower, choose the positive elliptic
generator as the evolution operator:
\begin{equation}
\begin{aligned}
 G_\Omega
 &=H+\Omega^2K
 =2\Omega K_0=\frac12\left[
 -\frac{\dd^2}{\dd q^2}
 +\frac{g}{q^2}
 +\Omega^2q^2
 \right],
\end{aligned}
\label{eq:elliptic-generator}
\end{equation}
where
\(K_0=\tfrac12(H/\Omega+\Omega K)\), \(\Omega>0\). This choice introduces a scale with normalizable bound states. In the elliptic basis, the other generators read \(K_1=\tfrac12(H/\Omega-\Omega K)\) and
\(K_\pm=K_1\mp iD\); one has
\([K_0,K_\pm]=\pm K_\pm\) and
\([K_-,K_+]=2K_0\).

In a positive discrete-series
representation \(\mathcal D_k^+\) \cite{Kitaev2017},
\begin{equation}
\begin{aligned}
 K_0|n,k\rangle
 &=(n+k)|n,k\rangle,\qquad\qquad
 K_+|n,k\rangle
 =\sqrt{(n+1)(n+2k)}|n+1,k\rangle,\\
 K_-|n,k\rangle
 &=\sqrt{n(n+2k-1)}|n-1,k\rangle.
\end{aligned}
\label{eq:k0-spectrum}
\end{equation}
where \(n\in\mathbb Z_{\geq0}\). We call \(W:=K_0\) the dimensionless elliptic weight. Its
eigenvalues are \(W_n=n+k\), while
\(G_\Omega=2\Omega W\) fixes the dimensionful spacing.

The quadratic Casimir and the regular half-line branch give
\begin{equation}
 \mathcal C
 =K_0(K_0-1)-K_+K_-
 =k(k-1)
 =\frac g4-\frac3{16},
 \qquad
 k=\frac12\left(1+\sqrt{g+\frac14}\right),
 \quad g\geq-\frac14.
 \label{eq:k-g-relation}
\end{equation}
On \(|n,k\rangle\), \((n+k)(n+k-1)-n(n+2k-1)=k(k-1)\). In the coordinate form, \(\mathcal C=K_0^2-K_1^2-D^2=\tfrac12(HK+KH)-D^2\) evaluates to \(\tfrac g4-\tfrac3{16}\). Solving \(k(k-1)=\tfrac g4-\tfrac3{16}\) gives \(k=\tfrac12\bigl(1\pm\sqrt{g+\tfrac14}\bigr)\), and the upper sign is the regular branch selected below. The form \(K_0^2-K_1^2-D^2\) shows one compact and two non-compact directions, which is the indefinite pairing of Appendix~\ref{app:ym-product-caveat}. Classically, with \(D=-\tfrac12qp\), the same combination is \(HK-D^2=\tfrac g4\): for \(g>0\) the half-line phase space is a positive coadjoint orbit, in the chart of Eq.~\eqref{eq:orbit-halfplane-chart}.

We use the universal cover \(\widetilde{SL}(2,\mathbb R)\), allowing continuous orbit labels, and choose the scale-invariant Friedrichs boundary condition at the origin \cite{DerezinskiRichard2017,BruneauDerezinskiGeorgescu2011,EssinGriffiths2006}.
For \(\nu=\sqrt{g+\tfrac14}=2k-1>0\), we have two local solutions, \(q^{1/2\pm\nu}\); at \(\nu=0\), the second
solution is \(q^{1/2}\log q\). Both solutions are square-integrable near the origin for \(-\tfrac14\leq g<\tfrac34\).
Our specific choice selects \(q^{1/2+\nu}\) behavior and excludes the logarithmic term
at \(g=-\tfrac14\), giving the branch \(k\geq\tfrac12\). Let us set \(y=\Omega q^2\) such that \(\psi(q)=q^{2k-1/2}e^{-y/2}F(y)\). The eigenvalue equation of \(G_\Omega\) is
\begin{equation}
 yF''+(2k-y)F'
 +\left(\frac{E}{2\Omega}-k\right)F=0.
 \label{eq:coordinate-daff-laguerre-equation}
\end{equation}
The boundary condition and square-integrability at infinity give \(E/(2\Omega)-k=n\in\mathbb Z_{\geq0}\), so
\(F(y)=L_n^{2k-1}(y)\). Hence
\begin{equation}
\displaystyle
 \psi_{n,k}^{(\Omega)}(q)
 =
 \left(
 \frac{2\Omega^{2k}n!}{\Gamma(n+2k)}
 \right)^{1/2}
 q^{2k-\frac12}
 e^{-\Omega q^2/2}
 L_n^{2k-1}(\Omega q^2),
 \qquad q>0.
 \label{eq:daff-coordinate-wavefunction}
\end{equation}

These modes realize Eq.~\eqref{eq:k0-spectrum} with exactly its phases, and no extra phase is needed between the abstract states and the Laguerre modes. For the size we use \(\Omega K=K_0-K_1\) and \(K_1=\tfrac12(K_++K_-)\):
\[
 \langle n|q^2|n\rangle=\frac{2(n+k)}{\Omega},
 \qquad
 \langle n+1|q^2|n\rangle=-\frac{\sqrt{(n+1)(n+2k)}}{\Omega}.
\]
The mean square size of a mode is its weight in units of \(\Omega/2\), and the size operator shifts the level with a negative sign, the origin of the signs of the size probes in the main text.

\subsection{The domain of the collective size}
\label{app:collective-size-domain}

Section~\ref{subsec:collective-radial-size} uses that the collective parabolic charge is nonnegative and essentially self-adjoint. For a finite linear combination
\(|\psi\rangle=\sum_{N\geq0}c_N|\Phi_{\Gamma,N}\rangle\),
\begin{equation}
 \langle\psi|\widehat{\mathcal P}_\Gamma|\psi\rangle
 =
 \sum_{N=0}^{\infty}
 \left|
 \sqrt{N+2\alpha_\Gamma}\,c_N
 -\sqrt{N+1}\,c_{N+1}
 \right|^2
 \geq0.
 \label{eq:source-parabolic-positivity}
\end{equation}
The non-negativity of the quadratic form admits its own Friedrichs realization \cite{ReedSimon1980}. For the Jacobi coefficients \(a_N=\sqrt{(N+1)(N+2\alpha_\Gamma)}\sim N\), the reciprocal sum \(\sum_{N\geq0}a_N^{-1}\) diverges.
The Jacobi limit-point criterion therefore establishes essential self-adjointness on the finite-sequence core. The unique nonnegative self-adjoint closure coincides with the Friedrichs extension. Since the tridiagonal matrix is essentially self-adjoint on finite sequences and multiplication by \(\zeta^2\) is a self-adjoint operator that extends its image, the two closures coincide, which is used in Eq.~\eqref{eq:cco-emergent-radial-locality}. The non-negativity of the kinetic operator \(\widehat T_{\Gamma,L}\) of Eq.~\eqref{eq:collective-dilaton-kinetic} is the factorization of Eq.~\eqref{eq:source-parabolic-positivity} with the opposite relative sign, \(\langle\psi|\widehat T_{\Gamma,L}|\psi\rangle=\kappa^2\sum_N\bigl|\sqrt{N+2\alpha_\Gamma}\,c_N+\sqrt{N+1}\,c_{N+1}\bigr|^2\); it does not involve the potential.

One can encode the quadratic profile via the positive size operator and relate its confining energy directly to the transverse separation via \(\widehat V_{\mathrm{conf},\Gamma}=\kappa^4\widehat{\zeta_\Gamma^{\,2}}\). For the quadratic profile, the kinetic operator \(\widehat T_{\Gamma,L}\) is nonnegative, so
\begin{equation}
 \left\langle\widehat M_{\Gamma,J}^{\,2}\right\rangle
 -2\kappa^2(J-1)
 \geq
 \kappa^4
 \left\langle\widehat{\zeta_\Gamma^{\,2}}\right\rangle.
 \label{eq:collective-dilaton-size-bound}
\end{equation}
The squared mass of a state, above its spin offset, therefore bounds its mean squared size.
For a clock eigenstate in this quadratic model,
\begin{equation}
 \langle\widehat T_{\Gamma,L}\rangle_N
 =
 \langle\widehat V_{\mathrm{conf},\Gamma}\rangle_N
 =
 \kappa^2(2N+L+1),
 \label{eq:collective-dilaton-size-mean}
\end{equation}
so that the kinetic and confining parts share the radial mass squared equally.

\section{Orbit geometry and soft-constraint computations}
\label{app:orbit-and-soft}
This appendix collects computations that the main text only quotes.

\subsection{Orbit geometry of the edge}
\label{app:orbit-geometry}

Section~\ref{sec:orbit-quantization} quantizes the edge directly. Here is the classical picture behind it. We expect one action and one angle per matched edge.

Since \(\mathscr C\) is coadjoint-invariant,
the constraint of Eq.~\eqref{eq:orbit-selection-action} commutes with the endpoint charges:
\begin{equation}
 \{\mathscr C(p),J_s^a\}
 =\{\mathscr C(p),J_t^a\}=0.
 \label{eq:orbit-casimir-endpoint-commutation}
\end{equation}
The Casimir flow gives \(g^{-1}\dot g=\nu_e\nabla_p\mathscr C\),\,\, \(\dot p=0\), while the invariance implies \(\operatorname{ad}_{\nabla_p\mathscr C}^{*}p=0\).
Quotienting this flow gives the orbit pair of Eq.~\eqref{eq:orbit-pair-reduction}.
The Casimir level condition and its corresponding gauge flow on the orbit remove two of the dimensions of the six-dimensional strip phase space. The bar in Eq.~\eqref{eq:orbit-pair-reduction} implies an opposite symplectic form. The remaining four-dimensional product gives endpoint brackets of the kind
\begin{equation}
 \{J_s^a,J_s^b\}=f^{ab}{}_{c}J_s^c,\qquad
 \{J_t^a,J_t^b\}=-f^{ab}{}_{c}J_t^c,\qquad
 \{J_s^a,J_t^b\}=0.
 \label{eq:orbit-endpoint-poisson}
\end{equation}
Here \(J^a=\langle J,T^a\rangle\) for a basis of \(\mathfrak g\) with \([T^a,T^b]=f^{ab}{}_{c}T^c\). The brackets follow from the frame flows of Eq.~\eqref{eq:correct-moment-map-sign}: the function \(\langle J_s,\xi\rangle\) generates \(\delta J_s=\operatorname{ad}^*_\xi J_s\) and leaves \(J_t\) fixed, so that \(\{\langle J_s,\eta\rangle,\langle J_s,\xi\rangle\}=\langle J_s,[\eta,\xi]\rangle\), while \(-\langle J_t,\xi\rangle\) generates \(\delta J_t=\operatorname{ad}^*_\xi J_t\), which gives the opposite sign. For the components \((p_0,p_1,p_D)\) of \(J_s\) these read \(\{p_0,p_1\}=-p_D\), \(\{p_0,p_D\}=p_1\) and \(\{p_1,p_D\}=p_0\), the classical images of \([K_0,K_1]=-iD\), \([K_0,D]=iK_1\) and \([K_1,D]=iK_0\) under \([\cdot,\cdot]\to i\{\cdot,\cdot\}\), and one checks directly that \(\mathscr C\) commutes with all three.
The positive orbit is a copy of the unit disk. With \(z=x+iy\) and
\[
 p_0=k\,\frac{1+|z|^2}{1-|z|^2},\qquad
 p_1+ip_D=\frac{2kz}{1-|z|^2},
\]
one has \(\mathscr C=k^2\) identically, the orbit minimum \(p_0=k\) sits at \(z=0\), and the three brackets above are reproduced by the single bracket \(\{x,y\}=(1-|z|^2)^2/4k\). The orbit is therefore the disk with the area form \(4k\,\dd x\,\dd y/(1-|z|^2)^2\), and weighting holomorphic functions by \((1-|z|^2)^{2k}\) against it, the exponential of minus its K\"ahler potential, gives, for \(k>\tfrac12\), the measure behind the monomial norms given below.

The disk also carries the quantization of Section~\ref{sec:orbit-quantization}. In the holomorphic polarization on the disk \(\mathbb D=\{z:|z|<1\}\), the monomials have the norms \(\langle z^m,z^n\rangle_k=\delta_{mn}\,n!\,\Gamma(2k)/\Gamma(n+2k)\), which are positive for every \(k>0\). The generators on the polynomial span are
\begin{equation}
 \widehat K_0=k+z\partial_z,\qquad
 \widehat K_+=2kz+z^2\partial_z,\qquad
 \widehat K_-=\partial_z.
 \label{eq:orbit-holomorphic-generators}
\end{equation}
With these norms the generators are mutually adjoint and act with the laddering coefficients of Eq.~\eqref{eq:k0-spectrum}, and the quantum Casimir is \(k(k-1)\). The difference from the classical invariant \(k^2\) reflects the choice of quantization. One formula covers all cases. This is the space with the reproducing kernel \((1-\bar zw)^{-2k}\): its product is the disk-area product for \(k>\tfrac12\) \cite{BrifVourdasMann1996} and the Hardy product on the boundary circle at \(k=\tfrac12\), where the worked examples of Section~\ref{sec:meson} sit, and it is the positive lowest-weight module that exists for every \(k>0\) \cite{Kitaev2017}. We write \(|n,k\rangle\) for the normalized monomials and \(\mathcal D_k^+\) for the module, and \(\mathcal D_{1/2}^+\) is understood in this sense throughout.

The same orbit has a second chart, and in it the orbit is the phase space of dAFF mechanics. On the half-plane \(q>0\) with \(\{q,p\}=1\), take the classical generators of Eq.~\eqref{eq:daff-generators} with the coupling \(4k^2\), in the elliptic basis of Appendix~\ref{sec:daff} for any \(\Omega>0\):
\begin{equation}
 \begin{aligned}
 H&=\frac12\Bigl(p^2+\frac{4k^2}{q^2}\Bigr),\qquad
 D=-\frac12\,qp,\qquad
 K=\frac12\,q^2,\\
 p_0&=\frac12\Bigl(\frac{H}{\Omega}+\Omega K\Bigr),\qquad
 p_1=\frac12\Bigl(\frac{H}{\Omega}-\Omega K\Bigr),\qquad
 p_D=D .
 \end{aligned}
 \label{eq:orbit-halfplane-chart}
\end{equation}
Then \(\mathscr C=HK-D^2=k^2\) identically, and the three brackets above are reproduced by \(\{q,p\}=1\). The orbit minimum \(p_0=k\) sits at \(p=0\), \(q^2=2k/\Omega\). The chart covers the positive sheet once: \(K>0\) and \(D\) are free, and they fix \(H=(D^2+k^2)/K\). A fixed positive orbit is therefore the phase space of one dAFF particle, and its elliptic weight is the dAFF Hamiltonian with the oscillator term, \(2\Omega p_0=H+\Omega^2K\). On the barred orbit of Eq.~\eqref{eq:orbit-pair-reduction} the bracket has the opposite sign. The quantum mechanics of Appendix~\ref{sec:daff} realizes \(\mathcal D_k^+\) with the coupling \(g=(2k-1)^2-\tfrac14\) in place of \(4k^2\); the two agree at large \(k\), and their difference is a choice of quantization, like that between the classical invariant \(k^2\) and the Casimir \(k(k-1)\).

On the matched edge, the positive normalization of Section~\ref{subsec:edge-matching} reads
\begin{equation}
 \mathsf F_eE_{nn}=a_n^{-1}E_{nn},\qquad
 \widehat K_{e,+}=\mathsf B_+\mathsf F_e,\qquad
 \widehat K_{e,-}=\mathsf F_e\mathsf B_-,
 \quad \mathsf B_-(E)=\widehat K_-E\widehat K_+
 \label{eq:orbit-edge-normalized-ladders}
\end{equation}
where \(\mathsf F_e\) controls the normalization and is not the \(BF\) curvature. Classically, away from the orbit minima, the Casimir and diagonal reductions leave only the canonical pair \((W-k,\theta_s-\theta_t)\), where \(\theta_s\) and \(\theta_t\) are the angles of the two endpoint orbits. Let us derive it.
On each orbit write \(p_0=W\) and \(p_1-ip_D=\sqrt{W^2-k^2}\,e^{i\theta}\), the classical image of \(\widehat K_+\). The brackets below Eq.~\eqref{eq:orbit-endpoint-poisson} give \(\{\theta_s,W_s\}=1\) on the source orbit and, by the opposite sign of the target bracket, \(\{\theta_t,W_t\}=-1\), so that the orbit pair carries \(\Theta_{\mathrm{orb}}=(W_s-k)\,\dd\theta_s-(W_t-k)\,\dd\theta_t\), where the shifts by \(k\) keep the potential regular at the orbit minima. On \(D_e=0\) the two weights coincide, and the flow of \(D_e\) shifts \(\theta_s\) and \(\theta_t\) by the same amount, which leaves \(\vartheta_e=\theta_s-\theta_t\) as the only angle. Its \(2\pi\)-periodicity is the classical origin of the integer label \(n=W-k\) of \(E_{nn}\).
On this reduced space \(W\) and \(K_\pm=\sqrt{W^2-k^2}\,e^{\pm i\vartheta_e}\) obey \(\{W,K_\pm\}=\mp iK_\pm\) and \(\{K_-,K_+\}=-2iW\), the classical image of the conformal algebra, so the matched edge is again a copy of the orbit \(\mathcal O_k^+\). The product of the two endpoint ladders is \((W^2-k^2)\,e^{i\vartheta_e}\) instead, and it is the division by \(\sqrt{W^2-k^2}\) that closes the algebra; this is the classical form of the normalization in the quantum ladders of Eq.~\eqref{eq:orbit-edge-normalized-ladders}.
A matched edge is thus one tower already classically: one action \(W-k\), one angle \(\vartheta_e\), and a step that needs the same rescaling as in the quantum theory.

The last computation is the closed form of the intercept \(\alpha_\Gamma\) quoted in Section~\ref{subsec:single-ray-criterion}.
Let us make this explicit, since the intercept is the only orbit datum that the radial description will retain. When the kernel is one-dimensional, the admissible occupations are \(n=\alpha r-k\) with \(\alpha\) real, and two admissible values of \(\alpha\) differ by an integer because \(r\) is primitive. The occupation set is non-empty if and only if \(r_ak_b-r_bk_a\in\mathbb Z\) for all pairs of sectors, which is the form taken by the integer-image condition below Eq.~\eqref{eq:allowed-occupation-set}: choosing integers \(m_a\) with \(\sum_am_ar_a=1\), the value \(\alpha_*=\sum_am_ak_a\) then solves \(\alpha_*r-k\in\mathbb Z^S\), because \(\alpha_*r_a-k_a=\sum_bm_b(r_ak_b-r_bk_a)\). The lowest level is the smallest element of \(\alpha_*+\mathbb Z\) for which no occupation is negative:
\begin{equation}
 \alpha_\Gamma
 =\alpha_*+\left\lceil\,\max_a\frac{k_a}{r_a}-\alpha_*\right\rceil,
 \qquad
 \max_a\frac{k_a}{r_a}\leq\alpha_\Gamma<\max_a\frac{k_a}{r_a}+1 .
 \label{eq:single-tower-intercept}
\end{equation}
Hence the intercept is bounded below by every ratio \(k_a/r_a\). The Friedrichs condition \(\alpha_\Gamma\geq\tfrac12\) is automatic as soon as one sector has \(k_a\geq r_a/2\), and a sector starts in its own ground state only when it attains the maximum and \(\alpha_\Gamma=k_a/r_a\). For \(r=(1,\ldots,1)\) the condition is \(k_a-k_b\in\mathbb Z\) and Eq.~\eqref{eq:single-tower-intercept} gives \(\alpha_\Gamma=k_{\max}\), which is Eq.~\eqref{eq:unequal-chain-intercept}.

\subsection{The soft-constraint computation}
\label{app:soft-constraint-computation}

Section~\ref{subsec:interior-size-observable} shows that the raw amplitude is observable. Softening the locks does not remove it, and it does not turn the constituent ladders into the collective ones. If the locks are stiff springs, the network climbs one tower at a time through unlocked states. Each excursion costs the same at every height, so the amplitude is the product of the single steps. Springs do not supply the rescaling.

Replace the elliptic constraints by a penalty of strength \(\Lambda>0\) and let every sector act through its local ladders with real amplitudes \(g_a\):
\begin{equation}
 \widehat H_\Lambda
 =2\Omega\widehat Q_h
 +\Lambda\sum_\ell\widehat C_\ell^{\,2}
 -\sum_{a=1}^{S}g_a\left(\widehat L_{a,+}+\widehat L_{a,-}\right).
 \label{eq:soft-constraint-hamiltonian}
\end{equation}
For \(g_a=0\) the occupation states are eigenstates. A state displaced from the level \(N\) of the ray by \(\delta\in\mathbb Z^S\) lies above it by \(2\Omega h^T\delta+\Lambda|C_\Gamma\delta|^2\), independently of \(N\), because \(C_\Gamma W=0\) on the ray. A single ladder leaves the ray, as in Section~\ref{subsec:collective-radial-size}, and the lowest process that connects the levels \(N\) and \(N+1\) raises each sector \(r_a\) times, in any order. Every ordering carries the same product of ladder coefficients, which is \(A_\Gamma(N)\) of Eq.~\eqref{eq:source-raw-graph-amplitude}, and energy denominators that do not depend on \(N\). For the three-sector chain \((q,e,\bar q)\) with equal labels \(k\), where the two laws equate neighboring weights and \(A_\Gamma(N)=X_N^{3/2}\) with \(X_N=(N+1)(N+2k)\), the six orderings give at third order in the amplitudes, which is second order in \(1/\Lambda\),
\begin{equation}
 \langle\Phi_{\Gamma,N+1}|\widehat H_{\mathrm{eff}}|\Phi_{\Gamma,N}\rangle
 =-\frac{4g_qg_eg_{\bar q}}{\Lambda^2}\,A_\Gamma(N)
 \label{eq:soft-induced-ladder}
\end{equation}
to leading order in \(\Omega/\Lambda\), where \(\widehat H_{\mathrm{eff}}\) is the effective Hamiltonian on the ray; for \(\Omega\neq0\) the prefactor becomes a function of \(\Lambda\) and \(\Omega\) that is still independent of \(N\). The induced ladder is the raw one. The coefficient \(b_N=\sqrt{X_N}\) of Eq.~\eqref{eq:source-unique-ladder-coefficient} is not obtained: it differs from Eq.~\eqref{eq:soft-induced-ladder} by the \(N\)-dependent factor \(X_N^{-1}\), which is the action of \(\widehat F_\Gamma\). The locked Y-junction of Eq.~\eqref{eq:y-junction-collective-ray} behaves in the same way at fourth order.

Let us display the computation. For \(\Omega\to0\) an intermediate state displaced by \(\delta\) costs \(\Lambda|C_M\delta|^2\), with the chain matrix \(C_M\) of Eq.~\eqref{eq:meson-matrix},
which is \(\Lambda\) times \(1,2,1\) for \(\delta=e_q,e_e,e_{\bar q}\) and again \(1,2,1\) for \(\delta=e_q+e_e,\,e_q+e_{\bar q},\,e_e+e_{\bar q}\). The six orderings of the three raisings give the products of inverse costs \(1,\tfrac12,\tfrac12,\tfrac12,\tfrac12,1\) in units of \(\Lambda^{-2}\), whose sum is \(4\); with the three factors \(-g_a\) and the two negative denominators this is Eq.~\eqref{eq:soft-induced-ladder}. No intermediate state returns to the ray, since \(r\) is primitive.

\section{Details for the meson chain}
\label{app:meson-details}

This appendix collects two computations behind Section~\ref{sec:meson}: the oscillator form of the edge, and the sum rule for its size.

\subsection{The transverse oscillator and its quanta}
\label{app:oscillator-quanta}

Section~\ref{subsec:transverse-oscillator} identifies the two-label edge with the two-dimensional transverse oscillator. With \(\bm\zeta=\zeta(\cos\varphi,\sin\varphi)\) a point of the transverse plane, define on \(L^2(\mathbb R^2,\dd^2\bm\zeta)\)
\begin{equation}
 \widehat K_0^{\perp}
 =\frac{-\nabla_{\bm\zeta}^2+\kappa^4\zeta^2}{4\kappa^2},
 \qquad
 \widehat K_\pm^{\perp}
 =\frac{-\nabla_{\bm\zeta}^2-\kappa^4\zeta^2}{4\kappa^2}
 \pm\frac12\left(\zeta\partial_\zeta+1\right),
 \qquad
 \widehat L_z=-i\partial_\varphi .
 \label{eq:transverse-oscillator-generators}
\end{equation}
These are the generators of Appendix~\ref{sec:daff} for two transverse coordinates, with \(\Omega=\kappa^2\). They obey \([\widehat K_0^\perp,\widehat K_\pm^\perp]=\pm\widehat K_\pm^\perp\) and \([\widehat K_-^\perp,\widehat K_+^\perp]=2\widehat K_0^\perp\), commute with \(\widehat L_z\), and satisfy
\begin{equation}
 \widehat K_0^\perp(\widehat K_0^\perp-1)-\widehat K_+^\perp\widehat K_-^\perp
 =\frac{\widehat L_z^{\,2}-1}{4},
 \qquad
 2\widehat K_0^\perp-\widehat K_+^\perp-\widehat K_-^\perp=\kappa^2\zeta^2 .
 \label{eq:transverse-oscillator-casimir}
\end{equation}
Let us display the circular quanta of the oscillator. With \(a_j=(\kappa\zeta_j+\kappa^{-1}\partial_{\zeta_j})/\sqrt2\) for the two components of \(\bm\zeta\) and \(a_\pm=(a_x\mp ia_y)/\sqrt2\), the generators of Eq.~\eqref{eq:transverse-oscillator-generators} are
\[
 \widehat K_0^\perp=\tfrac12\bigl(a_+^\dagger a_++a_-^\dagger a_-+1\bigr),\qquad
 \widehat K_+^\perp=-a_+^\dagger a_-^\dagger,\qquad
 \widehat K_-^\perp=-a_+a_-,\qquad
 \widehat L_z=a_+^\dagger a_+-a_-^\dagger a_- .
\]
With the occupation numbers \(n_\pm\) the commutators are immediate, and \(\widehat K_0^\perp(\widehat K_0^\perp-1)-\widehat K_+^\perp\widehat K_-^\perp=\tfrac14(n_++n_-+1)(n_++n_--1)-n_+n_-=\tfrac14[(n_+-n_-)^2-1]\), which is Eq.~\eqref{eq:transverse-oscillator-casimir}. The map of Eq.~\eqref{eq:transverse-oscillator-map} is \(\mathsf TE_{mn}=(-1)^{\min(m,n)}(a_+^\dagger)^m(a_-^\dagger)^n|0\rangle/\sqrt{m!\,n!}\); the sign turns the coefficient \(-\sqrt{(m+1)(n+1)}\) of \(-a_+^\dagger a_-^\dagger\) into the positive one of Eq.~\eqref{eq:two-label-edge}, and this is Eq.~\eqref{eq:transverse-oscillator-intertwining}.

\subsection{Size moments, the sum rule and the valence model}
\label{app:size-sum-rule}

The spectrum tests the mass operator, and the squared transverse separation tests the radial operator correspondence itself. Let \(A=\widehat{\zeta_M^{\,2}}\) be the collective operator mapped
to multiplication by \(\zeta^2\) in the reference soft wall, with
scale \(\kappa_M\). At fixed \(L,S_M\) and color intertwiner, write
\(A_{mn}=\langle\Phi_{M,m}|A|\Phi_{M,n}\rangle\). By Eq.~\eqref{eq:app-meson-size-elements} only neighboring levels are connected, and on the graph the off-diagonal terms change all
the matched occupations together. Closure in the fixed-\(L\) sector
then gives \(\langle A^2\rangle_{nL}=\sum_m|A_{mn}|^2\), so the
variance is the sum of the upward and downward strengths. At \(L=0\) and \(n=0,1,2\) the means are \(\kappa_M^2\langle A\rangle=1,3,5\), the variances \(\kappa_M^4\operatorname{Var}(A)=1,5,13\) and the upward strengths \(\kappa_M^4|A_{n+1,n}|^2=1,4,9\). The same entries follow by integrating the normalized
soft-wall modes.

At fixed \(L,S_M\), let \(M_n^{(0)}\) denote the reference masses.
The nearest-neighbor matrix elements and the spacing \(4\kappa_M^2\)
give
\begin{equation}
 \begin{aligned}
 \sum_m\bigl[(M_m^{(0)})^2-(M_n^{(0)})^2\bigr]|A_{mn}|^2
 &=4\kappa_M^2\bigl(|A_{n+1,n}|^2-|A_{n-1,n}|^2\bigr)\\
 &=4\langle A\rangle_{nL},
 \end{aligned}
 \label{eq:meson-collective-sum-rule}
\end{equation}
with the downward strength set to zero at \(n=0\).
On the differential side, for \(\mathcal H=-\partial_\zeta^2+
V(\zeta)\) and \(A=\zeta^2\), completeness gives
\begin{equation}
 \sum_m(E_m-E_n)|A_{mn}|^2
 =\tfrac12\langle n|[A,[\mathcal H,A]]|n\rangle
 =4\langle A\rangle_n .
 \label{eq:generic-size-sum-rule}
\end{equation}
The multiplicative potential commutes with \(A\), and the kinetic
term gives \([A,[\mathcal H,A]]=8A\). The identity holds on the
regular soft-wall modes: multiplication by \(\zeta^2\) preserves the
regular boundary behavior and the exponential falloff, and its
spectral expansion has finite support. The potential-independent
identity checks the normalization of the radial dictionary. The
saturation by neighboring states uses the quadratic soft-wall modes.

For the deformed spectrum we keep \(A\) at its reference calibration
and use the same eigenvectors, as allowed by the diagonal mass
deformation. The size moments stay fixed in this prescription, while the
mass-weighted response changes in proportion to the radial spacing. A fit based on changing the soft-wall scale
in a canonical kinetic operator would in general change the size
matrix elements as well. The masses alone cannot decide between
these prescriptions.

The same moments have a light-front reading. For a valence quark--antiquark pair, LFHQCD identifies
\(\zeta^2=x(1-x)b_\perp^2\), where \(x\) is the quark longitudinal
momentum fraction and \(\mathbf b_\perp\) is the transverse
quark--antiquark separation \cite{BrodskyEtAl2015Review}. With a common longitudinal factor for the radial states, the longitudinal integral factors out, and the radial map of Eq.~\eqref{eq:cco-emergent-radial-locality} identifies the calculated moments and strengths as
matrix elements of the longitudinally weighted transverse separation
in the factorized valence model. For an example of incorporating
longitudinal dynamics in \(\rho\)-meson phenomenology, see
Ref.~\cite{GurjarMondalKaur2024}.

\section{Details of the gluing and of the junctions}
\label{app:gluing-details}

This appendix gives the steps behind Section~\ref{subsec:network-composition}: the assumptions of the classical gluing, the symmetric vertex of the Y-junction, and the two statements about the four-legged network.

\subsection{The classical gluing and its assumptions}
\label{app:gluing-assumptions}

The interface matching of Eq.~\eqref{eq:gluing-interface-constraints} follows from the boundary coupling
\begin{equation}
 S_\Sigma=-\int dt\,
 \left[a_\Sigma^0(\omega_1-\omega_2)
 +\mathcal A_\Sigma^A(J_1^A+J_2^A)\right],
 \label{eq:gluing-interface-action}
\end{equation}
where \(a_\Sigma^0,\mathcal A_\Sigma^A\) are multipliers of the common frame and the repeated index is summed. The orientation is opposite at the interface, hence giving the difference of elliptic weights.
Two points are assumptions here. First, \(G_\Sigma\) contains the non-compact factor \(G_{\mathrm{ell}}\simeq\mathbb R\), which the compact-group construction does not cover as it stands; on the orbit-decorated open components, however, an exposed weight generates a \(2\pi\)-periodic flow, so that \(G_{\mathrm{ell}}\) acts through its compact quotient \(U(1)\). Second, we do not identify the strata in general: we assume that the zero level of Eq.~\eqref{eq:gluing-interface-constraints} is taken where every sector is away from its orbit minimum, \(W_a>k_a\), and that the interface group acts freely there. The quantum gluing of Section~\ref{subsec:glued-clock} uses spectral and Haar projectors and does not rely on these assumptions.

\subsection{The symmetric vertex of the Y-junction}
\label{app:symmetric-vertex}

\label{subsubsec:symmetric-y-junction}The sign pattern of \(C_B\) singles out one leg. A vertex that treats the three quark legs alike is obtained when the junction itself carries a localized conformal orbit \(J\) of the form of Eq.~\eqref{eq:orbit-localized-action}, colorless and on the sheet opposite to the legs. With the weights \((W_1,W_2,W_3,W_J)\) and the labels \((k,k,k,k_J)\), the junction law is
\begin{equation}
 C_Y=(1,1,1,-1),
 \qquad
 W_1+W_2+W_3=W_J,
 \qquad
 n_J=n_1+n_2+n_3+3k-k_J ,
 \label{eq:symmetric-junction-law}
\end{equation}
so that \(\mathcal N_\Gamma(k)\) is non-empty for \(k_J-3k\in\mathbb Z\); we take \(k_J=3k\). The symmetric locking \(W_1=W_2=W_3\) is again a postulate, implemented by two multiplier terms. It selects
\begin{equation}
 n=(N,N,N,3N),
 \qquad
 r=(1,1,1,3),
 \qquad
 W=(N+k)(1,1,1,3),
 \qquad
 Q_Y=N+k .
 \label{eq:symmetric-junction-ray}
\end{equation}
For \(k=\tfrac12\) this is the clock \(Q_\#=N+\tfrac12\) of Eq.~\eqref{eq:y-junction-collective-ray}: by Section~\ref{subsec:radial-universality} the two baryon networks have the same normalized radial observables. They differ in their raw amplitudes, which the product of the powers \(r_a\) of the constituent sizes of Section~\ref{subsec:interior-size-observable} reads: one collective step hides six elementary steps for the symmetric junction and four for the quark--diquark one. On the unlocked states of Eq.~\eqref{eq:symmetric-junction-law}, a permutation-symmetric penalty \(\lambda\sum_{i<j}(\widehat W_i-\widehat W_j)^2\) selects the symmetric ray and not the quark--diquark organization. We therefore keep both vertices. The symmetric one removes the sign assumption of \(C_B\) at the price of a junction orbit and a symmetric locking.

\subsection{The two pairings of the four-legged network}
\label{subsubsec:soft-locking}

\begin{remark}\label{rem:meson-meson-locking}
The alternative meson--meson matching \(W_1=W_3\), \(W_2=W_4\) does not select a single tower. Its two rows sum to \(C_T\), so the constraint matrix has rank two and nullity two, with admissible occupations \(n=(p,q,p,q)\) and the two independent primitive directions \(u_A=(1,0,1,0)\) and \(u_B=(0,1,0,1)\) of two decoupled chains. The diquark matching of Eq.~\eqref{eq:four-leg-additional-matching} has rank three and nullity one. By Section~\ref{subsec:boundary-source-response} the source response distinguishes the two organizations:
\begin{equation}
 \chi=f(\eta_1+\eta_3)\,u_Au_A^T+f(\eta_2+\eta_4)\,u_Bu_B^T,
 \qquad
 f(\varepsilon)=\frac{e^{\varepsilon}}{(e^{\varepsilon}-1)^2},
 \qquad
 \operatorname{rank}\chi=2,
 \label{eq:meson-meson-susceptibility}
\end{equation}
against \(\operatorname{rank}\chi=1\) for the diquark matching.
\end{remark}

Let us now soften the locks into springs. We expect the locked tower to survive at the bottom of the spectrum when the springs are stiff enough.
The matchings of Eq.~\eqref{eq:four-leg-additional-matching} can be replaced by a finite energy cost. On the unlocked states \(n=(j,t-j,\ell,t-\ell)\) with \(k_a=k\), take the permutation-symmetric clock covector \(h=\tfrac14(1,1,1,1)\), for which \(Q_h=t/2+k\) reduces to \(Q_\#=N+k\) on the locked ray, and add a penalty for relative occupations with \(\lambda>0\):
\begin{equation}
 \begin{aligned}
 \widehat H_{\mathrm{soft}}
 &=2\Omega\widehat Q_h
 +\lambda\left[(\widehat W_1-\widehat W_2)^2
 +(\widehat W_3-\widehat W_4)^2\right],\\
 E_{t,j,\ell}
 &=2\Omega\left(\frac t2+k\right)
 +\lambda\left[(2j-t)^2+(2\ell-t)^2\right].
 \end{aligned}
 \label{eq:soft-locking-spectrum}
\end{equation}
Here \(Q_h=h^TW=\tfrac14(n_1+n_2+n_3+n_4+4k)=\tfrac14(2t+4k)\), and \(W_1-W_2=j-(t-j)=2j-t\), \(W_3-W_4=2\ell-t\), because the labels cancel in the differences.
The penalty is diagonal in the occupation basis. For even \(t=2N\) it has the single zero mode \(j=\ell=N\), which is the locked state \(n=(N,N,N,N)\), and for \(N\geq1\) its first excited level lies at \(4\lambda\) with degeneracy four, \((j,\ell)=(N\pm1,N)\) and \((N,N\pm1)\). For odd \(t\) there is no zero mode: the lowest level is \(2\lambda\), four-fold degenerate, at a half-integer step of the clock. The locked tower is thus the zero-energy sector of the penalty, separated by the gap \(4\lambda\) within its own clock levels and by \(2\lambda\) from the odd-\(t\) states, and the hard matching is the limit \(\lambda\to\infty\).
The two gaps can be compared with the clock spacing. The lowest unlocked states at \(t=2N\) and \(t=2N+1\) lie at \(2\Omega(N+k)+4\lambda\) and \(2\Omega(N+k)+\Omega+2\lambda\), and the next locked level lies at \(2\Omega(N+k)+2\Omega\). Both unlocked levels are above it exactly when \(\lambda>\Omega/2\). Hence for \(\lambda>\Omega/2\) the spectrum starts, level by level, with the locked tower and its spacing \(2\Omega\), and for smaller \(\lambda\) the odd-\(t\) states interleave with it.

\end{document}